\documentclass[11pt,letterpaper]{amsart}

\usepackage[a4paper,margin=1.2 in]{geometry}
\usepackage[T1]{fontenc}
\usepackage{lmodern}
\usepackage[british]{babel}
\usepackage{amsmath,amssymb,amsthm,mathrsfs,mathtools}
\usepackage[numbers,sort&compress]{natbib}

\usepackage{microtype}
\usepackage[colorlinks=true,linkcolor=blue,citecolor=blue,urlcolor=blue]{hyperref}

\usepackage{xcolor}

\numberwithin{equation}{section}

\newcommand{\essosc}{\operatorname*{ess\,osc}}
\newcommand{\Prob}{\mathbf P}
\newcommand{\E}{\mathbf E}
\newcommand{\R}{\mathbb R}

\newcommand{\Z}{\mathbb Z}

\theoremstyle{plain}
\newtheorem{theorem}{Theorem}
\newtheorem{proposition}{Proposition}[section]
\newtheorem{lemma}[proposition]{Lemma}
\newtheorem{corollary}[proposition]{Corollary}
\theoremstyle{remark}
\theoremstyle{plain}
\newtheorem{remark}[proposition]{Remark}

\makeatletter
\renewenvironment{abstract}{%
  \ifx\maketitle\relax
    \ClassWarning{\@classname}{Abstract should precede
      \protect\maketitle\space in AMS document classes; reported}%
  \fi
  \global\setbox\abstractbox=\vtop \bgroup
    \normalfont\Small
    \list{}{\labelwidth\z@
      \leftmargin3pc \rightmargin\leftmargin
      \listparindent\normalparindent \itemindent\z@
      \parsep\z@ \@plus\p@
      
    }%
    \item[]%
    {\centering\scshape\abstractname\par}%
    \smallskip
}{%
  \endlist\egroup
  \ifx\@setabstract\relax \@setabstracta \fi
}
\makeatother

\begin{document}

\title[Markov and unbounded i.i.d. Schr\"odinger potentials]{Spectral theory of one-dimensional Schr\"odinger operators with Markov, hidden Markov, and unbounded i.i.d. potentials}
\author{Leonid Pastur}
\address{Department of Mathematics, King's College London, Strand, London
WC2R 2LS}
\email{leonid.pastur@kcl.ac.uk}
\address{Theoretical Department, B.~Verkin Institute for Low Temperature
Physics and Engineering, 47 Nauky Avenue, Kharkiv, 61103, Ukraine}
\email{pastur@ilt.kharkov.ua }
\author{Mira Shamis}
\address{School of Mathematical Sciences, Queen Mary University of London,
Mile End Road, London E1 4NS, England}
\email{m.shamis@qmul.ac.uk}
\address{School of Mathematical Sciences, Holon Institute of Technology, 52 Golomb St.,
P.O.B. 305, Holon 5810201, Israel}
\email{miras@hit.ac.il}
\date{}

\begin{abstract}
We consider one-dimensional discrete Schr\"odinger operators whose
potential is either a bounded, non-constant function of a stationary
Markov chain on a general state space, or a doubly infinite sequence
of independent, identically distributed random variables with a
non-degenerate common distribution having a finite moment of a
positive order. In the Markov case, we assume that the norm of the
Markov operator on the mean-zero subspace of $L^2$ is less than one.
The Markov case includes hidden Markov potentials, while in the i.i.d.
case we allow unbounded and/or atomic distributions.

In the Markov case we prove the uniform positivity and exponential
large-deviation estimates for the Lyapunov exponent on any interval of the
spectral axis without appealing to the continuity of the exponent.
In the i.i.d. case, the latter estimates are uniform over the entire
spectral axis. We also prove a criterion for the H\"older continuity of the
Integrated Density of States and the Lyapunov exponent in terms of the
joint probability distribution of the two half-line Oseledets
directions for general ergodic operators and demonstrate that both
classes of potentials satisfy this criterion. For both classes,
we also obtain exponential decay in expectation of the  eigenfunction correlator.
This implies the validity of exponential dynamical localisation in
expectation and the Area Law for the entanglement entropy of the
corresponding free fermions also over the entire spectral axis.
\end{abstract}

\maketitle
\setcounter{tocdepth}{1}
\tableofcontents

\section{Introduction}

\label{sec:model-main-results}

\subsection{Set up}
\label{subsec:Set p}

Let $H_{\omega }$ be the one-dimensional discrete Schr\"{o}%
dinger operator in $\ell ^{2}(\mathbb{Z})$,
\begin{equation}
(H_{\omega }u)_{n}=u_{n+1}+u_{n-1}+V_{n}(\omega )u_{n},\qquad n\in \mathbb{Z}%
.  \label{eq:uld-schrodinger}
\end{equation}%
We consider bounded Markov (and hidden Markov) potentials as well as
independent identically distributed (i.i.d.) potentials, which need not be
bounded.

{
Specifically, in the independent case we will assume that $\{V_{n}(\omega
)\}_{n\in \mathbb{Z}}$ are i.i.d.\ random variables whose common probability
law satisfies
\begin{equation}
\int_{\mathbb{R}}|v|^{\delta }\,dF(v)<\infty \qquad \text{for some }\delta
>0.  \label{eq:iid-moment-assumption}
\end{equation}

By Markov case we mean one where
\begin{equation}
V_{n}(\omega )=V(X_{n}(\omega )),  \label{eq:marpot}
\end{equation}%
$V:S\rightarrow \mathbb{R}$ is bounded and $\{X_{n}\}_{n\in \mathbb{Z}%
} $ is a stationary Markov chain with standard Borel state space $S$,  transition kernel $K(v,dw)$, stationary measure $F$,
and probability (path) space
\begin{equation}
(\Omega ,\mathcal{F},\mathbf{P})  \label{eq:psp}
\end{equation}%
created by $K$ and $F$.

The sequence $\{V(X_{n}(\omega ))\}_{n\in \mathbb{Z}}$ in \eqref{eq:marpot}
need not itself be Markov. In this case we say that the potential is a
hidden Markov potential.

We will assume that the Markov operator
\begin{equation}
(Ph)(v)=\int_{S}h(w)\,K(v,dw),\;h\in L^{2}(F),  \label{eq:markov-operator}
\end{equation}%
has a norm gap, i.e.,
\begin{equation}
\rho :=\left\Vert P\big|_{L_{0}^{2}(F)}\right\Vert <1,\qquad
L_{0}^{2}(F):=\left\{ h\in L^{2}(F):\int_{S}h\,dF=0\right\} .
\label{eq:uld-gap}
\end{equation}%
}
{
This condition is used in the study of Markov matrix products and in
concentration estimates for Markov chains \cite%
{Virtser,Goldsheid,FanJiangSun}.}

\smallskip
We will also assume for $V:S\rightarrow \mathbb{R}$ of \eqref{eq:marpot}
\begin{equation}\label{eq:uld-observation}
 V\in L^\infty(F),
 \qquad
 \essosc_F V
 :=
 \operatorname*{ess\,sup}_F V
 -
 \operatorname*{ess\,inf}_F V>0.
\end{equation}

Independent and identically distributed potentials can also
be viewed as a stationary Markov chain with $Ph=\int h\,dF$. In this case $%
\rho =0$ and the gap equals one.

{
The continuous analogs of \eqref{eq:marpot} with smooth $V$ form an important
class of potentials of the continuous one-dimensional Schr\"odinger operators,
see \cite[Chapter~14]{Pa-Fi:92}.

In the independent case the potential $\{V_{n}(\omega )\}_{n\in \mathbb{Z}}$
is apparently ergodic, hence, {$H_{\omega }$} \ of \eqref{eq:uld-schrodinger}
is a selfadjoint ergodic operator \cite[Chapter~2]{Pa-Fi:92}. The same is
valid in the Markov cases \eqref{eq:marpot}. Indeed, it follows from
\eqref{eq:markov-operator} -- \eqref{eq:uld-gap}
above that any function $h \in L^2(F)$ satisfying $Ph = h$ is constant $F$-a.e., hence the Markov chain
$\{X_{n}(\omega )\}_{n\in \mathbb{Z}}$ is
ergodic, see e.g. \cite[Theorem 2.2]{Eb:20}. In this case the potential $\{V(X_{n}(\omega ))\}_{n\in \mathbb{Z}}$ is also ergodic, thus  {$H_{\omega }$} \ of \eqref{eq:uld-schrodinger}
is again a selfadjoint ergodic operator \cite[Chapter~2]{Pa-Fi:92}. For this and other
used necessary properties of $\{X_{n}(\omega)\}_{n\in \mathbb{Z}}$ and  $\{V(X_{n}(\omega ))\}_{n\in \mathbb{Z}}$ see
Section~\ref{sec:preliminaries}.

\smallskip
We are going to develop the spectral theory of the discrete Schr\"odinger
operator \eqref{eq:uld-schrodinger} for the two above classes of ergodic
potentials.

Recall that by ergodicity of $H_{\omega }$, its spectrum $\sigma (H_{\omega })$ is $\mathbf{P}$-a.s. independent of $\omega $ (nonrandom) \cite{Pa-Fi:92}. We denote this
nonrandom closed set by $\Sigma _{\mathrm{sp}}$
\begin{equation}
\sigma (H_{\omega })=\Sigma _{\mathrm{sp}}\qquad \text{a.s.}.
\label{eq:main-almost-sure-spectrum}
\end{equation}%
The same is true for the spectral types of any ergodic operator, i.e., the
absolutely continuous, pure point and singular continuous spectra.

Note that the spectral picture of the Markov case \eqref{eq:marpot} of operator
\eqref{eq:uld-schrodinger} is far from complete, especially when the underlying
Markov chain has a discrete state space, see \cite{ADZI,ADZII,Da-Fi:25} and the
references therein. The amount of spectral results for i.i.d. potentials is
considerably more extensive, see \cite{AW, Da-Fi:22, Da-Fi:25, Pa-Fi:92, Rangamani, MaceraSodin} to name a few.
For bounded i.i.d.\ potentials, including Anderson--Bernoulli
potentials, exponential decay in expectation of the eigenfunction
correlator was proved in \cite{GeZhao,Macera2024}.
We prove this estimate on the whole spectrum for bounded Markov
and hidden Markov potentials satisfying
\eqref{eq:uld-gap}--\eqref{eq:uld-observation},
and for non-degenerate i.i.d.\ potentials satisfying
\eqref{eq:iid-moment-assumption}.
In the latter case, the distribution may be unbounded and atomic.
This paper focuses on the aforementioned spectral problems.

We will introduce now certain spectral characteristics that are important in
the spectral analysis of the ergodic Schr\"odinger operator \eqref%
{eq:uld-schrodinger}, see \cite{AW,Pa-Fi:92}.

For $a,b\in\mathbb Z$,  let $H_{\omega }^{[a,b]}$ be the restriction of $H_{\omega }$ to $[a,b]\cap
\mathbb{Z}$, $-\infty <a \leq b < \infty$ with Dirichlet boundary conditions
\begin{equation}
u_{a-1}=u_{b+1}=0.  \label{eq:main-dirichlet-boundary}
\end{equation}%

Then the Integrated Density of States (IDS) of $H_{\omega }$ is
\begin{equation}\label{eq:main-ids-counting}
 \begin{aligned}
 N(\lambda)
 &=\lim_{n\to\infty}n^{-1}
   \mathbf E_{\mathbf P}\left\{
   \#\left\{j:
   \lambda_j\bigl(H_\omega^{[0,n-1]}\bigr)\le\lambda
   \right\}\right\}\\
 &=\lim_{n\to\infty} n^{-1}
   \#\left\{j:
   \lambda_j\bigl(H_\omega^{[0,n-1]}\bigr)\le\lambda
   \right\},
 \qquad \lambda\in\mathbb R,
 \end{aligned}
\end{equation}
where $\{\lambda _{j}(H_{\omega }^{[0,n-1]})\}_{j}$ are the eigenvalues of
$H_{\omega }^{[0,n-1]}$ and the second
limit exists $\mathbf{P}$-a.s.
and is nonrandom by ergodicity \cite[Section~4]{Pa-Fi:92}.

The IDS can be introduced for a very wide class of ergodic operators.
The following characteristics concern one dimensional differential and
finite-difference operators of second order. The first one is Lyapunov exponent.

For $\lambda\in\R$, let
\begin{equation}
A_{\lambda ,n}(\omega )=%
\begin{pmatrix}
\lambda -V_{n}(\omega ) & -1 \\
1 & 0%
\end{pmatrix}%
,\;\;\binom{u_{n+1}}{u_{n}}=A_{\lambda ,n}(\omega )\binom{u_{n}}{u_{n-1}}
 \label{eq:uld-transfer}
\end{equation}%
{be the one-step transfer matrix of the finite-difference equation  }%
\begin{equation}
u_{n+1}+u_{n-1}+V_{n}(\omega )u_{n}-\lambda u_{n}=0,\qquad n\in \mathbb{Z},
\label{eq:fde}
\end{equation}%
{corresponding to }\eqref{eq:uld-schrodinger}.
}
The transfer matrix for $\ell -k$ steps is then
\begin{equation}
\Phi _{k,\ell }^{\lambda }(\omega )=A_{\lambda ,\ell -1}(\omega )\cdots
A_{\lambda ,k}(\omega ),\qquad \Phi _{k,k}^{\lambda }(\omega )=I_{2}.
\label{eq:main-transfer-product}
\end{equation}%
Denote $M_{n}(\lambda )=\Phi _{0,n}^{\lambda }$ and use the Euclidean matrix
norm. Then the Lyapunov exponent is
\begin{equation}
\begin{aligned} L(\lambda) &=\lim_{n\to\infty}n^{-1}\mathbf
E\{\log\|M_n(\lambda)\|\} = \lim_{n\to\infty}n^{-1}\log\|M_n(\lambda)\| \ge
0, \end{aligned}  \label{eq:uld-le}
\end{equation}%
where again the second limit exists $\mathbf{P}$-a.s. and
is nonrandom by ergodicity \cite[Section 11]{Pa-Fi:92}.

{
The development of the spectral theory of second-order, one-dimensional,
differential and finite-difference operators has shown that using Pr\"ufer
variables and their discrete analogues enables a highly effective technique
to be developed for the spectral analysis of these operators. We will also
use this technique and introduce several elements and reasonings that
prove to be crucial for the discrete case under consideration. Here are the
most efficient.}

For a nonzero vector $e\in \mathbb{R}^{2}$, we write
\begin{equation}
\lbrack e]:=\{te:t\in \mathbb{R}\}  \label{eq:line-spanned}
\end{equation}%
for the line spanned by $e$. We introduce the projective line $M:=\mathbb{R}%
/\pi \mathbb{Z}$ parametrised by $\phi \mapsto \lbrack (\cos \phi ,\sin \phi
)^{\mathsf{T}}]$ and use the angular metric
\begin{equation}
M=\mathbb{R}/\pi \mathbb{Z}\simeq \mathbb{RP}^{1},\qquad d(\phi ,\psi
):=\min_{j\in \mathbb{Z}}|\phi -\psi +j\pi |.  \label{eq:projective-metric}
\end{equation}%
For $z\in M$ and $r>0$, we denote by
\begin{equation}
B_{r}(z):=\{\phi \in M:d(\phi ,z)<r\}  \label{eq:projective-balls}
\end{equation}%
the open ball centred at $z$ with radius $r$ in the angular metric %
\eqref{eq:projective-metric}. %

Given an integer $N\geq 1$, set
\begin{equation*}
T_{\lambda ,\omega }^{(N)}:=\bigl[A_{\lambda ,1-N}(\omega )^{-1}\cdots
A_{\lambda ,0}(\omega )^{-1}\bigr],
\end{equation*}%
where $A_{\lambda ,j}$ is the one-step transfer matrix of %
\eqref{eq:uld-transfer} and $[A]$ denotes the projective action of $A$ on $M$%
. The probability distributions of $T_{\lambda ,\omega }^{(N)}$ and that of
the image
of a fixed direction $\Phi _{0}\in M$ are, respectively,
\begin{equation}
\mu _{\lambda }^{(N)}:=\int_{\Omega }\delta _{T_{\lambda ,\omega }^{(N)}}\,d%
\mathbf{P}(\omega ),\qquad \nu _{N,\lambda }^{\Phi _{0}}:=\int_{\Omega
}\delta _{T_{\lambda ,\omega }^{(N)}\Phi _{0}}\,d\mathbf{P}(\omega ),
\label{eq:intro-finite-projective-measures}
\end{equation}%
where $\delta _{z}$ denotes the Dirac measure at $z$ and $\mathbf{P}$ is
given by \eqref{eq:psp}.

{
For bounded Markov and hidden Markov potentials, \cite[Theorem~5(1)]{ShamisProjective} implies that,
for every interval $I$, we can choose $C<\infty$, $a>0$ and $0<\kappa<1$ such that
\[
 \nu_{N,\lambda}^{\Phi_0}(B_r(z))\le Cr^a,
 \qquad r>\kappa^{\lfloor N/3\rfloor},
\]
for every $\lambda\in I$, $N\ge1$ and $z,\Phi_0\in M$.
The stationary conditional measures satisfy H\"older estimates for all $r>0$ \cite[Theorem~5(3)]{ShamisProjective}.
Analogous results for i.i.d.\ potentials were proved in \cite{GKM}.

In this work we use the above results of \cite{ShamisProjective} and \cite{GKM} to
establish the uniform positivity
and uniform large deviation estimates on the whole spectral axis
for the Lyapunov exponent. We also prove
H\"older continuity for the Integrated Density of
States \eqref{eq:main-ids-counting} and the Lyapunov exponent. Combining these results
and the finite-volume method of \cite[Lemma~1]{PSArea}, we prove the strongest form of localisation known
as exponential dynamical localisation in expectation. In fact, we prove a
stronger assertion: the exponential decay in expectation of the full
eigenfunction correlator \eqref{eq:main-efc-definition}. This and
\cite[Criterion~2]{PSArea} allow us to deduce the
Area Law for the entanglement entropy of free fermions whose one-body
Hamiltonian is the Schr\"odinger operator \eqref%
{eq:uld-schrodinger}. Note that Bourgain~\cite{BourgainFurstenbergDOS}
used the regularity of the Furstenberg measure to study the integrated
density of states for the Anderson--Bernoulli model, but only for small
i.i.d. potentials.
}

{Throughout the paper, unless stated otherwise, all intervals are closed and bounded
and all functions are measurable. We check measurability explicitly when it is not immediate.}

\subsection{The main results}

\label{subsec:main-results}

We begin with the strict positivity, in fact, a lower bound for the
Lyapunov exponent, a key property of spectral theory of one dimensional
ergodic Schrodinger operator both discrete and continuous \ {\cite%
{AW,Pa-Fi:92}.}

The case of Markov-dependent matrix products (see \eqref%
{eq:main-transfer-product}) and stationary matrix sequences has been studied
extensively \cite{Virtser,Royer,Guivarch,BougerolComparison,Ledrappier}.

{
Under conditions \eqref{eq:uld-gap}--\eqref{eq:uld-observation}, pointwise positivity
of the Lyapunov exponent follows from \cite[Theorem~1]{Virtser} and,
together with continuity in the spectral parameter, would yield a
positive but implicit lower bound on any interval of spectral axis. However, to
the best of our knowledge, continuity of the Lyapunov exponent under assumptions \eqref{eq:uld-gap}--%
\eqref{eq:uld-observation} has not previously been established. The
extension to non-stationary Markov-dependent products in \cite{Goldsheid}
obtains uniform positive growth bounds through compactness and
non-invariance arguments for certain families of matrix distributions. The
case of potentials generated by finite-state Markov chains was considered in
\cite{ADZI}.
}

Our approach is conceptually different. We use the scheme proposed in \cite%
{P80} and developed in \cite[Section~14.A]{Pa-Fi:92} for continuous Schr\"{o}%
dinger operator with smooth hidden Markov potentials. The approach yields two
integral representations for the Lyapunov exponent, one in terms of the distribution of the
Pr\"ufer phase and the other via the Markov operator
explicitly (see \eqref{eq:LE-phase-P} and \eqref{eq:characteristic-defect-formula}, respectively, in
our discrete case) providing, in particular, an important uniform lower
bound \eqref{eq:compact-uniform-positivity} with the factor $1-\rho ^{2}$
without ever appealing to the continuity of the Lyapunov exponent.

For i.i.d. potentials, the pointwise positivity of the Lyapunov exponent is
classical \cite{Furstenberg}. Localisation for arbitrary non-degenerate
distributions with a finite positive moment (see \eqref%
{eq:iid-moment-assumption}), including unbounded atomic distributions, was
established in \cite{CKM}. Further proofs covering unbounded potentials are
given in \cite{Rangamani,MaceraSodin}. Our representation provides a direct
proof of uniform positivity of the Lyapunov exponent in this class as well,
see our Theorem~\ref{th:scalar-positive} \textup{(ii) below}. In that case $%
\rho =0$, and the positive moment assumption \eqref{eq:iid-moment-assumption}
allows us to apply the projective regularity estimates of \cite{GKM}.

Note that, in the i.i.d. case, pointwise positivity of the Lyapunov exponent is sufficient to prove that the spectrum
of \eqref{eq:uld-schrodinger} is pure point, however is insufficient for stronger forms
of localisation.

\begin{theorem}
\label{th:scalar-positive}Let $H_{\omega }$ be the Schr\"{o}dinger operator \eqref{eq:uld-schrodinger} and $L(\lambda)$
its Lyapunov exponent \eqref{eq:uld-le}.

\textup{(i)} Assume that \eqref{eq:uld-gap}--\eqref{eq:uld-observation}
hold in the Markov case \eqref{eq:marpot}. Then, $L(\lambda) < \infty$, $\lambda\in\R$, and
for every interval $I\subset \mathbb{R}$, there exists $%
c_{I}>0$ such that we have
\begin{equation}
\inf_{\lambda \in I}L(\lambda )\geq (1-\rho ^{2})c_{I}>0.
\label{eq:compact-uniform-positivity}
\end{equation}%
In particular, putting
\begin{equation*}
R=3+\Vert V\Vert _{\infty },\qquad \sigma(H_\omega)\subset I_{0}=[-R,R],
\end{equation*}%
we have
\begin{equation*}
\inf_{\lambda \in \mathbb{R}}L(\lambda )\geq \min \left\{ (1-\rho
^{2})c_{I_{0}},\ \log \left( \frac{3+\sqrt{5}}{2}\right) \right\} >0.
\end{equation*}

{\textup{(ii)} Assume that the potential is given by an i.i.d.
sequence with a non-degenerate probability law }$F${\ satisfying %
\eqref{eq:iid-moment-assumption}. Then $L(\lambda )<\infty $ for every $%
\lambda \in \mathbb{R}$, and, moreover, we have
\begin{equation*}
\inf_{\lambda \in \mathbb{R}}L(\lambda )>0.
\end{equation*}%
}
\end{theorem}

We use the Cauchy boundary conditions for \eqref{eq:fde}
\begin{equation}
{u_{1}=\cos \varphi ,\ u_{0}=\sin \varphi, \qquad-\pi/2\le\varphi<\pi/2.}  \label{eq:Cau}
\end{equation}%

{The expectation $\mathbf{E}_{\omega ,\varphi }$ corresponds to the
probability measure $\mathbf{P}_{\omega ,\varphi } := \mathbf P\times d\varphi/\pi$, which is the product of }$%
\mathbf{P}${\ of \eqref{eq:psp} and the normalised Lebesgue measure on }$M$ of %
\eqref{eq:projective-metric}{\ for the initial angle $\varphi $ of \eqref{eq:Cau}.
For each potential and initial angle, the Schr\"{o}dinger dynamics of \eqref{eq:fde} and \eqref{eq:Cau}
determines the phase $\phi _{-j}$ at site $-j$. }

{Regularity of the Lyapunov exponent for independent matrix products was
studied in \cite{LePage}. For Markov-dependent products, continuity and H%
\"{o}lder regularity have been established under uniform geometric
ergodicity assumptions \cite{CDKM,DuarteKlein}. In \cite[Section~4]%
{DuarteKlein}, H\"{o}lder continuity is obtained from uniform large
deviation estimates.
Our criterion for H\"{o}lder continuity of the integrated density of states
and of the Lyapunov exponent applies to ergodic Schr\"{o}dinger operators
and does not require a large deviation estimate. }

{We formulate the regularity result in terms of the projective
directions of the two half-line solutions of \eqref{eq:fde}.
In the angular metric \eqref{eq:projective-metric}, we denote the $r$%
-neighbourhood of the diagonal in $M\times M$ \ by
\begin{equation}
\Delta _{r}:=\{(\phi ,\psi )\in M\times M:d(\phi ,\psi )<r\}.
\label{eq:projective-diagonal-neighbourhood}
\end{equation}%
}

Under assumptions~\eqref{ass:holder-ergodic} and~\eqref{ass:holder-log-moment}
below, Oseledets' theorem \cite{Oseledets} implies, for each fixed $\lambda
\in \Sigma _{\mathrm{sp}}$ with $L(\lambda )>0$ and a.e. $\omega $, that
solutions $u^{+}$ and $u^{-}$ of \eqref{eq:fde} decay exponentially at $+\infty $ and $%
-\infty $, respectively. The two half-line solutions determine the projective directions
\begin{equation}
\theta _{\lambda }^{\pm }(\omega ):=[(u_{0}^{\pm }(\omega ),u_{-1}^{\pm
}(\omega ))^{\mathsf{T}}]\in M.  \label{eq:holder-halfline-directions}
\end{equation}%
Their joint distribution on $M\times M$ is
\begin{equation}
\mu _{\lambda }^{+,-}:=\int_{\Omega }\delta _{(\theta _{\lambda }^{+}(\omega
),\theta _{\lambda }^{-}(\omega ))}\,d\mathbf{P}(\omega ).
\label{eq:holder-joint-projective-measure}
\end{equation}%
We use the same definitions outside the a.s. spectrum $\Sigma _{%
\mathrm{sp}}$ of \eqref{eq:main-almost-sure-spectrum} whenever $L(\lambda
)>0 $.
For the operator of Theorem~\ref{th:scalar-positive}, we prove that, for every $\lambda\in\mathbb R$ and every
fixed initial direction $\Phi_0\in M$, the distributions $\nu_{N,\lambda}^{\Phi_0}$ of
\eqref{eq:intro-finite-projective-measures} converge weakly, as $N\to\infty$, to the distribution of $\theta_\lambda^+$,
the first marginal of $\mu_\lambda^{+,-}$. Moreover, the stationary joint distribution of the phase and the state
of the underlying Markov chain with transition operator \eqref{eq:joint-test-transition} and state distribution $F$
is unique (see Propositions~\ref{prop:markov-stationary-uniqueness}
and~\ref{prop:cont-conditional-measures}).

\begin{theorem}
\label{thm:projective-holder-criterion} Let $H_{\omega }$ be the Schr\"{o}%
dinger operator \eqref{eq:uld-schrodinger}, and let $L$ and $N$ be its
Lyapunov exponent and the Integrated Density of States given by %
\eqref{eq:uld-le} and \eqref{eq:main-ids-counting}. Assume that:

\begin{enumerate}
\item \label{ass:holder-ergodic} The potential in \eqref{eq:uld-schrodinger}
is an ergodic process, i.e., $V_{n}(\omega )=v(T^{n}\omega )$, where $%
v:\Omega \rightarrow \R$ and $T$ is an invertible measure-preserving ergodic
transformation of the probability space $(\Omega ,\mathcal{F},\mathbf{P})$
of\ \eqref{eq:psp}.

\item \label{ass:holder-log-moment} The function $v:\Omega \rightarrow
\mathbb{R}$ is measurable and
\begin{equation}
\int_{\Omega }\log (1+|v(\omega )|)\,d\mathbf{P}(\omega )<\infty .
\label{eq:holder-log-moment-assumption}
\end{equation}

\item \label{ass:holder-positive} There exists an open set $U\subset \mathbb{%
R}$ such that $L(\lambda )>0$ for every $\lambda \in U$.

\item \label{ass:holder-projective} For every interval $I\subset U$,
there exist $C_{I}<\infty $ and $\alpha _{I}>0$ such that the measure %
\eqref{eq:holder-joint-projective-measure} satisfies
\begin{equation}
\mu _{\lambda }^{+,-}(\Delta _{r})\leq C_{I}r^{\alpha _{I}},\qquad 0<r\leq 1,
\label{eq:holder-projective-diagonal}
\end{equation}%
for a.e. $\lambda \in I$.
\end{enumerate}

Then $N$ and $L$ are locally H\"{o}lder continuous on $U$, specifically, for
every interval $I\subset U$, there exist $s_{I}\in (0,1)$ and $%
C_{I}^{\prime }<\infty $ such that
\begin{equation}
|N(\lambda )-N(\lambda ^{\prime })|+|L(\lambda )-L(\lambda ^{\prime })|\leq
C_{I}^{\prime }|\lambda -\lambda ^{\prime }|^{s_{I}},\qquad \lambda ,\lambda
^{\prime }\in I.  \label{eq:projective-holder-conclusion}
\end{equation}
\end{theorem}

\begin{remark}
Theorem~\ref{thm:projective-holder-criterion} applies to ergodic Schr\"{o}%
dinger operators with random or deterministic (dynamically generated)
ergodic potentials, e.g. quasiperiodic or that generated by the shift of
finite type, \emph{i.e., no independence or mixing assumption is required.}
\end{remark}

For the two classes of potentials treated in Theorem~\ref{th:scalar-positive}
we obtain the following corollary.

\begin{corollary}
\label{thm:holder-ids-le} Let $H_{\omega }$ of \eqref{eq:uld-schrodinger}
have either Markov or hidden Markov potentials satisfying \eqref{eq:uld-gap}%
--\eqref{eq:uld-observation}, or i.i.d.\
potentials with a non-degenerate real distribution satisfying %
\eqref{eq:iid-moment-assumption}. Then, for every interval $I\subset
\mathbb{R}$, there exists $\alpha _{I}\in (0,1]$ such that, for every $%
0<s<\alpha _{I}$, there exists $C_{I,s}<\infty $ with
\begin{equation}
|N(\lambda )-N(\lambda ^{\prime })|+|L(\lambda )-L(\lambda ^{\prime })|\leq
C_{I,s}|\lambda -\lambda ^{\prime }|^{s},\qquad \lambda ,\lambda
^{\prime }\in I.  \label{eq:holder-ids-le}
\end{equation}
\end{corollary}

Our proof of Theorem~\ref{thm:projective-holder-criterion}\ provides a direct
connection between projective and spectral regularity. We use the
small-interval estimate of \cite[Lemma~2]{SS},
\begin{equation}
\widehat{N}([\lambda -r,\lambda +r])\leq (2r)^{s}\mathbf{E}_{\mathbf{P}%
}|(G_{\omega })_{00}(\lambda +ir)|^{s},\qquad 0<s<1,
\label{eq:cont-intro-small-interval}
\end{equation}%
where $\widehat{N}$ is the Integrated Density of States measure associated
with \eqref{eq:main-ids-counting}, and
\begin{equation*}
(G_{\omega })_{mn}(z)=((H_{\omega }-z)^{-1})_{mn},\;m,n\in \Z,\;\operatorname{Im}
z\neq 0,
\end{equation*}
is the Green function of $H_{\omega }$.

H\"{o}lder regularity of the joint measure $\mu _{\lambda }^{+,-}$ of \eqref%
{eq:holder-joint-projective-measure} near the diagonal \eqref{eq:projective-diagonal-neighbourhood} yields a
fractional-moment bound for the real boundary values of the diagonal Green
function. To pass from the real axis to a strip $|\mathrm{Im}\, z| \leq r$, we use Lemma~\ref{lem:cont-Borel-Poisson}, which we consider to be of independent interest.
For the Stieltjes transform $G$ of any nonzero finite positive measure, the
lemma provides a Poisson representation of $\operatorname{Re} ((-iG)^{s})$, $0<s<1$,
throughout the upper half-plane.
Applying this representation to $(G_{\omega})_{00}(\,\cdot \,)$ yields the required bound for every $r>0$, uniformly
for centres in each compact subinterval of $U$.

\smallskip

We next use H\"{o}lder regularity of the distribution of the right half-line
Oseledets direction $\theta _{\lambda }^{+}$ of %
\eqref{eq:holder-halfline-directions} to estimate deviations of $\log \Vert
M_{n}(\lambda )e\Vert $ from $nL(\lambda )$ for an arbitrary fixed unit
vector $e$.

Exponential large deviation estimates for Markov-dependent matrix products
have been established under several forms of the so-called geometric ergodicity and
assumptions on the matrix action in \cite{BougerolLimits,Fuh,DuarteKlein}.
Our estimates use the $L^{2}(F)$ gap condition \eqref{eq:uld-gap}
and a bounded nonconstant potential \eqref{eq:uld-observation}.
The estimates are uniform in the spectral parameter on the whole spectrum
and, for the action on a vector, in the prescribed direction; see
\eqref{eq:uld-main}--\eqref{eq:uld-vector-main}. 

The relation to earlier Markov large deviation results is discussed in Appendix~\ref{sec:ldt-comparison-appendix}.
In particular,  we give an example of a stationary Markov chain satisfying
\eqref{eq:uld-gap} for which the transition probabilities and the stationary distribution are mutually singular
for every initial state and after any finite number of steps.
Thus, none of the above-mentioned large deviation theorems applies to this chain,
whereas our Theorem~\ref{thm:uld} applies to every bounded
non-constant potential of \eqref{eq:marpot} generated by this chain.

{Exponential large-deviation estimates for i.i.d. matrix products are classical \cite{LePage}.
For applications to one-dimensional Schr\"odinger operators with independent
and identically distributed potentials, see \cite{BucajEtAl,Rangamani,MaceraSodin,Zieber}, where the estimates are uniform on
compact spectral intervals, namely \emph{locally uniform}. }

On the other hand, our large deviation estimates in the independent case are \emph{globally uniform}, namely,
hold uniformly over the whole real line for every non-degenerate
distribution satisfying \eqref{eq:iid-moment-assumption}.

\begin{theorem}
\label{thm:uld} Let $H_{\omega }$ be defined by \eqref{eq:uld-schrodinger},
with either Markov or hidden Markov potentials satisfying \eqref{eq:uld-gap}%
--\eqref{eq:uld-observation}, or i.i.d.\
potentials with a non-degenerate real distribution satisfying %
\eqref{eq:iid-moment-assumption}. Then, for every $\varepsilon >0$ there
exist $C_{\varepsilon }<\infty $ and $c_{\varepsilon }>0$ such that, for
every $n\geq 1$ we have
\begin{equation}
\sup_{\lambda \in I}\mathbf{P}\left\{ \left\vert \log \Vert M_{n}(\lambda
)\Vert -nL(\lambda )\right\vert >\varepsilon nL(\lambda )\right\} \leq
C_{\varepsilon }e^{-c_{\varepsilon }n}  \label{eq:uld-main}
\end{equation}%
and%
\begin{equation}
\sup_{\substack{ \lambda \in I \\ e\in \mathbb{R}^{2},\ \Vert e\Vert =1}}%
\mathbf{P}\left\{ \left\vert \log \Vert M_{n}(\lambda )e\Vert -nL(\lambda
)\right\vert >\varepsilon nL(\lambda )\right\} \leq C_{\varepsilon
}e^{-c_{\varepsilon }n},  \label{eq:uld-vector-main}
\end{equation}%
where in the Markov and hidden Markov cases, $I\subset \R$ is any fixed
interval, and $C_{\varepsilon }, c_{\varepsilon} $ may also depend on $I$,
while in the independent case $I=\mathbb{R}$.
\end{theorem}

On each interval $I$ of spectral axis, the Lyapunov exponent is bounded
above by submultiplicativity and bounded away from zero by Theorem~\ref{th:scalar-positive}.
Thus \eqref{eq:uld-main} and \eqref{eq:uld-vector-main}
are equivalent on $I$ to the estimates with $\varepsilon n$ in place of $\varepsilon nL(\lambda )$.

\medskip

We will now consider the eigenfunction correlator introduced by Aizenman \cite%
{Aizenman94,AW}
\begin{equation}  \label{eq:main-efc-definition}
Q_I^\omega(m,n) =\sup_{\substack{ \varphi\in C(\mathbb{R})  \\ %
\|\varphi\|_\infty\le1}} \left|\left\langle\delta_m,
\varphi(H_\omega)\chi_I(H_\omega)\delta_n\right\rangle\right|, \qquad m,n\in%
\mathbb{Z},
\end{equation}
where $I\subset\mathbb{R}$ is a Borel set and $\{\delta_n\}_{n\in\Z}$ is the canonical
basis of $\ell^2(\Z)$. If the spectrum of $H_\omega$ is pure point
with eigenfunctions $\{\psi_j\}_{j}$ and eigenvalues $\{\lambda_j\}_j$, then
we have
\begin{equation}  \label{eq:qpp}
Q_I^\omega(m,n)=\sum_{\lambda_j\in I} |\psi_j(m)|\,|\psi_j(n)|.
\end{equation}

We will next prove exponential decay in expectation of $Q_I^\omega$ of
\eqref{eq:main-efc-definition} -- \eqref{eq:qpp}. This estimate
controls several important spectral properties, in particular exponential
dynamical localisation in expectation, see e.g. \cite{AW}.

Localisation for Schr\"odinger operators with correlated potentials was studied by
perturbative methods and through dynamical assumptions on the potential
\cite{ChulaevskySpencer,BourgainSchlag,SadelSchulzBaldes}. For potentials generated by subshifts of finite type,
spectral and dynamical localisation were proved in
\cite{ADZI,ADZII}, with possible exceptional energies.
Related results on localisation for measurable block
factors of i.i.d.\ variables were obtained in
\cite{DGK}. These models need not satisfy our norm
condition \eqref{eq:uld-gap}.

{
We will apply the finite-volume method of \cite{PSArea},
using the uniform large deviation estimates
\eqref{eq:uld-main}--\eqref{eq:uld-vector-main}
and the following consequence of \eqref{eq:uld-gap}.
}

For random variables $X,Y$, we define their maximal
correlation by
\[
 \rho_{\mathrm{max}}(X;Y)
 =\sup_{\substack{
 \E\{f(X)\}=\E\{g(Y)\}=0\\
 \E\{f(X)^2\}=\E\{g(Y)^2\}=1}}
 \left|\E\{f(X)g(Y)\}\right|,
\]
where we take real measurable functions $f,g$.
For the stationary Markov chain, we have
$\E_{\Prob}\{f(X_0)g(X_n)\}=F(fP^ng)$.
Taking the supremum over $f,g$, we obtain
\[
 \rho_{\mathrm{max}}(X_0;X_n)
 =\left\|P^n\big|_{L^2_0(F)}\right\|
 \le\rho^n,\qquad n\ge1.
\]
{
It follows from the Markov property that we have the same bound for square-integrable functions of
$\{X_j\}_{j\le0}$ and $\{X_j\}_{j\ge n}$ with zero mean and unit second moment.
} Thus, combining the above with Theorem~\ref{thm:uld}, we are able to control  resonances
in distant boxes and obtain the following estimate on the whole spectrum.

{The next theorem provides the exponential decay in expectation of the
eigenfunction correlator for both Markov and i.i.d. potentials.
Even in the latter case, we are not aware of an
earlier bound of this form valid for every non-degenerate distribution with
a finite positive moment. }

\begin{theorem}
\label{thm:complete-localisation} Let $H_{\omega }$ be defined by %
\eqref{eq:uld-schrodinger}, with either Markov or hidden Markov potentials
satisfying \eqref{eq:uld-gap}--\eqref{eq:uld-observation}, or independent
and identically distributed potentials with a non-degenerate real
distribution satisfying \eqref{eq:iid-moment-assumption}. Then there exist $%
C<\infty $ and $c>0$ such that

(i)%
\begin{equation}
\mathbf{E}_{\mathbf{P}}\{Q_{\mathbb{R}}^{\omega }(m,n)\}\leq
Ce^{-c|m-n|},\qquad m,n\in \mathbb{Z},  \label{eq:efc-decay}
\end{equation}%
where $Q_{\mathbb{R}}^{\omega }$ is the eigenfunction correlator of %
\eqref{eq:main-efc-definition} with $I=\mathbb{R}$.

(ii)
\begin{equation}
\mathbf{E}_{\mathbf{P}}\left\{ \sup_{t\in \mathbb{R}}\left\vert \langle
\delta _{m},e^{-itH_{\omega }}\delta _{n}\rangle \right\vert \right\} \leq
Ce^{-c|m-n|},  \label{eq:edl}
\end{equation}%
i.e., the exponential dynamical localisation in expectation holds on the
whole spectral axis, in particular, for the unbounded spectrum in the i.i.d.\ case.
\end{theorem}

For i.i.d. potentials, exponential decay of $\mathbf{E}_{\mathbf{P}}\{Q_{{I}}^{\omega}\}$
for bounded potentials was proved in \cite{GeZhao,Macera2024}.
Under a positive moment assumption, \cite{MaceraSodin}
establishes a.s. correlator bounds on compact spectral intervals. The
works of \cite{Zieber,Hurtado} extend spectral localisation to unbounded
distributions under moment assumptions. On the other hand, our estimate \eqref{eq:efc-decay}
is uniform over the whole spectrum and requires no regularity of the single-site
distribution.

{Our last result concerns the entanglement entropy of free
fermions whose one-body Hamiltonian is the Schr\"odinger operator
\eqref{eq:uld-schrodinger}, with either of the two classes of
potentials considered here.  }

Recall the corresponding definitions. For any %
$\varepsilon_{F}\in \mathbb{R}$ (known as the Fermi energy), we denote by $%
\Pi _{\varepsilon _{F}}$ the spectral projection of $H_{\omega }$
corresponding to the interval $(-\infty,\varepsilon _{F}]$. %
Given a finite box
$\Lambda \subset \mathbb{Z}$, we denote by $\chi
_{\Lambda }$ the coordinate projection onto $\ell ^{2}(\Lambda )$ and set
\begin{equation}
\Pi _{\varepsilon _{F}}=\chi _{(-\infty ,\varepsilon _{F}]}(H_{\omega
}),\qquad \Pi _{\varepsilon _{F},\Lambda }=\chi _{\Lambda }\Pi _{\varepsilon
_{F}}\chi _{\Lambda }\big|_{\ell ^{2}(\Lambda )}.
\label{eq:main-fermi-projection}
\end{equation}%
The ground-state entanglement entropy of free fermions is then
\begin{equation}
\begin{gathered} S_{\Lambda,\varepsilon_F}(\omega)
=\operatorname{Tr}_{\ell^2(\Lambda)}h(\Pi_{\varepsilon_F,\Lambda}),\\
h(t)=-t\log t-(1-t)\log(1-t), \qquad h(0)=h(1)=0. \end{gathered}
\label{eq:entropy-definition}
\end{equation}%

\begin{corollary}
\label{cor:area-law-markov} Under the assumptions of Theorem~\ref%
{thm:complete-localisation}, for every $\varepsilon_F\in\mathbb{R}$,
\begin{equation}  \label{eq:area-law-main}
\lim_{N\to\infty} \mathbf{E}_{\mathbf{P}}\{S_{[-N,N],\varepsilon_F}\} =
S_\infty(\varepsilon_F)<\infty.
\end{equation}
\end{corollary}

The relation between spectral properties of one-body
Hamiltonians and entanglement entropy has been studied extensively, see
\cite{EPS,ANSS,LSSMagnetic,Pf-So:18,So:17} and references therein.
By \cite[Criterion~2]{PSArea}, the eigenfunction correlator
estimate \eqref{eq:efc-decay} of Theorem~\ref{thm:complete-localisation}
implies the Area Law. In particular, the part of the theorem treating
the i.i.d.\ case applies at every Fermi energy
$\varepsilon_F \in \mathbb{R}$ and to an arbitrary non-degenerate
i.i.d.\ potential satisfying \eqref{eq:iid-moment-assumption}, hence
including unbounded and discrete probability laws.

\section*{Acknowledgements}

M.~Shamis would like to thank I.~Krasovsky from the bottom of her
heart for his ``strikingly naive'' question: ``But how do you know that the radial term in the formula for the
Lyapunov exponent tends to zero?'', which gave rise to the entire
present work.

\medskip

\textit{Statement on the use of artificial intelligence.}
ChatGPT (6.1 Sol) was used for LaTeX transcription and editing,
mostly for the conversion of handwritten material into LaTeX,
for linguistic corrections, proofreading, and bibliographic searches.
All the mathematical ideas and arguments are of the authors.

\section{Preliminaries}
\label{sec:preliminaries}

{
We first specify the operator domain, allowing
for the unbounded i.i.d.\ potentials
considered below. For a real potential
$\{V_n(\omega)\}_{n\in\mathbb Z}$, let
\[
 (D_{V_\omega}u)_n:=V_n(\omega)u_n.
\]
The operator $H_\omega$ of
\eqref{eq:uld-schrodinger} is defined on
\begin{equation}\label{eq:loc-unbounded-domain}
 \mathcal D(H_\omega)
 =
 \mathcal D(D_{V_\omega})
 :=
 \left\{
 u\in\ell^2(\mathbb Z):
 \sum_{n\in\mathbb Z}
 |V_n(\omega)u_n|^2<\infty
 \right\}.
\end{equation}
The multiplication operator $D_{V_\omega}$
is self-adjoint on this domain.
Since the nearest-neighbour part is bounded
and self-adjoint, $H_\omega$ is self-adjoint
on the same domain.
Finitely supported sequences form a core.

The half-line operators are defined in the
same way, with Dirichlet boundary conditions.

Recall that $\E_{\Prob}$ denotes the expectation w.r.t. the stationary measure $\Prob$, see \eqref{eq:psp}.
In the Markov and hidden Markov cases, we write $F(h)=\int_S h\,dF$ and denote the $L^2(F)$ norm
by $\|\cdot\|_2$.
}

For the operator $P$ in \eqref{eq:markov-operator},
assumption \eqref{eq:uld-gap} means that
\begin{equation}\label{eq:norm-gap}
 \|Ph\|_2\le\rho\|h\|_2,
 \qquad h\in L^2_0(F),\qquad \rho<1.
\end{equation}
Since $P\mathbf1=P^*\mathbf1=\mathbf1$, both operators preserve the orthogonal decomposition
\[
 L^2(F)=\mathbb C\mathbf1\oplus L^2_0(F),
\]
where $\mathbf1$ is the constant function equal to one. We apply \eqref{eq:norm-gap} to
$h-F(h)\mathbf1$ and obtain
\begin{equation}\label{eq:gap-norm-defect}
\begin{aligned}
 \|h\|_2^2-\|Ph\|_2^2
 &=\|h-F(h)\mathbf1\|_2^2
   -\|P(h-F(h)\mathbf1)\|_2^2\\&
 \ge(1-\rho^2)\|h-F(h)\mathbf1\|_2^2.
\end{aligned}
\end{equation}

Since $S$ is a standard Borel space, that is, isomorphic as a measurable space to a Borel subset
of a compact metric space, we can choose the conditional distribution of $X_{n-1}$ given $X_n=v$
as a transition kernel $K^\leftarrow(v,dw)$
\begin{equation}\label{eq:reversed-kernel}
 dF(v)K(v,dw)=dF(w)K^\leftarrow(w,dv),
\end{equation}
and if  $f,h$ are bounded, we have
\[
 \int_S\overline{f(v)}(Ph)(v)\,dF(v)
 =\int_S h(w)
   \left(\int_S\overline{f(v)}K^\leftarrow(w,dv)\right)dF(w).
\]
Thus, for every bounded function $a$, the adjoint Markov operator is given by
\begin{equation}\label{eq:adjoint-markov-operator}
 (P^*a)(v)=\int_S a(w)K^\leftarrow(v,dw).
\end{equation}
In particular,
\begin{equation}\label{eq:reversed-gap}
\left\|P^*\big|_{L^2_0(F)}\right\|
 =\left\|P\big|_{L^2_0(F)}\right\|=\rho.
\end{equation}

We next derive the property of exponential mixing of $\{X_n(\omega)\}_{n\in\Z}$. %
Indeed, given $h,f\in L^2(F)$, we denote
\[
 f^\circ = f - F(f)\mathbf 1, \quad  h^\circ = h - F(h)\mathbf 1
\]
then, the Markov property and \eqref{eq:norm-gap} imply for every $n\geq 1$
\begin{equation}\label{eq:state-mixing}
 \begin{aligned}
 \left|\E_{\Prob}\{h(X_0)f(X_n)\}-F(h)F(f) \right|%
 =&\left|\int_S  h^\circ P^n f^\circ\,dF\right| \le%
 \rho^n\| h^\circ\|_2\| f^\circ\|_2.
 \end{aligned}
\end{equation}
Realise the stationary chain $\{X_n(\omega)\}_{n\in\Z}$ on its path space
\begin{equation}\label{eq:prelim-trajectory-shift}
 \Omega=S^{\mathbb Z},\qquad X_j(\omega)=\omega_j,
 \qquad (\sigma\omega)_j=\omega_{j+1}.
\end{equation}
with stationary trajectory measure again denoted by $\Prob$.
The left shift $\sigma$ is invertible and preserves $\Prob$.

Let $A$ depend on $X_{-r},\ldots,X_0$, and let $B$ depend on
$X_0,\ldots,X_s$, where $r,s\ge0$. We set
\[
 h_A(v)=\Prob(A\mid X_0=v),\qquad
 h_B(v)=\Prob(B\mid X_0=v),
\]
then, it follows from the stationarity and the Markov property that
\[
 \mathbf P(A\cap\sigma^{-n}B) =\int_S h_A(v)(P^nh_B)(v)\,dF(v).
\]
Applying \eqref{eq:state-mixing} to $h_A,h_B$, we obtain
\begin{equation}\label{eq:prelim-cylinder-mixing}
 \begin{aligned}
 &\left|
 \mathbf P(A\cap\sigma^{-n}B)-\mathbf P(A)\mathbf P(B)
 \right|%
 \le
 \rho^n\|h_A-\mathbf P(A)\|_2
       \|h_B-\mathbf P(B)\|_2
 \le\rho^n.
 \end{aligned}
\end{equation}
By shifting the two finite blocks, we obtain the exponential mixing property for any events depending on finitely many coordinates.

For arbitrary events $A,B$ and $\delta>0$, choose events $C,D$ depending on finitely many coordinates
such that
\[
 \mathbf P(A\triangle C)+\mathbf P(B\triangle D)<\delta.
\]
Then stationarity implies
\[
 \begin{aligned}
 &\left|
 \mathbf P(A\cap\sigma^{-n}B)-\mathbf P(A)\mathbf P(B)
 \right| %
 \le
 \left|
 \mathbf P(C\cap\sigma^{-n}D)-\mathbf P(C)\mathbf P(D)
 \right|+2\delta,
 \end{aligned}
\]
and letting $n\to\infty$ and then $\delta\downarrow0$, we conclude that
\begin{equation}\label{eq:prelim-trajectory-mixing}
 \mathbf P(A\cap\sigma^{-n}B)
 \longrightarrow\mathbf P(A)\mathbf P(B),
 \qquad n\to\infty,
\end{equation}
for all events $A,B\subset\Omega$.

Thus, the shift $\sigma$ is mixing, and for events depending on finitely many coordinates the rate of convergence
in \eqref{eq:prelim-trajectory-mixing} is exponential in view of \eqref{eq:prelim-cylinder-mixing}.
Note that taking $B=A$ for a $\sigma$-invariant event $A$ immediately implies ergodicity.

For the transfer matrices of \eqref{eq:main-transfer-product}, we
extend the notation to reverse propagation by setting
\[
 \Phi^\lambda_{k,\ell}=(\Phi^\lambda_{\ell,k})^{-1},\qquad k>\ell.
\]
Then every solution \eqref{eq:fde},
satisfies
\begin{equation}\label{eq:prelim-solution-transfer}
 \begin{pmatrix}u_\ell\\u_{\ell-1}\end{pmatrix}
 =\Phi^\lambda_{k,\ell}
   \begin{pmatrix}u_k\\u_{k-1}\end{pmatrix},
 \qquad k,\ell\in\mathbb Z.
\end{equation}
In particular, \eqref{eq:prelim-solution-transfer} applies when
either endpoint is negative.

{For an interval $I\subset\mathbb R$, we define
\begin{equation}\label{eq:uld-integrable-envelope}
 W_I(v):=
 \log\left(2+\sup_{\lambda\in I}|\lambda|+|v|\right).
\end{equation}
The matrices in \eqref{eq:uld-transfer} satisfy
\begin{equation}\label{eq:prelim-general-step-bound}
 \|A_{\lambda,j}(\omega)\|
 \le2+|\lambda|+|V_j(\omega)|
 \le e^{W_I(V_j(\omega))},
 \qquad \lambda\in I.
\end{equation}
Under either set of assumptions \eqref{eq:iid-moment-assumption}, \eqref{eq:marpot}, we have %
\begin{equation}\label{eq:prelim-log-envelope-moment}
 \mathbf E_{\mathbf P}W_I(V_0)^2<\infty.
\end{equation}
For bounded potentials this is immediate.
Under \eqref{eq:iid-moment-assumption}, it follows from
\[
 \log^2\left(2+\sup_{\lambda\in I}|\lambda|+|v|\right)
 \le C_{I,\delta}(1+|v|^\delta),
 \qquad v\in\mathbb R,
\]
where $\delta>0$ is the exponent in that assumption.
}

In the Markov and hidden Markov cases, we write
\begin{equation}\label{eq:markov-one-step-matrix}
 A_\lambda(v):=
 \begin{pmatrix}
  \lambda-V(v)&-1\\
  1&0
 \end{pmatrix},
 \qquad
 A_{\lambda,n}(\omega)=A_\lambda(X_n(\omega)).
\end{equation}
For an interval $I\subset\mathbb R$, put
\begin{equation}\label{eq:one-step-bound}
 B_I=\log\left(2+\sup_{\lambda\in I}|\lambda|+\|V\|_\infty\right).
\end{equation}
The one-step matrices of \eqref{eq:markov-one-step-matrix} and their products
satisfy, for $\lambda\in I$,
\begin{equation}\label{eq:uniform-step-norms}
 \|A_\lambda(v)\|,\ \|A_\lambda(v)^{-1}\|\le e^{B_I},
 \qquad \|\Phi^\lambda_{k,\ell}\|\le e^{B_I|\ell-k|}.
\end{equation}
The one-step estimates hold for $F$-a.e. $v$, and the product
estimate holds $\Prob$-a.s.

{
By ergodicity and the integrability in
\eqref{eq:prelim-log-envelope-moment} and \eqref{eq:one-step-bound},
Kingman's subadditive ergodic theorem implies the a.s.
limit in \eqref{eq:uld-le}, which is constant by ergodicity.
Since $\det M_n(\lambda)=1$ and
$M_n(\lambda)=\Phi^\lambda_{0,n}$,
\eqref{eq:uniform-step-norms} yields
\begin{equation}\label{eq:prelim-le-upper-bound}
 0\le L(\lambda)\le B_I,\qquad \lambda\in I.
\end{equation}
}

\section{A representation of the Lyapunov exponent in terms of Pr\"ufer phases}
\label{sec:lyapunov-proof}

In this section, $V_n(\omega)=V(X_n(\omega))$, i.e. here we are dealing with the Markov case.

We first derive a representation of the Lyapunov exponent
\eqref{eq:uld-le} in terms of phase distributions, using an analogue of Pr\"ufer
(polar) variables for finite-difference equations. This representation may be of independent interest.

Throughout this section, we use $M$, $d$ and $B_r(z)$
as defined in \eqref{eq:projective-metric}--\eqref{eq:projective-balls}.

\subsection{Pr\"ufer variables for finite-difference equations and logarithmic growth}
\label{subsec:prufer-logarithmic-growth}

Let us fix $\lambda\in\mathbb R$ and consider the solution
of \eqref{eq:fde} with the Cauchy boundary conditions \eqref{eq:Cau}.

For this solution, we define
\begin{equation}\label{eq:prufer-data}
 Q_n=(u_n^2+u_{n+1}^2)^{1/2},\qquad Q_0=1,
 \qquad
 \xi_n=\frac{u_n}{u_{n+1}}
 \in\widehat{\mathbb R}=\mathbb R\cup\{\infty\}.
\end{equation}
If two consecutive coordinates were zero,
we could use \eqref{eq:fde}
to conclude that the solution is identically zero,
contrary to \eqref{eq:Cau}.
Thus $Q_n>0$ for every $n$, and we set
$\xi_n=\infty$ when $u_{n+1}=0$.

Applying \eqref{eq:fde} at site $n+1$,
we obtain
\begin{equation}\label{eq:reverse-riccati-recursion}
 \xi_n=\lambda-V(X_{n+1})-\xi_{n+1}^{-1}.
\end{equation}
Let us choose $\beta\in(0,\pi)$ and write
\begin{equation}\label{eq:scalar-backward-phase}
 \xi_n
 =\frac{\cos(\phi_n+\beta)}{\cos\phi_n}
 =\cos\beta-\sin\beta\tan\phi_n,
 \qquad\phi_n\in M.
\end{equation}
Since $\sin\beta\ne0$, we can recover $\phi_n$
uniquely from $\xi_n$, including $\xi_n=\infty$.
The zero and pole in \eqref{eq:scalar-backward-phase}
are $\pi/2-\beta$ and $\pi/2$, respectively.

We substitute
\[
 \xi_{n+1}^{-1}
 =\cos\beta+\sin\beta\tan(\phi_{n+1}+\beta)
\]
into \eqref{eq:reverse-riccati-recursion}
and solve for $\tan\phi_n$
\begin{equation}\label{eq:scalar-phase-recursion}
 \tan\phi_n
 =\tan(\phi_{n+1}+\beta)+c_\lambda(X_{n+1}),
 \quad
 c_\lambda(v)
 =\frac{V(v)-\lambda+2\cos\beta}{\sin\beta}.
\end{equation}
For fixed $\lambda$, we abbreviate $c_\lambda$ to $c$
and define
\begin{equation}\label{eq:phase-map}
 T_{c(v)}(\phi)
 =\arctan\bigl(\tan(\phi+\beta)+c(v)\bigr)\pmod\pi.
\end{equation}
At $\phi=\pi/2-\beta$, we set
$T_{c(v)}(\phi)=\pi/2\pmod\pi$,
so that $T_{c(v)}$ is continuous on $M$.
Thus
\begin{equation}\label{eq:ph-rec}
\phi_n=T_{c(X_{n+1})}\phi_{n+1}.
\end{equation}

We follow the solution backwards from the Cauchy boundary conditions
\eqref{eq:Cau} and write
\begin{equation}\label{eq:phase-time-variables}
 \theta_n=\phi_{-n},\qquad Z_n=X_{-n},\qquad n\ge0.
\end{equation}
The phase recursion becomes (cf. \eqref{eq:ph-rec})
\begin{equation}\label{eq:phase-time-recursion}
 \theta_{n+1}=T_{c(Z_n)}\theta_n.
\end{equation}
It follows from \eqref{eq:Cau} that  $\xi_0=u_0/u_1=\tan\varphi$,
hence each Cauchy angle $\varphi$
of \eqref{eq:Cau} determines the initial phase $\theta_0$ by
\begin{equation}\label{eq:initial-phase}
 \cos\beta-\sin\beta\tan\theta_0=\tan\varphi.
\end{equation}

For the same Cauchy solutions, the Oseledets multiplicative ergodic theorem \cite{Oseledets,AvilaBochi}, \cite[Proposition~11.2]{Pa-Fi:92}
applied to \eqref{eq:prelim-solution-transfer} yields
\begin{equation}\label{eq:cauchy-top-exponent}
 n^{-1}\log Q_{-n}(\omega,\varphi)\longrightarrow L(\lambda)
\end{equation}
for  a.e. $\varphi$, $\Prob$-a.s. in $\omega$.
The limit is the Lyapunov exponent of \eqref{eq:uld-le} and is
independent of both $\varphi$ and $\omega$.
For $\lambda$ in an interval $I$,
\eqref{eq:uniform-step-norms} yields
\begin{equation}\label{eq:cauchy-bounded-growth}
 \left|n^{-1}\log Q_{-n}(\omega,\varphi)\right|\le B_I.
\end{equation}
Hence the dominated convergence theorem implies
\begin{equation}\label{eq:cauchy-mean-growth}
 \lim_{n\to\infty}n^{-1}
 \E_{\Prob}\{\log Q_{-n}(\omega,\varphi)\}=L(\lambda)
\end{equation}
for the same initial angles.

For the passage to a stationary joint distribution, we shall use
the one-step logarithmic change of $Q_n$.
We have from \eqref{eq:prufer-data} and \eqref{eq:reverse-riccati-recursion}
\begin{equation}\label{eq:one-step-telescope}
 \frac{Q_{n-1}^2}{Q_n^2}
 =\xi_{n-1}^2\frac{1+\xi_{n-1}^{-2}}{1+\xi_n^{-2}} =\frac{\xi_n^2+((\lambda-V(X_n))\xi_n-1)^2}{1+\xi_n^2}.
\end{equation}
Assume first that $u_{n-1},u_n,u_{n+1}\ne0$ and use
\eqref{eq:scalar-backward-phase} to obtain an expression defined at
every point of $M$. Introducing
\begin{equation}\label{eq:phase-logarithmic-increment}
 h_\lambda(\phi,v)
 =\frac12\log
 \frac{\cos^2(\phi+\beta)
       +((\lambda-V(v))\cos(\phi+\beta)-\cos\phi)^2}
      {\cos^2\phi+\cos^2(\phi+\beta)},
\end{equation}
and noting that it is continuous in $\phi$ and measurable in $v$, we obtain the relation
\begin{equation}\label{eq:radial-increment}
 \log\frac{Q_{n-1}}{Q_n}=h_\lambda(\phi_n,X_n).
\end{equation}
That equality also holds when one coordinate of the solution vanishes,
since the two sides extend continuously to such directions.

Moreover, using \eqref{eq:fde} with $b=\lambda-V(X_n)$, we obtain
\[
 \begin{aligned}
 Q_{n-1}
 &=\sqrt{u_n^2+(bu_n-u_{n+1})^2}
 \le Q_n+|b|\,|u_n|
 \le(1+|b|)Q_n,\\
 Q_n
 &=\sqrt{u_n^2+(bu_n-u_{n-1})^2}
 \le Q_{n-1}+|b|\,|u_n|
 \le(1+|b|)Q_{n-1}.
 \end{aligned}
\]
We divide by $Q_n$ and $Q_{n-1}$, respectively,  take logarithms, and combine with
\eqref{eq:radial-increment}, to get
\begin{equation}\label{eq:phase-logarithmic-increment-bound}
 \left|\log\frac{Q_{n-1}}{Q_n}\right|
 =|h_\lambda(\phi_n,X_n)|
 \le\log(1+|\lambda-V(X_n)|)\le B_I,
\end{equation}
uniformly for $\lambda\in I$ and $\phi\in M$ for $F$-a.e.\ $v$.

We now sum \eqref{eq:radial-increment} at the sites
$0,-1,\ldots,1-N$ and use $Q_0=1$ to obtain
\begin{equation}\label{eq:radial-increment-sum}
 \log Q_{-N}
 =\sum_{n=0}^{N-1}h_\lambda(\theta_n,Z_n),
\end{equation}
where $\theta_n,Z_n$ are defined in
\eqref{eq:phase-time-variables}.

\subsection{Finite-step joint distributions}
\label{sec:phase-laws}

To average \eqref{eq:radial-increment-sum}, we choose
the initial Cauchy angle $\varphi$ of \eqref{eq:Cau}
independently of the chain, with normalised Lebesgue
measure on $[-\pi/2,\pi/2)$, and use the product measure
\begin{equation}\label{eq:initial-angle-product-law}
 d\mathbb P(\omega,\varphi)
 =d\mathbf P(\omega)\otimes \frac{d\varphi}{\pi}.
\end{equation}
The corresponding expectation is denoted by $\E_{\omega,\varphi}$.

The projective change of variable \eqref{eq:scalar-backward-phase},
with the initial relation \eqref{eq:initial-phase}, makes $\theta_0$
a %
function of $\varphi$. Then every $\theta_n$, defined by recursion
\eqref{eq:phase-time-recursion}, is obtained by a
finite composition of measurable maps.

We denote the joint distribution
of $(\theta_n,Z_n)$ under \eqref{eq:initial-angle-product-law} by
$\mathcal P_n$, and the distribution $\E_{\omega,\varphi}\{\delta_{\theta_n}\}$ of $\theta_n$ by $\nu_n$,
where $\delta_z$ denotes the Dirac probability measure at $z\in M$.
For every bounded function $H$ on $M\times S$ and a Borel set $B\subset M$, we have
\begin{equation}\label{eq:joint-law-expectation}
 \int_{M\times S}H(\phi,v)\,\mathcal P_n(d\phi,dv)
 =\E_{\omega,\varphi}\{H(\theta_n,Z_n)\},
 \quad \nu_n(B)=\mathcal P_n(B\times S).
\end{equation}

It follows from stationarity of the chain that $F$ is the distribution of $Z_n=X_{-n}$ for every $n\geq 0$ in
\eqref{eq:phase-time-variables}. Rokhlin's disintegration theorem
therefore yields %
\begin{equation}\label{eq:joint-laws}
 \mathcal P_n(d\phi,dv)=\mu_{n,v}(d\phi)\,dF(v),
 \quad \nu_n=\int_S\mu_{n,v}\,dF(v),
\end{equation}
where $\mu_{n,v}$ is the conditional distribution of $\theta_n$
given $Z_n=v$.
In particular, we have
\begin{equation}\label{eq:initial-phase-distribution}
 \nu_0=\E_{\omega,\varphi}\{\delta_{\theta_0(\varphi)}\}
 =\int_{-\pi/2}^{\pi/2}\delta_{\theta_0(\varphi)}
    \,\frac{d\varphi}{\pi},
\end{equation}
with $\theta_0(\varphi)$ determined by \eqref{eq:initial-phase}.
The initial angle $\varphi$ is independent of the chain, thus
$\mathcal P_0=\nu_0\otimes F$. %

The chain $\{Z_n\}=\{X_{-n}\}$ has transition kernel $K^\leftarrow$ of
\eqref{eq:reversed-kernel}. Given $Z_n$, the next state $Z_{n+1}$
is conditionally independent of the initial angle $\varphi$ and of
the states already used to determine $\theta_n$, thus
\eqref{eq:phase-time-recursion} implies
\begin{equation}\label{eq:finite-joint-transition}
 \begin{aligned}
 \int H\,d\mathcal P_{n+1}
 &=\int_S dF(v)\int_M d\mu_{n,v}(\phi)
   \int_S K^\leftarrow(v,dw)H(T_{c(v)}\phi,w)\\
 &=\int_S dF(w)\int_S K(w,dv)
   \int_M H(T_{c(v)}\phi,w)\,d\mu_{n,v}(\phi),
 \end{aligned}
\end{equation}
where the second equality follows from \eqref{eq:reversed-kernel}.
Uniqueness in Rokhlin's disintegration theorem yields
\begin{equation}\label{eq:conditional-recursion}
 \mu_{n+1,w}
 =\int_S (T_{c(v)})_*\mu_{n,v}\,K(w,dv)
 \qquad\text{for }F\text{-a.e. }w,
\end{equation}
where $(T_{c(v)})_*\mu$ is the push-forward of the measure $\mu$, defined by
$(T_{c(v)})_*\mu(B)=\mu(T_{c(v)}^{-1}B)$ for every Borel set $B\subset M$.

For an integrable test function $H$, we set the notation
$\mathcal P_N[H]=\int H\,d\mathcal P_N$, and form the averages
\begin{equation}\label{eq:cesaro-averages}
 \overline{\mathcal P}_N=N^{-1}\sum_{n=0}^{N-1}\mathcal P_n,
 \qquad \overline\nu_N=N^{-1}\sum_{n=0}^{N-1}\nu_n.
\end{equation}
Applying the dominated convergence theorem to
\eqref{eq:cauchy-mean-growth} as a function of the initial angle
$\varphi$, with the bound \eqref{eq:cauchy-bounded-growth}, and
integrating \eqref{eq:radial-increment-sum}, we obtain
\begin{equation}\label{eq:increment-Cesaro-mean}
 \overline{\mathcal P}_N[h_\lambda]
 =N^{-1}\E_{\omega,\varphi}\{\log Q_{-N}\}
 \longrightarrow L(\lambda), \quad N\to\infty .
\end{equation}

\subsection{A stationary joint distribution}
\label{subsec:stationary-conditional-laws}

We obtain a stationary joint distribution by passing to a subsequence of the averages \eqref{eq:cesaro-averages}.
We use the test space
\begin{equation}\label{eq:stationary-test-space}
 \mathscr X=L^1(F,C(M)),
 \qquad \|H\|_{\mathscr X}
 =\int_S\sup_{\phi\in M}|H(\phi,v)|\,dF(v),
\end{equation}
where $C(M)$ denotes the complex-valued continuous functions on $M$.
For the joint transition \eqref{eq:finite-joint-transition}, we denote the
conditional expectation of $H$ after one step, given the current
pair $(\theta_n,Z_n)=(\phi,v)$, by
\begin{equation}\label{eq:joint-test-transition}
 (\mathscr Q_\lambda H)(\phi,v) :=\int_S H(T_{c(v)}\phi,w)K^\leftarrow(v,dw).
\end{equation}
This is the positive contraction on $\mathscr X$ that was used in the proof
of \cite[Lemma~8.2]{ShamisProjective}. Thus, we can rewrite equation
\eqref{eq:finite-joint-transition} as
$\mathcal P_{N+1}[H]=\mathcal P_N[\mathscr Q_\lambda H]$.

Applying the averaging procedure %
from the proof of \cite[Lemma~8.2]{ShamisProjective} to
$\mathcal P_0=\nu_0\otimes F$, we obtain $N_j\to\infty$ and a
stationary joint distribution
\begin{equation}\label{eq:stationary-joint}
 \mathcal P(d\phi,dv)=\mu_v(d\phi)\,dF(v),
 \qquad \nu=\int_S\mu_v\,dF(v),
\end{equation}
such that
\begin{equation}\label{eq:joint-cesaro-convergence}
 \overline{\mathcal P}_{N_j}[H]\longrightarrow\mathcal P[H]
 \qquad\text{for every }H\in\mathscr X.
\end{equation}
The procedure applies also to complex test functions via their real
and imaginary parts. Since $h_\lambda\in\mathscr X$ by
\eqref{eq:phase-logarithmic-increment-bound}, equations
\eqref{eq:increment-Cesaro-mean} and
\eqref{eq:joint-cesaro-convergence} imply
\begin{equation}\label{eq:LE-bounded-phase-increment}
 L(\lambda)=\mathcal P[h_\lambda].
\end{equation}

For $H(\phi,v)=a(v)b(\phi)$, where $a$ is a bounded function and $b\in C(M)$, definition \eqref{eq:joint-test-transition} yields
\[
 (\mathscr Q_\lambda H)(\phi,v)
 =b(T_{c(v)}\phi)\int_Sa(w)K^\leftarrow(v,dw)
 =(P^*a)(v)b(T_{c(v)}\phi),
\]
where the last equality follows from
\eqref{eq:adjoint-markov-operator}.
Stationarity therefore implies
\begin{equation}\label{eq:stationary-test-equality}
 \mathcal P[(P^*a)(v)b(T_{c(v)}\phi)]
 =\mathcal P[a(v)b(\phi)].
\end{equation}
More explicitly, for every bounded measurable map $H$ on $M\times S$, we have
\begin{equation}\label{eq:stationary-joint-recursion}
 \begin{aligned}
 &\int_S dF(v)\int_M H(\phi,v)\,d\mu_v(\phi)\\
 &\quad=\int_S dF(w)\int_M d\mu_w(\psi)
   \int_S K^\leftarrow(w,dv)H(T_{c(w)}\psi,v)\\
 &\quad=\int_S dF(v)\int_S K(v,dw)
   \int_M H(T_{c(w)}\psi,v)\,d\mu_w(\psi),
 \end{aligned}
\end{equation}
where the last equality follows from \eqref{eq:reversed-kernel}.
Disintegration yields the stationary conditional recursion
\begin{equation}\label{eq:stationary-recursion}
 \mu_v=\int_S K(v,dw)(T_{c(w)})_*\mu_w
 \qquad\text{for }F\text{-a.e. }v,
\end{equation}
where $w=Z_n$ is the state before the joint transition and
$v=Z_{n+1}$ is the state after it. Since $Z_n=X_{-n}$, the state
$w$ follows $v$ in the original chain, thus, as follows from \eqref{eq:reversed-kernel}, its conditional distribution
given $v$ is %
$K(v,dw)$.

It follows from \cite[Theorem~5(2)]{ShamisProjective} that the distribution $\nu$ of
the phase coordinate in \eqref{eq:stationary-joint} satisfies the H\"older estimate
\begin{equation}\label{eq:limiting-Holder}
 \nu(B_r(z))=\mathcal P(B_r(z)\times S)\le Cr^a
 \quad\text{for every }r>0\text{ and }z\in M.
\end{equation}
For each interval $I$, we can choose $C<\infty$ and $a>0$
so that \eqref{eq:limiting-Holder} holds for every
$\lambda\in I$ and every stationary joint distribution
with state distribution $F$.
Part (3) of the same theorem also ensures that $\mu_v$ is non-atomic
for $F$-a.e. $v$.

\subsection{Logarithmic integrability and the phase formula}
\label{subsec:stationary-logarithmic-tests}

We next express the Lyapunov exponent in
\eqref{eq:LE-bounded-phase-increment} through the phase variable $\log|\xi|$, with
$\xi$ given by \eqref{eq:scalar-backward-phase}. Let us first verify
that both $\log|\cos\phi|$ and $\log|\cos(\phi+\beta)|$ are integrable
w.r.t. $\nu$ of \eqref{eq:stationary-joint}.

For $x\in\mathbb R$, we set
\begin{equation}\label{eq:pole-logarithm}
 \ell_x(\phi)=-\log|\cos(\phi+x)|,
 \qquad p_x=\pi/2-x\pmod\pi,
\end{equation}
and the value of $\ell_x$ at $p_x$ is $+\infty$.
In the terms of angular metric $d$ of \eqref{eq:projective-metric}, we then have
$|\cos(\phi+x)|=\sin d(\phi,p_x)$. Using the elementary fact that
\begin{equation}\label{eq:sine-distance}
 (2/\pi)t\le\sin t\le t,\qquad 0\le t\le\pi/2,
\end{equation}
we obtain
\[
 \{\ell_x>t\}=\{|\cos(\phi+x)|<e^{-t}\}
 \subset B_{(\pi/2)e^{-t}}(p_x),\qquad t\ge0.
\]
The H\"older estimate \eqref{eq:limiting-Holder} and integration of
the tail probabilities therefore imply for $t, T > 0$
\[
\begin{gathered}
 \nu\{\ell_x>t\}\le C_1e^{-at},\quad  \int_{\{\ell_x>T\}}\ell_x\,d\nu
 \le C_1(T+a^{-1})e^{-aT},
 \end{gathered}
\]
hence
\begin{equation}\label{eq:abel-one-phase-log-tails}
 \begin{gathered}
  \int_M\ell_x\,d\nu\le C_1/a.
 \end{gathered}
\end{equation}
We also have
\begin{equation}\label{eq:nu-no-atoms}
\nu(\{z\})\le\nu(B_r(z))\le Cr^a\quad \text{for every}\quad r>0,
\end{equation}
where $C, a$ and $C_1$ of \eqref{eq:abel-one-phase-log-tails} are independent of $x\in \R$ and uniform
for $\lambda\in I$. Now we let in \eqref{eq:nu-no-atoms} $r\downarrow0$  and conclude that $\nu$ has no atoms.

For the phase coordinate
$\xi(\phi)=\cos(\phi+\beta)/\cos\phi$ of
\eqref{eq:scalar-backward-phase}, we define
\begin{equation}\label{eq:phase-observable}
 f(\phi)=\log|\xi(\phi)|,
 \quad r(\phi)=\tfrac12\log(1+\xi(\phi)^{-2}),
\end{equation}
and substitution of the definition of $\xi(\phi)$ now yields
\begin{equation}\label{eq:phase-radial-correction}
\begin{aligned}
&f(\phi) = \log|\cos(\phi+\beta)|-\log|\cos\phi|,\\&
 r(\phi)=\tfrac12\log\bigl(\cos^2\phi+\cos^2(\phi+\beta)\bigr) -\log|\cos(\phi+\beta)|.
\end{aligned}
\end{equation}
Since $\cos^2\phi+\cos^2(\phi+\beta) \in[1-|\cos\beta|,1+|\cos\beta|]$,
the first term in $r(\phi)$ of \eqref{eq:phase-radial-correction} is bounded.
Moreover, \eqref{eq:pole-logarithm} and \eqref{eq:phase-observable}
yield $|f|\le\ell_0+\ell_\beta$, thus,
\eqref{eq:abel-one-phase-log-tails}  implies that
\begin{equation}\label{eq:f-r-int}
f,r\in L^1(\nu).
\end{equation}
Let $\nu'$ be the distribution of $T_{c(v)}\phi$ when the pair
$(\phi,v)$ has distribution $\mathcal P$ of
\eqref{eq:stationary-joint}. Conditioning on $v$ yields that for every Borel set $B\subset M$ we have
\begin{equation}\label{eq:stationary-next-phase-law}
 \nu'(B)=\int_S dF(v)\int_M
       \mathbf1_B(T_{c(v)}\phi)\,d\mu_v(\phi)
 =\int_S\mu_v(T_{c(v)}^{-1}B)\,dF(v).
\end{equation}
The full joint transition
preserves $\mathcal P$, thus $\nu'=\nu$.
In particular, we have for $E=\{p_0,p_\beta\}$ with $p_x$ defined in
\eqref{eq:pole-logarithm},
\begin{equation}\label{eq:phase-pole-null-events}
 \mathcal P\{\phi\in E\}=\nu(E)=0,\qquad
 \mathcal P\{T_{c(v)}\phi\in E\}=\nu'(E)=0.
\end{equation}

We can now separate the logarithms in %
\eqref{eq:radial-increment}. When the coordinates %
are nonzero, it follows from \eqref{eq:prufer-data} and \eqref{eq:phase-observable} that
\[
\begin{aligned}
 &Q_n=|u_n|\sqrt{1+\xi_n^{-2}}=|u_n|e^{r(\phi_n)},\\&
 \log\frac{Q_{n-1}}{Q_n}
 =\log|\xi_{n-1}|+r(\phi_{n-1})-r(\phi_n).
 \end{aligned}
\]
Using \eqref{eq:radial-increment},
\eqref{eq:phase-observable} and
the phase recursion \eqref{eq:phase-time-recursion}, we obtain
\begin{equation}\label{eq:increment-phase-coboundary}
 h_\lambda(\phi,v)  =f(T_{c(v)}\phi)+r(T_{c(v)}\phi)-r(\phi), \quad \mathcal P\text{-almost everywhere}.
\end{equation}
The calculation is valid whenever $\phi\notin E$ and $T_{c(v)}\phi\notin E$, and, as follows from
\eqref{eq:phase-pole-null-events}, these conditions hold $\mathcal P$-a.e.

To integrate the radial terms, we set $r_m(\phi)=\min\{r(\phi),m\}$,
$m\ge1$. %
Then, combining \eqref{eq:stationary-joint},
\eqref{eq:stationary-next-phase-law} and the fact that $\nu'=\nu$, we get
\[
 \begin{aligned}
 \int_{M\times S}r_m(T_{c(v)}\phi)\,d\mathcal P
 &=\int_S dF(v)\int_M r_m(T_{c(v)}\phi)\,d\mu_v(\phi)\\
 &=\int_M r_m\,d\nu'=\int_M r_m\,d\nu.
 \end{aligned}
\]
Both $r_m(\phi)\uparrow r(\phi)$ and
$r_m(T_{c(v)}\phi)\uparrow r(T_{c(v)}\phi)$ as $m\to\infty$. Therefore,
the monotone convergence theorem  implies
\begin{equation}\label{eq:stationary-radial-integrability}
 \int_{M\times S}r(T_{c(v)}\phi)\,d\mathcal P
 =\int_M r\,d\nu<\infty,
\end{equation}
where finiteness follows from \eqref{eq:phase-radial-correction}, \eqref{eq:abel-one-phase-log-tails}, and \eqref{eq:f-r-int}.

Likewise, we obtain for $f$ of \eqref{eq:phase-observable}--\eqref{eq:phase-radial-correction}
\[
 \int_{M\times S}f(T_{c(v)}\phi)\,d\mathcal P=\int_Mf\,d\nu.
\]
We may now integrate \eqref{eq:increment-phase-coboundary} and
cancel the two finite radial integrals.
This leads to an important (although intermediate) formula for the Lyapunov exponent (cf. \eqref{eq:LE-bounded-phase-increment})
\begin{equation}\label{eq:LE-f}
 L(\lambda)%
           =\int_M f\,d\nu,
\end{equation}
or, in view of \eqref{eq:phase-radial-correction},
\begin{equation}\label{eq:LE-phase-P}
 \begin{aligned}
 L(\lambda)
 &=\int_M\bigl(\log|\cos(\phi+\beta)|-\log|\cos\phi|\bigr)\,d\nu(\phi)\\
 &=\int_S dF(v)\int_M
       \bigl(\log|\cos(\phi+\beta)|-\log|\cos\phi|\bigr)\,d\mu_v(\phi).
 \end{aligned}
\end{equation}
This formula applies to every stationary limit of a subsequence of the joint averages \eqref{eq:cesaro-averages}.

\section{A representation of the Lyapunov exponent through the Markov operator}
\label{sec:characteristic-representation}
In this section we will use  the phase formulae \eqref{eq:LE-f} -- \eqref{eq:LE-phase-P}
for the Lyapunov exponent and the recursion \eqref{eq:scalar-phase-recursion}
to obtain one of our main results: an integral representation \eqref{eq:characteristic-defect-formula} of the Lyapunov
exponent through
the Markov operator \eqref{eq:markov-operator}.

\subsection{The conditional recursion and expectations}
\label{subsec:conditional-coefficient-change}

Fix an interval $I \subset \mathbb{R}$  and  $\lambda \in I$ and consider
the product %
$S\times S\times M$, where $S$ is the state space of
the Markov chain in \eqref{eq:uld-schrodinger} and $M$ is the
projective line \eqref{eq:projective-metric}. We equip the product
 with the probability measure
\begin{equation}\label{eq:conditional-three-variable-law}
 d\mathcal R(v,w,\psi)=dF(v)K(v,dw)\,d\mu_w(\psi),
\end{equation}
where $F$, $K$ and $\mu_w$ are defined in
\eqref{eq:marpot},  \eqref{eq:markov-operator},
and  \eqref{eq:stationary-joint} respectively and we  denote the expectation with respect to $\mathcal R$ by
$\mathbf{E}_{\mathcal {R}}$.

It is convenient to use generic coordinates
$Y, Y', \Psi$ on the product,
remembering that in the above formula  $ Y=v$, $Y'=w$ and $\Psi=\psi$, i.e.,
the state $Y'$ follows $Y$ in the original chain. We denote\begin{equation}\label{eq:current-and-next-coefficients}
 c=c_\lambda(Y),\qquad c'=c_\lambda(Y'),\qquad
 \Phi=T_{c'}\Psi,
\end{equation}
where $c_\lambda$ and $T_c$ are given in
\eqref{eq:scalar-phase-recursion}
and \eqref{eq:phase-map}. Thus the phase recursion proceeds backwards from $\Psi$ to $\Phi$,
with $(\Psi,Y')$ the input pair and $(\Phi,Y)$ the output pair.
By stationarity of $F$, the pair $(\Psi,Y')$ has distribution
$\mu_w(d\psi)dF(w)=\mathcal P(d\psi,dw)$, see \eqref{eq:stationary-joint}. The stationary recursion
\eqref{eq:stationary-recursion} implies that the conditional
distribution of $\Phi$ given $Y=v$ is $\mu_v$, i.e., symbolically
\begin{equation}
\label{eq:both-phase-state-marginals}
 (\Phi,Y)\sim\mathcal P,\qquad(\Psi,Y')\sim\mathcal P,
 \qquad \tan\Phi=\tan(\Psi+\beta)+c',
\end{equation}
where the third relation is just %
\eqref{eq:scalar-phase-recursion}
that holds $\mathcal R$-almost
surely because the conditional phase measures are non-atomic by
\cite[Theorem~5(3)]{ShamisProjective}.

Specifically,  for every bounded Borel function $H$ on $M\times\mathbb R$,
the conditional recursion \eqref{eq:stationary-recursion} yields
\begin{equation}\label{eq:scalar-test-function-Markov}
 \begin{aligned}
 \E_{\mathcal R}\{H(\Phi,c)\mid Y=v\}
 &=\int_M H(\phi,c(v))\,d\mu_v(\phi)\\
 &=\int_S K(v,dw)\int_M
       H(T_{c(w)}\psi,c(v))\,d\mu_w(\psi)\\
 &=\E_{\mathcal R}\!\left\{
       \E_{\mathcal R}\{H(\Phi,c)\mid Y,Y'\}\mid Y=v\right\}.
 \end{aligned}
\end{equation}
Indeed, it follows from \eqref{eq:conditional-three-variable-law} that
the conditional distribution of $\Psi$ given $Y=v,Y'=w$ is $\mu_w$.
Thus the inner expectation is
\begin{equation}\label{eq:inner-state-expectation}
 \E_{\mathcal R}\{H(\Phi,c)\mid Y=v,Y'=w\}
 =\int_M H(T_{c(w)}\psi,c(v))\,d\mu_w(\psi).
\end{equation}
Note that \eqref{eq:scalar-test-function-Markov} holds
for $F$-almost every $v$, and \eqref{eq:inner-state-expectation}
holds for $dF(v)K(v,dw)$-almost every pair $(v,w)$.

Substituting \eqref{eq:phase-map} into the r.h.s. of \eqref{eq:scalar-test-function-Markov}
we rewrite it as
\begin{align}\label{eq:conditional-expectations-c-prime}
&\mathbf{E}_{\mathcal{R}}\{H(\Phi ,c)|Y =v\} \notag\\
&\hspace{1cm}=\mathbf{E}_{\mathcal{R}}\{\mathbf{E}_{\mathcal{R}}\{H(\tan ^{-1}(\tan
(\Psi +\beta) + c^{\prime }),c)|Y,Y^{\prime}\}|Y=v\}.
 \end{align}
The $\tan^{-1}$ is understood as the point of $M$ specified in
\eqref{eq:phase-map}. Under the outer conditioning, $c=c(v)$
remains fixed. The outer expectation is over $Y'=w$ with distribution
$K(v,dw)$, and the inner expectation is over $\Psi$ with distribution
$\mu_w$. The coefficient inside the phase map is therefore
$c'=c(w)$.

These relations also apply to integrable logarithmic functions. For instance,
we have for the nonnegative and integrable function $\ell_x$ of \eqref{eq:pole-logarithm}
\begin{equation}\label{eq:stationary-image-log-integrability}
 \begin{aligned}
 &\int_S dF(v)\int_S K(v,dw)
       \int_M\ell_x(T_{c(w)}\psi)\,d\mu_w(\psi)\\
 &\quad=\int_S dF(v)\int_M\ell_x(\phi)\,d\mu_v(\phi)
 =\int_M\ell_x\,d\nu<\infty.
 \end{aligned}
\end{equation}
The first equality in \eqref{eq:stationary-image-log-integrability}
follows from \eqref{eq:stationary-recursion}, first for
$\min\{\ell_x,T\}$ and then by the monotone convergence theorem
as $T\to\infty$. The second follows from the definition of $\nu$
in \eqref{eq:stationary-joint}, and the subsequent inequality
follows from \eqref{eq:abel-one-phase-log-tails}.
Differences of the logarithms are therefore absolutely integrable,
and Fubini's theorem applies to their conditional integrals.

\subsection{Characteristic functions and the Markov operator}
\label{subsec:characteristic-transform-definition}

It follows from \cite[Theorem~5(3)]{ShamisProjective} that the conditional measure
$\mu_v$ of \eqref{eq:stationary-joint} has no atoms for
$F$-almost every $v$. Thus $\tan(\phi+x)$ is
finite for $\mu_v$-almost every $\phi$, and for every $x\in\mathbb R$.
Using the same $\beta\in(0,\pi)$ as in
\eqref{eq:scalar-backward-phase}, we define the conditional
characteristic function of $\tan(\phi+x)$  by
\begin{equation}\label{eq:characteristic-transform}
 g(x,s,v)=\int_Me^{is\tan(\phi+x)}\,d\mu_v(\phi),
 \qquad0\le x\le\beta,\quad s\in\mathbb R.
\end{equation}
At the pole $p_x$ of \eqref{eq:pole-logarithm}, we assign the value
$1$ to the exponential. This does not affect the integral for
$F$-almost every $v$.

We have
\begin{equation}\label{eq:characteristic-basic-properties}
 |g(x,s,v)|\le1,\quad g(x,0,v)=1,\quad
 g(x,-s,v)=\overline{g(x,s,v)}.
\end{equation}
The function $g$ is measurable in $(x,s,v)$ and belongs to
$L^2(F)$ as a function of $v$. It is also continuous in $(x,s)$ with
values in $L^2(F)$. Indeed, if $(x_j,s_j)\to(x,s)$, then
\eqref{eq:stationary-joint} implies
\begin{equation}\label{eq:characteristic-L2-continuity}
 \begin{aligned}
 &\|g(x_j,s_j,\cdot)-g(x,s,\cdot)\|_2^2\\
 &\quad\le\int_{M\times S}
 \left|e^{is_j\tan(\phi+x_j)}-e^{is\tan(\phi+x)}\right|^2
 \,d\mathcal P(\phi,v)\longrightarrow0,
 \end{aligned}
\end{equation}
since for $\phi \neq p_x$ the integrand converges pointwise and is bounded
by 4, and, as follows from \eqref{eq:limiting-Holder}, $\nu(\{p_x\})=0$, hence,
the dominated convergence theorem applies. The dominated convergence theorem
also implies that, for $F$-almost every $v$, the function $g(x,s,v)$ is continuous in $(x,s)$.

The phase recursion in \eqref{eq:both-phase-state-marginals}
yields
\begin{equation}\label{eq:scalar-Pastur-character}
 e^{is\tan\Phi}=e^{isc'}e^{is\tan(\Psi+\beta)}
 \quad\mathcal R\text{-almost surely}.
\end{equation}
Choosing in
\eqref{eq:scalar-test-function-Markov}
$H(\phi,t)=e^{is\tan\phi}$ and using that under condition $Y'=w$ we have $c'=c(w)$, we obtain
from \eqref{eq:inner-state-expectation}, \eqref{eq:characteristic-transform}, and
\eqref{eq:scalar-Pastur-character}
\begin{equation}\label{eq:characteristic-endpoint-integrals}
 \begin{aligned}
 g(0,s,v)
 &=\int_S K(v,dw)\int_M
     e^{is[\tan(\psi+\beta)+c(w)]}\,d\mu_w(\psi)\\
 &=\int_S K(v,dw)\,e^{isc(w)}g(\beta,s,w)
 \end{aligned}
\end{equation}
for $F$-almost every $v$.

Then, denoting
\begin{equation}\label{eq:tilde-characteristic-transform}
 \widetilde g(s,v)=e^{isc(v)}g(\beta,s,v)
\end{equation}
and using the Markov operator \eqref{eq:markov-operator}, we rewrite
\eqref{eq:characteristic-endpoint-integrals} as
\begin{equation}\label{eq:scalar-characteristic-endpoints}
 g(0,s,\cdot)=P\widetilde g(s,\cdot).
\end{equation}
Since $|e^{isc(v)}|=1$ and
$P$ is a contraction on $L^2(F)$, we have
\begin{equation}\label{eq:characteristic-endpoint-norm-difference}
 \|g(\beta,s,\cdot)\|_2^2-\|g(0,s,\cdot)\|_2^2
 =\|\widetilde g(s,\cdot)\|_2^2
       -\|P\widetilde g(s,\cdot)\|_2^2\ge0.
\end{equation}
We are going to prove that the integral over $s \in [0, \infty)$
of the product of the r.h.s. of \eqref{eq:characteristic-endpoint-norm-difference} and $(2s)^{-1}$
is the Lyapunov exponent  $L(\lambda)$, see \eqref{eq:characteristic-defect-formula} below.

\medskip
An outline of our proof is as follows (see a rigorous proof in Subsections~\ref{subsec:abel-phase-formula}--\ref{subsec:abel-norm-difference}).

\smallskip
We have from \eqref{eq:characteristic-transform}
\begin{equation}\label{eq:abel-characteristic-square}
 \|g(x,s,\cdot)\|_2^2
 =\int_SdF(v)\int_{M^2}\cos(s\Delta_x)
       \,d\mu_v(\phi)d\mu_v(\psi),
\end{equation}
where
\begin{equation}\label{eq:abel-tangent-difference}
 \Delta_x(\phi,\psi)=\tan(\phi+x)-\tan(\psi+x).
\end{equation}
Denote the l.h.s. of \eqref{eq:characteristic-endpoint-norm-difference} by
\begin{equation}\label{eq:abel-nonnegative-defect}
 D_\lambda(s)
 =\|g(\beta,s,\cdot)\|_2^2-\|g(0,s,\cdot)\|_2^2\ge0.
\end{equation}
It follows from \eqref{eq:abel-tangent-difference} and \eqref{eq:phase-observable} that
\begin{equation}\label{eq:abel-diagonal-cancellation}
 \Delta_x=\frac{\sin(\phi-\psi)}
                  {\cos(\phi+x)\cos(\psi+x)},
 \quad
 \log\left|\frac{\Delta_0}{\Delta_\beta}\right|
 =f(\phi)+f(\psi).
\end{equation}
By using \eqref{eq:abel-characteristic-square}, \eqref{eq:abel-nonnegative-defect} -- \eqref{eq:abel-diagonal-cancellation}, and the integral (Frullani)
\begin{equation}\label{eq:frullani}
 \int_0^\infty
       \frac{\cos(su)-\cos(sw)}{s}\, ds
 =\log\left|\frac{w}{u}\right|,\;\; u,w \in \mathbb{R}\setminus \{0\},
\end{equation}
with $u=\Delta_\beta$ and $w=\Delta_0$, we obtain
\begin{align}\label{eq:abel-integrated-norm-difference0}
 \frac{1}{2}\int_0^\infty D_\lambda(s)\,\frac{ds}{s}
& =\frac{1}{2}\int_S dF(v)\int_{M^2}
  \log\left|\frac{\Delta_0}{\Delta_\beta}\right| \notag
       \,d\mu_v(\phi)d\mu_v(\psi)
\\&=\frac{1}{2}\int_S dF(v)\int_{M^2}
  \log \left|\frac{\cos(\phi+\beta)\cos(\psi+\beta)}{\cos\phi \cos\psi}\right|
  \,d\mu_v(\phi)d\mu_v(\psi)\notag\\&
 =\int_M f(\phi) d \nu(\phi).
 \end{align}
Now, taking into account that $D_\lambda$ is the l.h.s. of \eqref{eq:characteristic-endpoint-norm-difference}
and that the r.h.s. of  \eqref{eq:abel-integrated-norm-difference0} is the Lyapunov exponent by
\eqref{eq:LE-phase-P}, we obtain our basic representation for the Lyapunov exponent
\begin{equation}\label{eq:characteristic-defect-formula}
 L(\lambda)=\frac12\int_0^\infty
 \left(\|\widetilde g(s,\cdot)\|_2^2
       -\|P\widetilde g(s,\cdot)\|_2^2\right)\frac{ds}{s} < \infty.
\end{equation}

\subsection{Two phase variables and the diagonal}
\label{subsec:abel-phase-formula}
We have for every bounded $H$ on $M^2$,
\[
 \int_{M^2}H(\phi,\psi)\,d(\mu_v\otimes\mu_v)
 =\int_Md\mu_v(\phi)\int_M H(\phi,\psi)\,d\mu_v(\psi).
\]

Let  $\mathcal D=\{(\phi,\psi)\in M^2:\phi=\psi\}$ be the diagonal of $M^2$.
It follows from \cite[Theorem~5(3)]{ShamisProjective} that $\mu_v$ has no atoms for
$F$-almost every $v$, hence,
\begin{equation}\label{eq:abel-diagonal-null}
 (\mu_v\otimes\mu_v)(\mathcal D)
 =\int_M\mu_v(\{\phi\})\,d\mu_v(\phi)=0
 \quad\text{for }F\text{-almost every }v.
\end{equation}
Denote
\begin{equation}\label{eq:calN}
\mathcal N=\mathcal D\cup(E\times M)\cup(M\times E),
\end{equation}
where $E=\{p_0,p_\beta\}$ is given in  \eqref{eq:pole-logarithm} and
\eqref{eq:phase-pole-null-events}.

By using again the absence of atoms of $\mu_v$ for $F$-almost every $v$ and \eqref{eq:abel-diagonal-null}, we obtain
\begin{equation}\label{eq:abel-pair-null-sets}
 \int_S(\mu_v\otimes\mu_v)(\mathcal N)\,dF(v)=0.
\end{equation}
Thus, the diagonal and both tangent poles do not contribute to the integrals with respect to  $\mu_v\otimes\mu_v$.

In particular, using
\eqref{eq:abel-one-phase-log-tails}, and that $\mu_v(M)=1$ and
$\nu=\int_S\mu_v\,dF(v)$ by \eqref{eq:stationary-joint},
we get\begin{equation}\label{eq:abel-pair-log-integrability}
 \begin{aligned}
 &\int_SdF(v)\int_{M^2}
  \bigl(\ell_0(\phi)+\ell_0(\psi)
       +\ell_\beta(\phi)+\ell_\beta(\psi)\bigr)
       \,d\mu_v(\phi)d\mu_v(\psi)\\
 &\qquad=2\int_M(\ell_0+\ell_\beta)\,d\nu
 \le4C_1/a<\infty.
 \end{aligned}
\end{equation}

\subsection{Abel regularisation and the exchange of integrations}
\label{subsec:abel-frullani}

We will use now the (Abel) regularised version of Frullani’s integral \eqref{eq:frullani},
valid for $u,w\in\mathbb R$ and $\tau>0$,
\begin{equation}\label{eq:abel-frullani-kernel}
 \int_0^\infty e^{-\tau s}
       \frac{\cos(su)-\cos(sw)}{s}\,ds
 =\frac12\log\frac{\tau^2+w^2}{\tau^2+u^2},
\end{equation}
and the corresponding bound
\begin{equation}\label{eq:abel-absolute-integral-bound}
 \int_0^\infty e^{-\tau s}
       \frac{|\cos(su)-\cos(sw)|}{s}\,ds
 \le\frac12\log\left(1+\frac{u^2}{\tau^2}\right)
    +\frac12\log\left(1+\frac{w^2}{\tau^2}\right).
\end{equation}
For $x=0,\beta$ and phases $(\phi,\psi)$ different from $p_x$ of  \eqref{eq:pole-logarithm}, we will use $\Delta_x(\phi,\psi)$ of \eqref{eq:abel-tangent-difference}
assigning arbitrary values to it at the poles in view of
\eqref{eq:abel-pair-null-sets}.

Next, by using \eqref{eq:pole-logarithm} to write
\begin{equation}\label{eq:tan}
 1+\tan^2(\phi+x)=|\cos(\phi+x)|^{-2}=e^{2\ell_x(\phi)},
\end{equation}
the inequality $1+(a-b)^2\le2(1+a^2)(1+b^2)$, and \eqref{eq:tan}, we get
\begin{equation}\label{eq:abel-pole-log-bound}
 \log\left(1+\frac{\Delta_x^2}{\tau^2}\right)
 \le C_\tau+2\ell_x(\phi)+2\ell_x(\psi),
 \quad C_\tau=\log\bigl(2\max\{1,\tau^{-2}\}\bigr).
\end{equation}
Then,  \eqref{eq:abel-pair-log-integrability}, \eqref{eq:abel-absolute-integral-bound}
and \eqref{eq:abel-pole-log-bound}  yield
\begin{equation}\label{eq:abel-absolute-fubini}
 \begin{aligned}
 &\int_SdF(v)\int_{M^2}d\mu_v(\phi)d\mu_v(\psi)
  \int_0^\infty e^{-\tau s}
   \frac{|\cos(s\Delta_\beta)-\cos(s\Delta_0)|}{s}\,ds\\
 &\qquad\le C_\tau+2\int_M(\ell_0+\ell_\beta)\,d\nu
 \le C_\tau+4C_1/a<\infty.
 \end{aligned}
\end{equation}
For each fixed $\tau>0$, we may therefore interchange the integration
with respect to $s$, the two phase variables $\phi,\psi$, and the
Markov state $v$.

\subsection{Limit of the Abel parameter
and formula for the Lyapunov exponent}
\label{subsec:abel-norm-difference}

\begin{proposition}
\label{prop:abel-norm-difference}
Let $H_\omega$ be the Schr\"odinger operator \eqref{eq:uld-schrodinger} with
a Markov type potential $\{V(X_n (\omega))\}_{n \in \mathbb{Z}}$
satisfying \eqref{eq:markov-operator} -- \eqref{eq:uld-observation}.
Then, for every stationary joint distribution $\mathcal P$ selected by
\eqref{eq:joint-cesaro-convergence} and
the characteristic functions %
\eqref{eq:tilde-characteristic-transform} the corresponding Lyapunov exponent
\eqref{eq:uld-le} admits the representation \eqref{eq:characteristic-defect-formula}.
\end{proposition}

\begin{proof}
For $x=0,\beta$, we have \eqref{eq:abel-characteristic-square}
with $\Delta_x$ given by \eqref{eq:abel-tangent-difference}.
We apply then the Abel-Frullani integral \eqref{eq:abel-frullani-kernel} and obtain (cf. \eqref{eq:abel-integrated-norm-difference0})
\begin{equation}\label{eq:abel-integrated-norm-difference}
 \int_0^\infty e^{-\tau s}D_\lambda(s)\,\frac{ds}{s}
 =\frac12\int_SdF(v)\int_{M^2}
  \log\frac{\tau^2+\Delta_0^2}{\tau^2+\Delta_\beta^2}
       \,d\mu_v(\phi)d\mu_v(\psi).
\end{equation}

We next let $\tau\downarrow0$. %
On the diagonal $\mathcal{D}$ of $M^2$ and outside the excluded poles,
$\Delta_{0}=\Delta_\beta=0$, so for every $\tau>0$,
\[
 \frac12\log\frac{\tau^2+\Delta_0^2}{\tau^2+\Delta_\beta^2}
 =\frac12\log\frac{\tau^2}{\tau^2}=0.
\]
We use the cancellation in \eqref{eq:abel-diagonal-cancellation}
only off $\mathcal N$, which has zero measure by
\eqref{eq:abel-pair-null-sets}.

Next, by using the inequality
\[
 \left|\log\frac{\tau^2+A}{\tau^2+B}\right|
 \le\left|\log\frac AB\right|,
 \qquad A,B>0,
\]
with $A=\Delta_0^2$ and $B=\Delta_\beta^2$, we obtain from
\eqref{eq:abel-diagonal-cancellation},  \eqref{eq:phase-observable}, and \eqref{eq:pole-logarithm}
\begin{equation}\label{eq:abel-ratio-uniform-bound}
 \frac12\left|\log\frac{\tau^2+\Delta_0^2}
                         {\tau^2+\Delta_\beta^2}\right|
 \le|f(\phi)+f(\psi)|
 \le\ell_0(\phi)+\ell_0(\psi)
       +\ell_\beta(\phi)+\ell_\beta(\psi).
\end{equation}
The r.h.s. above is integrable by
\eqref{eq:abel-pair-log-integrability} and does not depend on $\tau$.
Thus, we have outside $\mathcal N$ of \eqref{eq:calN}
\[
 \frac12\log\frac{\tau^2+\Delta_0^2}{\tau^2+\Delta_\beta^2}
 \longrightarrow\log\left|\frac{\Delta_0}{\Delta_\beta}\right|
 =f(\phi)+f(\psi),\qquad\tau\downarrow0.
\]
This, the dominated convergence theorem and the phase formulae
\eqref{eq:LE-f} and  \eqref{eq:LE-phase-P}
imply
\begin{equation}\label{eq:abel-limit-phase-side}
 \begin{aligned}
 &\lim_{\tau\downarrow0}\frac14\int_SdF(v)\int_{M^2}
  \log\frac{\tau^2+\Delta_0^2}{\tau^2+\Delta_\beta^2}
       \,d\mu_v(\phi)d\mu_v(\psi)\\
 &\qquad=\frac12\int_SdF(v)\int_{M^2}(f(\phi)+f(\psi))
       \,d\mu_v(\phi)d\mu_v(\psi)\\
 &\qquad=\int_M f\,d\nu=L(\lambda).
 \end{aligned}
\end{equation}
This is the limit of one half of the r.h.s. of
\eqref{eq:abel-integrated-norm-difference}. Since $D_\lambda(s)\ge0$ and $e^{-\tau s}\uparrow1$
as $\tau\downarrow0$, we divide both sides of \eqref{eq:abel-integrated-norm-difference} by two
and apply the monotone convergence theorem to the integral on the l.h.s. to obtain
\begin{equation}\label{eq:abel-limit-frequency-side}
 \lim_{\tau\downarrow0}\frac12\int_0^\infty e^{-\tau s}D_\lambda(s)
       \,\frac{ds}{s}
 =\frac12\int_0^\infty D_\lambda(s)\,\frac{ds}{s}=L(\lambda),
\end{equation}
and, in particular, the integral is finite. Substituting \eqref{eq:characteristic-endpoint-norm-difference}
into \eqref{eq:abel-limit-frequency-side} and recalling \eqref{eq:abel-nonnegative-defect}, we obtain
\eqref{eq:characteristic-defect-formula}.
\end{proof}

\begin{remark}
This relation replaces the differential-equation calculation in
\cite[Appendix, pp.~193--194]{P80}.
\end{remark}

\section{Uniform positivity of the Lyapunov exponent
and Uniqueness of the joint stationary distribution
in the Markov case}
\label{sec:markov-positivity}

We first argue by contradiction at a fixed $\lambda$: assuming that the Lyapunov exponent is zero, we obtain
that $D_\lambda(s)$ of \eqref{eq:abel-nonnegative-defect}  also equals zero for Lebesgue-a.e. $s>0$ from \eqref{eq:abel-limit-frequency-side}.
We then use \eqref{eq:gap-norm-defect} to prove that $V$ is constant $F$-a.e.,
contrary to \eqref{eq:uld-observation}. After proving positivity of the Lyapunov exponent at every $\lambda$,
we prove a lower bound that is uniform on intervals, and is proportional to $1-\rho^2$.

\subsection{Rigidity of the two characteristic transforms}
\label{sec:rigidity}

For a fixed $\lambda$, let us choose a stationary
joint distribution $\mathcal P$ as in
\eqref{eq:stationary-joint} and denote its conditional
phase measures by $\mu_v$.
We use the transforms $g(0,s,v)$ and $\widetilde g(s,v)$
of \eqref{eq:characteristic-transform} and
\eqref{eq:tilde-characteristic-transform}
to prove the following equivalence.

\begin{lemma}\label{lem:two-transform-rigidity}
Let $g(x,s,v)$ and $\widetilde g(s, v)$ be given by \eqref{eq:characteristic-transform}
and \eqref{eq:tilde-characteristic-transform}, respectively. Then, the following conditions are equivalent.
\begin{enumerate}
\item\label{assum-one}
For  Lebesgue-a.e. $s>0$, both $g(0,s,\cdot)$
and $\widetilde g(s,\cdot)$ are constant $F$-a.e.
\item\label{assum-two}
There exists a probability measure $\mu$ on $M$
such that $\mu_v=\mu$ for $F$-a.e. $v$,
and $c(v)$ of \eqref{eq:scalar-phase-recursion}
is constant $F$-a.e.
\end{enumerate}
\end{lemma}

\begin{proof}
Assume that condition~\eqref{assum-one} holds.
We choose a countable dense set $\mathscr S\subset(0,\infty)$ consisting of values
of $s > 0$ for which~\eqref{assum-one} holds.
Since $\mathscr S$ is countable, for $F$-a.e.\ $v$ both transforms agree with their respective constants
for every $s\in\mathscr S$.
Also, as follows from \cite[Theorem~5(3)]{ShamisProjective},  $\mu_v$ has no atoms for $F$-a.e.\ $v$.
Let $S_0$ be the set of states with these properties.

Let us fix $v_*\in S_0$. For any $v\in S_0$, we then have
\[
 g(0,s,v)=g(0,s,v_*),
 \qquad s\in\mathscr S.
\]
By using the properties \eqref{eq:characteristic-basic-properties} and continuity \eqref{eq:characteristic-L2-continuity} of
the transform, we can extend the above equality to $s\ge0$, and then to $s<0$ by complex conjugation, thus
\[
 g(0,s,v)=g(0,s,v_*)
 \qquad\text{for every }s\in\mathbb R.
\]
Since $\mu_v(\{p_0\})=0$, we can regard $g(0,s,v)$ as the characteristic function of the probability
measure $(\tan)_*\mu_v$ on $\mathbb R$. By uniqueness of a probability measure with a given
characteristic function, we conclude that
\[
 (\tan)_*\mu_v=(\tan)_*\mu_{v_*}.
\]
To recover the measures on $M$, we use the Borel bijection $\phi\mapsto\tan\phi$ from
$M\setminus\{p_0\}$ onto $\mathbb R$ and its Borel inverse, with $p_0$ defined in
\eqref{eq:pole-logarithm}. Neither measure has an atom at $p_0$, and hence
\[
 \mu_v=\mu_{v_*}=:\mu,
 \qquad v\in S_0.
\]
Therefore, $g(\beta,s,v)$ has the common value, independent of the state $v$
\[
 g_\mu(\beta,s)=\int_M e^{is\tan(\phi+\beta)}\,d\mu(\phi),
 \qquad g_\mu(\beta,0)=1.
\]
Pointwise continuity at zero (cf. \eqref{eq:characteristic-L2-continuity}) implies that there exists $\sigma>0$ such that
 for $|s|<\sigma$ we have $|g_\mu(\beta,s)|\ge1/2$.
It follows now from the definition \eqref{eq:tilde-characteristic-transform} and the equality of
$\widetilde g(s,v)$ and $\widetilde g(s,v_*)$,
\[
 e^{isc(v)}g_\mu(\beta,s)
 =e^{isc(v_*)}g_\mu(\beta,s),
 \qquad s\in\mathscr S,\quad v\in S_0.
\]
For $s\in\mathscr S\cap(0,\sigma)$, we divide by $g_\mu(\beta,s) \neq 0$ and obtain $e^{is(c(v)-c(v_*))}=1$.
By using the continuity of $e^{is}$, we extend this equality to every $0<s<\sigma$, and by differentiating
the above exponential equation at $s=0$, we obtain $c(v)=c(v_*)$ for every $v\in S_0$. This proves~\eqref{assum-two}.

Conversely, condition~\eqref{assum-two} and the definitions \eqref{eq:characteristic-transform} and
\eqref{eq:tilde-characteristic-transform} imply~\eqref{assum-one}.
\end{proof}

\begin{proposition}
\label{prop:pointwise-positivity}
Under the assumptions of Theorem~\ref{th:scalar-positive}\textup{(i)}, the Lyapunov exponent
$L(\lambda)$ is strictly positive for every $\lambda\in\mathbb R$.
\end{proposition}

\begin{proof}
Fix $\lambda$ and choose a stationary joint distribution $\mathcal P$ by using \eqref{eq:joint-cesaro-convergence}, starting
from the Cauchy solutions \eqref{eq:Cau} and the initial-angle averaging \eqref{eq:initial-angle-product-law}.

Suppose $L(\lambda)=0$. It follows from \eqref{eq:characteristic-endpoint-norm-difference}
that the integrand in \eqref{eq:characteristic-defect-formula}
 is nonnegative, thus
\begin{equation}\label{eq:zero-LE-frequency-equality}
 \|\widetilde g(s,\cdot)\|_2^2
 =\|P\widetilde g(s,\cdot)\|_2^2
 \qquad\text{for a.e. }s>0.
\end{equation}
By using \eqref{eq:gap-norm-defect}, we obtain for each such $s$,
\[
 (1-\rho^2)\|\widetilde g(s,\cdot)
       -F(\widetilde g(s,\cdot))\mathbf1\|_2^2=0.
\]
Since $\rho<1$, this equality implies that $\widetilde g(s,v)=F(\widetilde g(s,\cdot))$ for $F$-a.e. $v$,
hence $\widetilde g(s,\cdot)$ is constant.
Since constant functions are invariant with respect to the Markov operator $P$ of \eqref{eq:markov-operator},
it follows from \eqref{eq:scalar-characteristic-endpoints}  that $g(0,s,\cdot)$ is constant as well.

Lemma~\ref{lem:two-transform-rigidity} now implies that $c(v)$ is
constant $F$-a.e. and the definition \eqref{eq:scalar-phase-recursion} yields
\begin{equation}\label{eq:rigidity-coefficient-observation}
 c(v)-c(w)=\frac{V(v)-V(w)}{\sin\beta}.
\end{equation}
Thus $V$ is constant $F$-a.e., contradicting the assumption $\essosc_F V>0$ of \eqref{eq:uld-observation}.
\end{proof}

\subsection{Uniqueness of the joint stationary distribution
and the uniform lower bound}
\label{subsec:uniform-markov-positivity}

In Section~\ref{sec:lyapunov-proof} we constructed a stationary
joint distribution of the phase and the state of the chain.
At that point we did not know whether this distribution was unique.
Now that we have established the positivity of the Lyapunov exponent,
we can answer this question and, in addition, prove the continuity
of the stationary distribution with respect to the spectral parameter.

\begin{proposition}\label{prop:markov-stationary-uniqueness}
Let $H_\omega$ be the Schr\"odinger operator
\eqref{eq:uld-schrodinger} with potential \eqref{eq:marpot}
satisfying the assumptions \eqref{eq:uld-gap}--\eqref{eq:uld-observation}
of Theorem~\ref{th:scalar-positive}\textup{(i)}.
Then, for every $\lambda\in\mathbb R$, there exists a unique
stationary distribution $\mathcal P_\lambda$ of the joint process
of the phase and the state of the chain with transition operator
\eqref{eq:joint-test-transition} and state marginal $F$.

Moreover, for every $H\in\mathscr X$ of \eqref{eq:stationary-test-space},
the function
\[
 \lambda\longmapsto\mathcal P_\lambda[H]
\]
is continuous on $\mathbb R$.
\end{proposition}

\begin{proof}
The existence of a stationary joint distribution follows from
\eqref{eq:stationary-joint}--\eqref{eq:joint-cesaro-convergence}.
Let us prove its uniqueness.

Fix an interval $I\subset\mathbb R$ and $\lambda\in I$.
Suppose that
\[
 \mathcal P(d\phi,dv)=d\mu_v(\phi)\,dF(v),
 \qquad
 \mathcal P'(d\phi,dv)=d\mu'_v(\phi)\,dF(v)
\]
are two stationary joint distributions. For the same realisation
of the potential, we choose two initial phases $\theta_0,\theta'_0$
independently given the state $X_0$, w.r.t.\ the conditional
distributions $\mu_{X_0}$ and $\mu'_{X_0}$, respectively, i.e.,
we consider the probability measure
\begin{equation}\label{eq:markov-two-initial-phases}
 d\widehat{\mathbf P}(\omega,\theta_0,\theta'_0)
 =d\mathbf P(\omega)\,
 d\mu_{X_0(\omega)}(\theta_0)\,
 d\mu'_{X_0(\omega)}(\theta'_0).
\end{equation}

As follows from \eqref{eq:initial-phase}, the initial phases
determine the angles in the Cauchy conditions \eqref{eq:Cau}.
We denote the corresponding solutions of the Schr\"odinger
equation \eqref{eq:fde} by $u,u'$ and set
\[
 v_n=(u_{n+1},u_n)^{\mathsf T},
 \qquad
 v'_n=(u'_{n+1},u'_n)^{\mathsf T}.
\]

Given the state $X_0$, the two initial phases are independent
of the remaining states of the chain. Thus, the Markov property
and \eqref{eq:phase-time-recursion} imply that the pairs
$(\theta_N,X_{-N})$ and $(\theta'_N,X_{-N})$ form Markov chains
with transition operator \eqref{eq:joint-test-transition}.
Therefore, for every $N\ge0$, their distributions are
$\mathcal P$ and $\mathcal P'$, respectively.

Proposition~\ref{prop:pointwise-positivity} implies that the
Lyapunov exponent $L(\lambda)>0$ for every $\lambda\in I$.
Hence, the Oseledets multiplicative ergodic theorem
\cite{Oseledets} implies that for almost every realisation of
the potential there exists exactly one initial direction for
which the Lyapunov exponent corresponding to the backward
evolution equals $-L(\lambda)$. For any other initial direction
the corresponding Lyapunov exponent is $L(\lambda)$.

It follows from \cite[Theorem~5(3)]{ShamisProjective} that both
conditional distributions $\mu_v,\mu'_v$ have no atoms for
$F$-a.e.\ $v$ (see the paragraph following \eqref{eq:limiting-Holder}).
Therefore, the probability of choosing the exceptional direction
for either of the two solutions is zero and,
$\widehat{\mathbf P}$-almost surely, we have
\[
 \lim_{N\to\infty}\frac1N\log\|v_{-N}\|
 =
 \lim_{N\to\infty}\frac1N\log\|v'_{-N}\|
 =L(\lambda)>0.
\]

Since the transfer matrices in \eqref{eq:prelim-solution-transfer}
have determinant one, the Wronskian of the two solutions is
independent of $n$. Denoting by $d$ the angular distance of
\eqref{eq:projective-metric}, we obtain
\begin{equation}\label{eq:markov-wronskian-convergence}
 \sin d([v_{-N}],[v'_{-N}])
 =
 \frac{|\det(v_0,v'_0)|}{\|v_{-N}\|\,\|v'_{-N}\|}
 \longrightarrow0,\qquad N\to\infty.
\end{equation}
The change of variables to the Pr\"ufer phase of
\eqref{eq:scalar-backward-phase} is continuous on the compact
projective line $M$, hence
\[
 d(\theta_N,\theta'_N)\longrightarrow0
 \qquad\widehat{\mathbf P}\text{-a.s.}
\]

Let $a$ be a bounded function on $S$ and $b\in C(M)$.
Using the stationarity of both joint distributions, we obtain
\[
 \begin{aligned}
 &\mathcal P[a(v)b(\phi)]-\mathcal P'[a(v)b(\phi)]\\
 &\quad=
 \mathbf E_{\widehat{\mathbf P}}
 \left\{a(X_{-N})\bigl(b(\theta_N)-b(\theta'_N)\bigr)\right\}
 \longrightarrow0,\qquad N\to\infty,
 \end{aligned}
\]
where the limit follows from the uniform continuity of $b$,
the boundedness of $a,b$ and the dominated convergence theorem.
Since the l.h.s.\ of the above equality is independent of $N$,
we conclude that $\mathcal P=\mathcal P'$.

Let us now prove the continuity of $\mathcal P_\lambda$ with
respect to $\lambda$. Let $\lambda_j\to\lambda$.
We recall that the family of joint distributions with state
marginal $F$ is compact and metrisable in the topology defined
by the convergence of the integrals of all functions in $\mathscr X$,
see \cite[Lemma~8.2]{ShamisProjective} and
Section~\ref{subsec:stationary-conditional-laws}.

Thus, passing to a subsequence if necessary, we may assume
that for some joint distribution $\mathcal P$ with state
marginal $F$ we have
\begin{equation}\label{eq:stationary-family-topology}
 \mathcal P_{\lambda_j}[H]\longrightarrow\mathcal P[H],
 \qquad H\in\mathscr X.
\end{equation}

For $H(\phi,v)=a(v)b(\phi)$, where $a$ is a bounded function
and $b\in C(M)$, by using \eqref{eq:joint-test-transition}
and \eqref{eq:adjoint-markov-operator}, we get
\[
 (\mathscr Q_\lambda H)(\phi,v)
 =(P^*a)(v)b(T_{c_\lambda(v)}\phi).
\]
For every fixed $v$, the maps $T_{c_{\lambda_j}(v)}$ converge
uniformly on $M$ to $T_{c_\lambda(v)}$, as follows from
\eqref{eq:scalar-phase-recursion}--\eqref{eq:phase-map}.
Thus, the dominated convergence theorem yields
\[
 \|\mathscr Q_{\lambda_j}H-\mathscr Q_\lambda H\|_{\mathscr X}
 \longrightarrow0.
\]
Since the operators $\mathscr Q_\lambda$ are contractions on
$\mathscr X$ and finite sums of the above product functions
are dense in $\mathscr X$, the same convergence holds for
every $H\in\mathscr X$.

Hence, using \eqref{eq:stationary-family-topology}, we can
pass to the limit in the stationarity relation
\[
 \mathcal P_{\lambda_j}[\mathscr Q_{\lambda_j}H]
 =\mathcal P_{\lambda_j}[H]
\]
and obtain
\[
 \mathcal P[\mathscr Q_\lambda H]=\mathcal P[H],
 \qquad H\in\mathscr X.
\]
We have just proved that the stationary joint distribution
with state marginal $F$ is unique, hence
$\mathcal P=\mathcal P_\lambda$.
Since the same argument applies to every convergent subsequence,
we obtain the asserted continuity.
\end{proof}

Let us now prove the uniform lower bound
\eqref{eq:compact-uniform-positivity} for the Lyapunov exponent
in terms of the norm gap of the Markov operator.

For the unique stationary joint distribution $\mathcal P_\lambda$
of Proposition~\ref{prop:markov-stationary-uniqueness}, we denote
by $\widetilde g_\lambda$ the corresponding characteristic
transform of \eqref{eq:tilde-characteristic-transform} and set
\begin{equation}\label{eq:characteristic-defect-definition}
 \begin{gathered}
 \widetilde g_\lambda^\perp(s,\cdot)
 :=\widetilde g_\lambda(s,\cdot)
 -F(\widetilde g_\lambda(s,\cdot))\mathbf1,\\
 \mathcal D(\lambda):=
 \frac12\int_0^\infty
 \|\widetilde g_\lambda^\perp(s,\cdot)\|_2^2
 \,\frac{ds}{s}.
 \end{gathered}
\end{equation}

Since the Markov operator $P$ preserves constant functions
and the subspace of functions of zero mean, we obtain from
\eqref{eq:characteristic-defect-formula} and \eqref{eq:uld-gap}
\begin{equation}\label{eq:quantitative-LE-coercive}
 \begin{aligned}
 (1-\rho^2)\mathcal D(\lambda)
 &\le L(\lambda)\\
 &=\frac12\int_0^\infty
 \left(\|\widetilde g_\lambda^\perp(s,\cdot)\|_2^2
 -\|P\widetilde g_\lambda^\perp(s,\cdot)\|_2^2\right)
 \frac{ds}{s}
 \le\mathcal D(\lambda).
 \end{aligned}
\end{equation}

Thus, it suffices to prove that for every interval
$I\subset\mathbb R$ we have
\begin{equation}\label{eq:uniform-characteristic-defect}
 c_I:=\inf_{\lambda\in I}\mathcal D(\lambda)>0.
\end{equation}

Suppose the contrary. Then we can find a sequence $\lambda_j\in I$
converging to some $\lambda_*\in I$ such that
$\mathcal D(\lambda_j)\to0$.

For an arbitrary bounded function $a$ on $S$ with $F(a)=0$,
we set
\[
 G_\lambda(s):=
 \int_S a(v)\widetilde g_\lambda(s,v)\,dF(v)
 =
 \int_S a(v)\widetilde g_\lambda^\perp(s,v)\,dF(v).
\]
Applying the Cauchy--Schwarz inequality and using
\eqref{eq:characteristic-defect-definition} and $se^{-s}\le1$,
we obtain
\[
 \int_0^\infty e^{-s}|G_{\lambda_j}(s)|^2\,ds
 \le 2\|a\|_2^2\mathcal D(\lambda_j)
 \longrightarrow0,
\]
and hence
\begin{equation}\label{eq:markov-mixed-transform-limit}
 \int_0^\infty e^{-s}
 G_{\lambda_j}(s)\overline{G_{\lambda_*}(s)}\,ds
 \longrightarrow0.
\end{equation}

To eliminate the singularity of the tangent in
\eqref{eq:characteristic-transform} and thus enable us to apply
Proposition~\ref{prop:markov-stationary-uniqueness},
we introduce the Fourier transform
\begin{equation}\label{eq:markov-fourier-test}
 H(x):=\int_0^\infty
 e^{-s}\overline{G_{\lambda_*}(s)}e^{isx}\,ds.
\end{equation}

Since $G_{\lambda_*}$ is bounded, the Riemann--Lebesgue lemma
implies that $H$ is continuous and tends to zero as $|x|\to\infty$.
Thus, the function
\[
 H_\lambda(\phi,v):=
 a(v)H\bigl(c_\lambda(v)+\tan(\phi+\beta)\bigr),
\]
extended by zero at the pole $p_\beta$ of \eqref{eq:pole-logarithm},
belongs to $\mathscr X$ of \eqref{eq:stationary-test-space}.
Moreover, since
\[
 c_{\lambda_j}(v)-c_{\lambda_*}(v)
 =\frac{\lambda_*-\lambda_j}{\sin\beta},
\]
the uniform continuity of $H$ implies that
\[
 \|H_{\lambda_j}-H_{\lambda_*}\|_{\mathscr X}
 \longrightarrow0.
\]

Consequently, using \eqref{eq:characteristic-transform},
\eqref{eq:tilde-characteristic-transform}, Fubini's theorem
and Proposition~\ref{prop:markov-stationary-uniqueness}, we obtain
\[
 \begin{aligned}
 \int_0^\infty e^{-s}
 G_{\lambda_j}(s)\overline{G_{\lambda_*}(s)}\,ds
 &=\mathcal P_{\lambda_j}[H_{\lambda_j}]\\
 &\longrightarrow\mathcal P_{\lambda_*}[H_{\lambda_*}]
 =\int_0^\infty e^{-s}|G_{\lambda_*}(s)|^2\,ds.
 \end{aligned}
\]

Comparing with \eqref{eq:markov-mixed-transform-limit} and
taking into account the continuity of $G_{\lambda_*}$ with
respect to $s$, we conclude that
\[
 \int_S a(v)\widetilde g_{\lambda_*}(s,v)\,dF(v)=0,
 \qquad s>0.
\]
Since $a$ is an arbitrary bounded function of zero mean,
we can choose
$a(v)=\overline{\widetilde g_{\lambda_*}^\perp(s,v)}$
for each fixed $s>0$, and obtain
\[
 \|\widetilde g_{\lambda_*}^\perp(s,\cdot)\|_2^2=0.
\]
Thus, $\mathcal D(\lambda_*)=0$, and
\eqref{eq:quantitative-LE-coercive} yields $L(\lambda_*)=0$,
contrary to Proposition~\ref{prop:pointwise-positivity}.
This proves \eqref{eq:uniform-characteristic-defect} and,
combining \eqref{eq:quantitative-LE-coercive} and
\eqref{eq:uniform-characteristic-defect}, we obtain
\begin{equation}\label{eq:uniform-quantitative-LE}
 \inf_{\lambda\in I}L(\lambda)
 \ge(1-\rho^2)c_I>0.
\end{equation}

To complete the proof of Theorem~\ref{th:scalar-positive}\textup{(i)}, we also estimate $L(\lambda)$ for
$|\lambda|>\|V\|_\infty+2$. To do that, we set
\[
 m=|\lambda|-\|V\|_\infty,
 \qquad
 r=\frac{m+\sqrt{m^2-4}}2>1,
 \qquad
 \sigma=\operatorname{sgn}\lambda.
\]
We choose nonzero initial coordinates satisfying $\sigma u_1/u_0\ge r$ and use them to prove
\begin{equation}\label{eq:large-energy-LE-lower-bound}
 L(\lambda)\ge\log r.
\end{equation}

For $t_n=\sigma u_n/u_{n-1}$, the eigenvalue equation \eqref{eq:fde} implies
\[
 t_{n+1}=\sigma(\lambda-V(X_n))-t_n^{-1}
 \ge m-r^{-1}=r\qquad\text{whenever }t_n\ge r.
\]
It follows by induction that $|u_{n+1}|\ge r^n|u_1|$,  hence the transfer product \eqref{eq:main-transfer-product} satisfies
\[
 \|\Phi^\lambda_{1,n+1}\|
 \ge\frac{|u_{n+1}|}{\sqrt{u_1^2+u_0^2}}
 \ge\frac{|u_1|}{\sqrt{u_1^2+u_0^2}}r^n.
\]
By combining stationarity and the definition \eqref{eq:uld-le}, we get
\[
n^{-1}\log\|\Phi^\lambda_{1,n+1}\|\to L(\lambda)\quad \text{a.s.},
\]
hence the above lower bound implies \eqref{eq:large-energy-LE-lower-bound}.

Finally, we choose $R=3+\|V\|_\infty$ and $I_0=[-R,R]$.
For $|\lambda|>R$, we have $m>3$, and,
combined with \eqref{eq:uniform-quantitative-LE}, this implies
\begin{equation}\label{eq:global-positive-LE-infimum}
 \inf_{\lambda\in\mathbb R}L(\lambda)
 \ge\min\left\{(1-\rho^2)c_{I_0},
           \log\left(\frac{3+\sqrt5}2\right)\right\}>0.
\end{equation}
This completes the proof of Theorem~\ref{th:scalar-positive}\textup{(i)}.

\section{The Lyapunov exponent for i.i.d. potentials}
\label{sec:anderson}

We prove Theorem~\ref{th:scalar-positive}\textup{(ii)} and extend the representations obtained above to the moment assumption
\eqref{eq:iid-moment-assumption}. We take the state space to be $S=\mathbb R$,
the potential to be the i.i.d. sequence $X_n=V_n$ and $V(v)=v$, and denote the
common distribution of the potential values by $F$. The Markov operator \eqref{eq:markov-operator} and the recursion coefficient
\eqref{eq:scalar-phase-recursion} are then
\[
 Ph=F(h)\mathbf1,\qquad \rho=0,\qquad
 c_\lambda(v)=\frac{v-\lambda+2\cos\beta}{\sin\beta}.
\]
Note that, for bounded i.i.d.\ potentials, the preceding arguments apply directly.
For an unbounded potential, we replace the regularity estimate by \cite[Theorem~2.3]{GKM} and verify the required
integrability.

Fix $\lambda\in\mathbb R$ and set
\[
 \mathfrak L_\lambda(v)
 :=\max\{\operatorname{Lip}(T_{c_\lambda(v)}),
          \operatorname{Lip}(T_{c_\lambda(v)}^{-1})\},
 \quad
 \operatorname{Lip}(T)
 :=\sup_{\phi\ne\psi}\frac{d(T\phi,T\psi)}{d(\phi,\psi)},
\]
where $d(\cdot, \cdot)$ is the angular metric of  \eqref{eq:projective-metric}.
The inverse of \eqref{eq:phase-map} is
$T_c^{-1}(\theta)=\arctan(\tan\theta-c)-\beta\pmod\pi$,
and we have
\begin{equation}\label{eq:riccati-derivative}
 |(T_c^{-1})'(\theta)|
 =\frac{1+\tan^2\theta}{1+(\tan\theta-c)^2}\le2(1+c^2),
\end{equation}
with the derivative at the tangent pole defined by continuity.
The same bound holds for $|T_c'(\phi)|$, as is seen
by replacing $\theta$ by $\phi+\beta$ and $c$ by $-c$
in \eqref{eq:riccati-derivative}.
By using \eqref{eq:riccati-derivative}, we obtain
\begin{equation}\label{eq:iid-projective-moment}
 \mathfrak L_\lambda(v)
 \le2(1+c_\lambda(v)^2)
 \le C_{\lambda,\beta}(1+|v|)^2,\quad
 K_p:=\int_{\mathbb R}\mathfrak L_\lambda(v)^p\,dF(v)<\infty,
\end{equation}
where
\[
 C_{\lambda,\beta}
 =2\left(1+\frac{(|\lambda|+2)^2}{\sin^2\beta}\right),
 \qquad 0<p<\min\{1,\delta/2\},
\]
and $\delta>0$ is the exponent in the moment assumption \eqref{eq:iid-moment-assumption}.

Since $F$ is non-degenerate, we can choose $v_1\ne v_2$ in its support, and then
\eqref{eq:scalar-phase-recursion} implies $c_\lambda(v_1)\ne c_\lambda(v_2)$.
Suppose that a probability measure $\mu$ is invariant
with respect to both maps. Applying the argument of \cite[Corollary~4.2]{ShamisProjective}
to \eqref{eq:phase-map}, we obtain $\mu=\delta_{p_\beta}$.
But then we have
\[
 T_c p_\beta=p_0\ne p_\beta  \qquad\text{for every }c\in\mathbb R,
\]
where $p_x$ is defined in \eqref{eq:pole-logarithm}, hence $\delta_{p_\beta}$ is not invariant with respect to either map.
Thus no probability measure is invariant with respect to both.

We apply \cite[Theorem~2.3]{GKM} %
and choose $C<\infty$ and $a>0$ %
such that the H\"older estimate
\begin{equation}\label{eq:iid-stationary-Holder}
 \mu(B_r(z))\le Cr^a,
 \qquad r>0,\quad z\in M,
\end{equation}
holds for every stationary probability $\mu$,
where we use the balls of \eqref{eq:projective-balls}.
Then, as follows from \cite[Remark~2.4]{GKM}, for each interval $I$, we can take the same $C,a$
in \eqref{eq:iid-stationary-Holder} for every $\lambda\in I$.

Let $\mu$ be any stationary probability measure corresponding to the phase
recursion \eqref{eq:phase-time-recursion}. Such a measure exists since the phase space $M$ is compact
and the corresponding transition operator maps $C(M)$ into itself.

We choose the initial phase $\theta_0$ w.r.t.\ $\mu$, independently of the
potential, and determine the initial Cauchy angle $\varphi$ by \eqref{eq:initial-phase}.

Since the potential values are independent, the distribution of the pair
$(\theta_n,V_{-n})$ is the product measure $\mu\otimes F$ for every $n\ge0$,
and the sequence of these pairs is stationary.

It follows from \eqref{eq:iid-moment-assumption} and \eqref{eq:prelim-general-step-bound} that
\begin{equation}\label{eq:iid-log-envelope}
 \int_{\mathbb R}\log\|A_\lambda(v)^{\pm1}\|\,dF(v)
 \le\int_{\mathbb R}\log(2+|\lambda|+|v|)\,dF(v)
 <\infty.
\end{equation}
Thus, we can apply the Oseledets multiplicative ergodic theorem \cite{Oseledets}. If the
two Lyapunov exponents are distinct, then for almost every realisation of the
potential there is only one exceptional initial direction corresponding to the
exponent $-L(\lambda)$. Since the initial phase is independent of the potential
and its distribution has no atoms in view of \eqref{eq:iid-stationary-Holder}, the probability of choosing this
direction is zero. If the two exponents coincide, both are equal to zero. Hence,
in either case, we have
\begin{equation}\label{eq:iid-cauchy-as-limit}
 \frac1N\log Q_{-N}\longrightarrow L(\lambda)
 \quad\text{a.s.}
\end{equation}
On the other hand, it follows from \eqref{eq:phase-logarithmic-increment-bound} and \eqref{eq:iid-moment-assumption} that
\[
 \int_{\mathbb R}dF(v)\int_M
 |h_\lambda(\phi,v)|\,d\mu(\phi)<\infty.
\]
The Birkhoff ergodic theorem \cite[Theorem~6.2.1]{DurrettPTE} implies that the averages of the stationary sequence of integrable
logarithmic increments in \eqref{eq:radial-increment-sum} converge in $L^1$. Since we have already identified their a.s.\ limit, we obtain
\begin{equation}\label{eq:iid-stationary-mean-increment}
 L(\lambda)
 =\int_{\mathbb R}dF(v)
                 \int_M h_\lambda(\phi,v)\,d\mu(\phi).
\end{equation}
As follows from the H\"older estimate \eqref{eq:iid-stationary-Holder}, the functions $\ell_0,\ell_\beta$ of \eqref{eq:pole-logarithm}
are integrable w.r.t.\ $\mu$. Thus, following the proof of \eqref{eq:LE-phase-P},
we cancel the two finite radial integrals, and obtain the formula for the Lyapunov exponent (cf. \eqref{eq:LE-phase-P})
\begin{equation}\label{eq:iid-LE-phase-law}
 L(\lambda)=\int_M f\,d\mu
 =\int_M\bigl(\log|\cos(\phi+\beta)|
             -\log|\cos\phi|\bigr)\,d\mu(\phi).
\end{equation}

The RHS of the stationary recursion \eqref{eq:stationary-recursion}
is independent of the current state. We define
\begin{equation}\label{eq:iid-coefficient-characteristic}
 a_\lambda(s)=\int_{\mathbb R}e^{isc_\lambda(v)}\,dF(v),
 \qquad
 g(x,s)=\int_Me^{is\tan(\phi+x)}\,d\mu(\phi),
\end{equation}
and obtain (cf. \eqref{eq:scalar-characteristic-endpoints})
\[
g(0,s)=a_\lambda(s)g(\beta,s).
\]
The non-atomicity and logarithmic integrability, which follow from the H\"older estimate
\eqref{eq:iid-stationary-Holder}, are precisely the properties that we need in the Abel--Frullani argument of
Section~\ref{sec:characteristic-representation}. Its application to \eqref{eq:iid-LE-phase-law} yields
the following important representation for the Lyapunov exponent (cf. \eqref{eq:characteristic-defect-formula})
\begin{equation}\label{eq:iid-characteristic-formula}
 L(\lambda)=\frac12\int_0^\infty
 |g(\beta,s)|^2(1-|a_\lambda(s)|^2)\,\frac{ds}{s}.
\end{equation}
We now prove that the Lyapunov exponent is bounded away from zero on the whole real axis.

We denote by $\mu_\lambda$ the stationary phase distribution used in \eqref{eq:iid-LE-phase-law},
by $g_\lambda(x,s)$ the corresponding characteristic transform \eqref{eq:iid-coefficient-characteristic}, and by $C_I,a_I$
the constants $C,a$ chosen for $I$ in the H\"older estimate \eqref{eq:iid-stationary-Holder}.

Let us define
\begin{equation}\label{eq:A}
 A(s):=\int_{\mathbb R}e^{isv/\sin\beta}\,dF(v).
\end{equation}
Then, the definition \eqref{eq:iid-coefficient-characteristic} implies
\[
 a_\lambda(s)
 =e^{is(2\cos\beta-\lambda)/\sin\beta}A(s),
 \qquad |a_\lambda(s)|=|A(s)|.
\]
For every $\sigma>0$, Tonelli's theorem yields
\[
\begin{aligned}
 \int_0^\sigma(1-|A(s)|^2)\,ds
 &=\int_{\mathbb R^2}dF(v)dF(w)
 \int_0^\sigma
 \left(1-\cos\frac{s(v-w)}{\sin\beta}\right)\,ds>0,
\end{aligned}
\]
since the inner integral is positive whenever $v\ne w$, and the non-degeneracy of $F$ implies that
\[
 (F\otimes F)\{v\ne w\}>0.
\]
Thus, as follows from the representation \eqref{eq:iid-characteristic-formula} for the Lyapunov exponent,
it suffices to find a common $\sigma>0$ such that
\begin{equation}\label{eq:iid-global-characteristic-bound}
 |g_\lambda(\beta,s)|\ge\tfrac12
 \qquad\text{for every }\lambda\in\mathbb R
 \text{ and }0\le s\le\sigma.
\end{equation}

Splitting the integral \eqref{eq:iid-coefficient-characteristic} over the sets where
$|\tan(\phi+\beta)|\le T$ and $|\tan(\phi+\beta)|>T$, and using the inequality
\[
 |e^{ix}-1|\le\min\{|x|,2\},
\]
we obtain, for every $T>0$,
\begin{equation}\label{eq:iid-characteristic-split}
 |g_\lambda(\beta,s)-1|
 \le |s|T+
 2\mu_\lambda\{|\tan(\phi+\beta)|>T\}.
\end{equation}
We first consider $\lambda$ in an interval $I$. For the pole $p_\beta$ of \eqref{eq:pole-logarithm}
and $T\ge1$, the angular metric \eqref{eq:projective-metric} yields
\[
 \{|\tan(\phi+\beta)|>T\}\subset B_{1/T}(p_\beta).
\]
Consequently, the H\"older estimate \eqref{eq:iid-stationary-Holder} and \eqref{eq:iid-characteristic-split} imply that
\[
 |g_\lambda(\beta,s)-1|
 \le |s|T+2C_IT^{-a_I}.
\]

Let us choose
\[
 T_I:=\max\{1,(8C_I)^{1/a_I}\},
 \qquad \sigma_I:=(4T_I)^{-1}.
\]
Then, for every $\lambda\in I$ and $0\le s\le\sigma_I$, we have
\begin{equation}\label{eq:iid-compact-characteristic-bound}
 |g_\lambda(\beta,s)-1|
 \le\tfrac14+\tfrac14=\tfrac12,
 \qquad |g_\lambda(\beta,s)|\ge\tfrac12.
\end{equation}

For large values of $|\lambda|$, we use the recursion \eqref{eq:reverse-riccati-recursion}
to estimate the stationary mass near the pole $p_\beta$.
We work w.r.t.\ the stationary distribution $\mathcal P_\lambda=\mu_\lambda\otimes F$ and set
\begin{equation}\label{eq:iid-stationary-pole-mass}
 \xi(\phi):=\frac{\cos(\phi+\beta)}{\cos\phi},
 \quad
 p_\lambda:=\mu_\lambda\{\phi:|\xi(\phi)|<1\},
 \quad
 \tau_R:=F\{|v|>R\}.
\end{equation}
Let us fix bounded intervals $J_1,J_2$ with
\begin{equation}\label{eq:d}
F(J_1),F(J_2)>0, \quad d:=\operatorname{dist}(J_1,J_2)>0,
\end{equation}
and set
\[
 q:=\frac12\min\{F(J_1),F(J_2)\}>0.
\]
Now we take $R$ sufficiently large such that we have
\begin{equation}\label{eq:iid-tail-radius-choice}
 J_1\cup J_2\subset[-R,R],
 \qquad F([-R,R])\ge\frac12,
 \qquad \frac{2\tau_R}{q}\le\frac18.
\end{equation}
All of the above conditions are satisfied in our setting since the intervals
are bounded, $q>0$ is fixed, and $\tau_R\to0$ as $R\to\infty$.

Let $v,w$ be the next potential values, distributed with respect to $F$ and independent
of the current phase. We apply the recursion \eqref{eq:reverse-riccati-recursion}
twice and obtain
\begin{equation}\label{eq:iid-two-step-riccati}
 \xi'=\lambda-v-\frac1\xi,
 \quad
 \xi''=\lambda-w-\frac1{\xi'}.
\end{equation}
For any current step $\xi\ne0$, at least one of the intervals $J_i$ satisfies
\[
 |\lambda-v-\xi^{-1}|\ge d/2
 \qquad\text{for every }v\in J_i.
\]
Therefore, on the event $\{v\in J_i,\, |w|\le R\}$, we have
\[
 |\xi'|\ge d/2,
 \qquad
 |\xi''|\ge|\lambda|-R-\frac2d\ge1
\]
whenever $|\lambda|\ge R+2/d+1$. Independence of the potential values now implies
\[
 \mathbf P\{v\in J_i,\ |w|\le R\mid\xi\}
 =F(J_i)F([-R,R])\ge q.
\]
If $\xi=0$, then $\xi'=\infty$ and $\xi''=\lambda-w$, so the same lower bound holds when $|\lambda|\ge R+1$.
Hence, for any given direction at the first step, we obtain
\begin{equation}\label{eq:iid-two-step-escape}
 \mathbf P\{|\xi''|\ge1\mid\xi\}\ge q
\end{equation}
for all sufficiently large $|\lambda|$.

Conversely, suppose that $|\xi|\ge1$, both $|v|,|w|\le R$,
and $|\lambda|\ge R+2$.
The first recursion in \eqref{eq:iid-two-step-riccati} implies
\[
 |\xi'|
 =\left|\lambda-v-\frac1\xi\right|
 \ge|\lambda|-|v|-\frac1{|\xi|}
 \ge|\lambda|-R-1\ge1.
\]
We apply  the recursion again and obtain
\[
 |\xi''|
 =\left|\lambda-w-\frac1{\xi'}\right|
 \ge|\lambda|-|w|-\frac1{|\xi'|}
 \ge|\lambda|-R-1\ge1.
\]
Thus, combining both steps, we obtain
\begin{equation}\label{eq:iid-two-step-entry}
 \{|\xi|\ge1,\ |\xi''|<1\}
 \subset\{|v|>R\}\cup\{|w|>R\},
\end{equation}
and the probability of the event on the r.h.s.\ is at most $2\tau_R$.

Using stationarity of the distribution, we conclude that
\[
\mathbf P\{|\xi|<1\}  = \mathbf P\{|\xi''|<1\} = p_\lambda,
\]
with $p_\lambda$ of \eqref{eq:iid-stationary-pole-mass}. Now we split the above event,
while taking into account the current value of $\xi$ and using the estimates \eqref{eq:iid-two-step-escape}--
\eqref{eq:iid-two-step-entry}, and obtain
\[
 \begin{aligned}
 p_\lambda
 &=\mathbf P\{|\xi|<1,\ |\xi''|<1\}
   +\mathbf P\{|\xi|\ge1,\ |\xi''|<1\}\\
 &\le(1-q)p_\lambda+2\tau_R(1-p_\lambda)
 \le(1-q)p_\lambda+2\tau_R,
 \end{aligned}
\]
therefore, after rearranging and using \eqref{eq:iid-tail-radius-choice}, we get
\begin{equation}\label{eq:iid-small-stationary-pole-mass}
 q\,p_\lambda\le2\tau_R,
 \qquad p_\lambda\le\frac{2\tau_R}{q}\le\tfrac18.
\end{equation}

The change of variables \eqref{eq:scalar-backward-phase} also yields
\begin{equation}\label{eq:iid-tangent-away-from-pole}
 \tan(\phi+\beta)=\frac{\xi^{-1}-\cos\beta}{\sin\beta},
 \quad
 |\tan(\phi+\beta)|
 \le T_\beta:=\frac{1+|\cos\beta|}{\sin\beta}
 \quad\text{if }|\xi|\ge1.
\end{equation}
Applying \eqref{eq:iid-characteristic-split} with $T=T_\beta$ and using \eqref{eq:iid-small-stationary-pole-mass} and \eqref{eq:iid-tangent-away-from-pole}, we obtain
\begin{equation}\label{eq:iid-large-parameter-characteristic-bound}
 |g_\lambda(\beta,s)-1|
 \le |s|T_\beta+2p_\lambda
 \le\tfrac12,
 \quad 0\le s\le\sigma_\infty:=(4T_\beta)^{-1},
\end{equation}
for every $|\lambda|\ge R_*:=R+\max\{2,1+2/d\}$ with $d$ of \eqref{eq:d}.

Finally, we apply \eqref{eq:iid-compact-characteristic-bound} on $I=[-R_*,R_*]$ and choose
\[
 \sigma:=\min\{\sigma_I,\sigma_\infty\}>0,
\]
then \eqref{eq:iid-global-characteristic-bound} holds for the above choice of $\sigma$.
Substitution into \eqref{eq:iid-characteristic-formula} yields the uniform bound for the
Lyapunov exponent (cf. \eqref{eq:global-positive-LE-infimum})
\begin{equation}\label{eq:iid-global-positive-infimum}
 \inf_{\lambda\in\mathbb R}L(\lambda)
 \ge\frac1{8\sigma}
       \int_0^\sigma(1-|A(s)|^2)\,ds>0,
\end{equation}
where  $A(s)$ is of \eqref{eq:A} and the strict inequality follows from the non-degeneracy argument above.
This finishes the proof of Theorem~\ref{th:scalar-positive}\textup{(ii)}.

\section{H\"older continuity of the integrated density of states
and the Lyapunov exponent}
\label{sec:continuity-and-means}

The strategy of the proof of Theorem~\ref{thm:projective-holder-criterion} is as follows.
First, we estimate the fractional moments of the Green function
$G_\omega(\lambda+iy,0,0)$. %
To do that, we use the Schur complement  and the real boundary values of the two half-line Stieltjes transforms,
and express the Green function in terms of the Wronskian of the corresponding decaying solutions.
We normalise the Cauchy boundary conditions of these solutions, and express the absolute value of the determinant as the sine
of their projective angle, and then apply assumption \eqref{eq:holder-projective-diagonal}.
We first obtain the fractional-moment estimate on the real axis and then pass to the upper half-plane, using the Poisson
representation. With the fractional-moment  estimate at hand, we prove H\"older continuity
of the integrated density of states using the small interval estimate \eqref{eq:cont-intro-small-interval},
and finally that of the Lyapunov exponent, which is connected to the integrated density of states via the Thouless formula.

\subsection{The Green function and the two half-line solutions}
\label{subsec:weyl-cut}

For $\operatorname{Im}z>0$, define the Green function
corresponding to $H_\omega$ of \eqref{eq:uld-schrodinger} by
\begin{equation}\label{eq:cont-Green-definition}
 G_\omega(z,m,n)
 :=
 \langle\delta_m,(H_\omega-z)^{-1}\delta_n\rangle,
 \qquad
 \delta_j(k)=
 \begin{cases}
  1,&k=j,\\
  0,&k\ne j,
 \end{cases}
\end{equation}
where $\{\delta_j\}_{j\in\mathbb Z}$ is the standard orthonormal basis of $\ell^2(\mathbb Z)$.
The spectral measure at site zero is
\begin{equation}\label{eq:spec-meas}
 \sigma_\omega(B)
 :=
 \langle\delta_0,\mathbf1_B(H_\omega)\delta_0\rangle,
 \qquad
 \sigma_\omega(\mathbb R)=1.
\end{equation}
In particular, we have
\begin{equation}\label{eq:cont-diagonal-Stieltjes}
 G_\omega(z,0,0)
 =
 \int_{\mathbb R}\frac{d\sigma_\omega(t)}{t-z},
 \qquad
 \widehat N(B)=\mathbf E_{\mathbf P}\{\sigma_\omega(B)\}.
\end{equation}
The integrated density of states \eqref{eq:main-ids-counting} is
\begin{equation}\label{eq:cont-IDS-definition}
 N(\lambda):= \widehat N((-\infty,\lambda]).
\end{equation}

Let $H_\omega^+$ and $H_\omega^-$ be the restrictions of $H_\omega$ of
\eqref{eq:uld-schrodinger}
 to $[1,\infty)\cap\mathbb Z$ and
$(-\infty,-1]\cap\mathbb Z$, respectively, with
Dirichlet boundary condition $u_0=0$.
We denote the corresponding Stieltjes transforms by
\begin{equation}\label{eq:cont-Weyl-functions}
 \begin{aligned}
 m_\pm(z)
 &:=
 \langle\delta_{\pm1},(H_\omega^\pm-z)^{-1}\delta_{\pm1}\rangle
 =\int_{\mathbb R}\frac{d\sigma_\pm(t)}{t-z},%
 \end{aligned}
\end{equation}
where $\sigma_\pm$ are the spectral measures of $H_\omega^\pm$ corresponding to the vectors
$\delta_{\pm1}$, respectively. Then, using the Schur complement, we obtain
\begin{equation}\label{eq:cont-Green-Schur}
 G_\omega(z,0,0)
 =
 \frac1{V_0(\omega)-z-m_+(z)-m_-(z)};
\end{equation}
see also \cite[Section~12.1, (12.6)]{AW}.

By using assumption \textup{\eqref{ass:holder-positive}}
of Theorem~\ref{thm:projective-holder-criterion}
and the multiplicative ergodic theorem \cite{Oseledets}, we obtain that the two decaying solutions exist for each fixed $\lambda\in U$ and a.e. trajectory.
Their existence follows from Fubini's theorem for a.e. pair $(\omega,\lambda)$ with $\lambda\in U$.

\subsection{Identification of the real boundary values}
\label{subsec:weyl-boundary-identification}

For a fixed trajectory, $u_0^+=0$ would make the
square-summable right solution a Dirichlet
eigenfunction of $H_\omega^+$.
The Dirichlet point spectrum is countable,
and the same argument applies to $u_0^-=0$ and $H_\omega^-$.
Thus $u_0^+u_0^-\ne0$ for a.e.\ $\lambda\in U$
for which the two decaying solutions exist.

We normalise $u_0^+=1$ and set
\[
 w^+:=\{u_n^+\}_{n\ge1}.
\]
The eigenvalue equation
\eqref{eq:fde} yields
\begin{equation}\label{eq:cont-halfline-forced-equation}
 (H_\omega^+-\lambda)w^+=-\delta_1.
\end{equation}
We also have $w^+\in\mathcal D(H_\omega^+)$, since
the sequence $V_\omega w^+$ is the sum of
$\lambda w^+$, two shifted square-summable
sequences, and a vector supported at the boundary.

The vector $\delta_1$ is cyclic for $H_\omega^+$.
Let
\[
 \mathcal U_+:
 \ell^2([1,\infty)\cap\mathbb Z)
 \longrightarrow L^2(\sigma_+)
\]
be its unitary spectral representation. Then we have
\[
 \mathcal U_+\delta_1=1,
 \qquad
 \mathcal U_+H_\omega^+\mathcal U_+^{-1}f(t)=tf(t),
 \qquad
 \sigma_+(\mathbb R)=1.
\]
Applying $\mathcal U_+$ to
\eqref{eq:cont-halfline-forced-equation}, we obtain
\[
 (t-\lambda)(\mathcal U_+w^+)(t)=-1,
\]
consequently,
\begin{equation}\label{eq:cont-halfline-spectral-integrability}
 (\mathcal U_+w^+)(t)=-\frac1{t-\lambda},
 \qquad
 \int_{\mathbb R}\frac{d\sigma_+(t)}{|t-\lambda|^2}
 =\|\mathcal U_+w^+\|_{L^2(\sigma_+)}^2
 =\|w^+\|^2<\infty.
\end{equation}
Since $\sigma_+$ has mass one, the
Cauchy--Schwarz inequality implies
\[
 \int_{\mathbb R}\frac{d\sigma_+(t)}{|t-\lambda|}
 \le
 \left(
 \int_{\mathbb R}\frac{d\sigma_+(t)}{|t-\lambda|^2}
 \right)^{1/2}
 =\|w^+\|.
\]
Using the definition \eqref{eq:cont-Weyl-functions} and the dominated
convergence theorem, we therefore obtain
\begin{equation}\label{eq:cont-Weyl-real-boundary}
 m_+(\lambda+i0)
 =\int_{\mathbb R}\frac{d\sigma_+(t)}{t-\lambda}
 =-\langle\delta_1,w^+\rangle
 =-u_1^+.
\end{equation}
Similarly, with $u_0^-=1$, we have
\[
 m_-(\lambda+i0)=-u_{-1}^-.
\]

We may now multiply either solution by an arbitrary
nonzero constant. Define the Wronskian of $u^+$ and
$u^-$ by
\[
 W:=u_{-1}^-u_0^+-u_0^-u_{-1}^+.
\]
Combining \eqref{eq:cont-Green-Schur},
\eqref{eq:cont-Weyl-real-boundary}, and the
eigenvalue equation \eqref{eq:fde}
at site zero, we obtain
\begin{equation}\label{eq:cont-Wronskian-Green}
 G_\omega(\lambda+i0,0,0)
 =
 \frac{u_0^-u_0^+}
      {u_{-1}^-u_0^+-u_0^-u_{-1}^+}
 =
 \frac{u_0^-u_0^+}{W}
\end{equation}
whenever $W\ne0$.

Recall how the r.h.s.\ of \eqref{eq:cont-Wronskian-Green} is
expressed on the projective line. Let us set
\begin{equation}\label{eq:cont-normalised-solution-vectors}
 v^\pm:=(u_0^\pm,u_{-1}^\pm)^{\mathsf T},
 \qquad
 e^\pm:=\frac{v^\pm}{\|v^\pm\|},
 \quad
 e_\theta:=(\cos\theta,\sin\theta)^{\mathsf T},
\end{equation}
and let $\theta^\pm\in M$ be the corresponding
projective angles
\begin{equation}\label{eq:cont-cut-projective-angles}
 [v^\pm]=[e_{\theta^\pm}],
\end{equation}
where $[v^\pm]$ denotes the line spanned by $v^\pm$ as in \eqref{eq:line-spanned}. For the angular metric $d(\cdot, \cdot)$ of \eqref{eq:projective-metric}, we have
\begin{equation}\label{eq:cont-angle-determinant}
 |\det(e^-,e^+)|
 =|\sin(\theta^+-\theta^-)|
 =\sin d(\theta^+,\theta^-),
 \quad
 0\le d(\theta^+,\theta^-)\le\pi/2,
\end{equation}
and, moreover,
\[
 |u_0^-u_0^+|
 =\|v^-\|\|v^+\|\,|e_1^-e_1^+|,
 \quad
 |W|
 =\|v^-\|\|v^+\|\,|\det(e^-,e^+)|.
\]
Thus \eqref{eq:cont-Wronskian-Green} yields the bound on the Green function
\begin{equation}\label{eq:cont-Green-small-angle}
 |G_\omega(\lambda+i0,0,0)|
 =
 \frac{|e_1^-e_1^+|}
      {|\det(e^-,e^+)|}
 \le
 \frac1{|\sin(\theta^+-\theta^-)|},
\end{equation}
and on the set where the two above projective directions
coincide, the last expression is understood as $+\infty$.

\subsection{The fractional moment on the real axis}
\label{subsec:cont-projective-fractional-moment}

We fix an interval $I\subset U$ and choose $h_I\in(0,1]$ such that
\begin{equation}\label{eq:cont-I1-margin}
 I_1:=I+[-h_I,h_I]\subset U.
\end{equation}
By assumption \textup{\eqref{ass:holder-projective}}, %
there exist $C_{I_1}<\infty$ and $\alpha>0$ such that on the neighbourhood $\Delta_r$ of the diagonal
\eqref{eq:projective-diagonal-neighbourhood} we have the H\"older estimate
\[
\mu_\lambda^{+,-}(\Delta_r)
 \le C_{I_1}r^\alpha,
 \qquad 0<r\le1,
\]
for a.e. $\lambda\in I_1$. Increasing $C_{I_1}$ if necessary, we can use this bound also for $r>1$.

For $0\le d\le\pi/2$, we have $\sin d\ge2d/\pi$, hence, for any $t\ge0$,
\[
\mu_\lambda^{+,-}
 \{(\phi,\psi):|\sin(\phi-\psi)|<e^{-t}\}
 \le
\mu_\lambda^{+,-}(\Delta_{(\pi/2)e^{-t}})
 \le
 C_{I_1}(\pi/2)^\alpha e^{-\alpha t}.
\]
Then, for $0<s<\min\{\alpha,1\}$, Tonelli's theorem implies
\begin{equation}\label{eq:cont-small-angle-layer-cake}
 \begin{aligned}
 \int_{M^2}
 |\sin(\phi-\psi)|^{-s}
                 \,d\mu_\lambda^{+,-}(\phi,\psi)
 &=
 1+s\int_0^\infty e^{st}
\mu_\lambda^{+,-}
 \{|\sin(\phi-\psi)|<e^{-t}\}\,dt\\
 &\le
 1+\frac{s(\pi/2)^\alpha C_{I_1}}{\alpha-s},
 \end{aligned}
\end{equation}
where we used that
\[
 e^{sY}=1+s\int_0^Y e^{st}\,dt,
 \quad
 Y=-\log|\sin(\phi-\psi)|.
\]
Combining \eqref{eq:cont-Green-small-angle}, \eqref{eq:holder-joint-projective-measure},
and \eqref{eq:cont-small-angle-layer-cake}, we obtain
\begin{equation}\label{eq:cont-boundary-fractional-bound}
 \E_{\Prob}|G_\omega(\lambda+i0,0,0)|^s
 \le
 C_{I_1,s}
 :=
 1+\frac{s(\pi/2)^\alpha C_{I_1}}{\alpha-s}
 <\infty
\end{equation}
for  a.e. $\lambda\in I_1$.

\subsection{Passage to the upper half-plane}
\label{subsec:cont-Poisson}

\begin{lemma}\label{lem:cont-Borel-Poisson}
Let $\sigma$ be a nonzero finite positive measure
on $\mathbb R$, and let
\begin{equation}\label{eq:fsigma-py}
 F_\sigma(z)
 :=
 \int_{\mathbb R}\frac{d\sigma(t)}{t-z},
 \qquad
 P_y(u):=\frac1\pi\frac{y}{u^2+y^2}.
\end{equation}
For $0<s<1$, set $c_s:=\cos(\pi s/2)>0$.
Then we have
\begin{equation}\label{eq:cont-Borel-Poisson-bound}
 c_s|F_\sigma(x+iy)|^s
 \le
 \int_{\mathbb R}P_y(x-t)
          |F_\sigma(t+i0)|^s\,dt
 \le
 c_s^{-1}|F_\sigma(x+iy)|^s.
\end{equation}

\noindent Moreover,  if we set
\begin{equation}\label{eq:H-h}
 H_s(z):=(-iF_\sigma(z))^s,
 \qquad h_s(z):=\operatorname{Re}H_s(z),
\end{equation}
using the analytic branch of the power on the right half-plane, then
\begin{equation}\label{eq:cont-positive-harmonic-power}
 c_s|F_\sigma(z)|^s
 \le h_s(z)\le |F_\sigma(z)|^s,
 \quad
 h_s(x+iy)=\int_{\mathbb R}P_y(x-t)h_s(t+i0)\,dt.
\end{equation}
\end{lemma}

\begin{proof}
For $\operatorname{Im}z\ge\eta>0$, we have
\[
 \left|\frac{\partial}{\partial z}\frac1{t-z}\right|
 =\frac1{|t-z|^2}\le\eta^{-2},
 \qquad t\in\mathbb R.
\]
Since $\sigma$ is a finite measure, we can %
differentiate under the integral \eqref{eq:fsigma-py} defining $F_\sigma$.
Thus $F_\sigma$ is analytic there, and for any $z=x+iy$ with $y>0$, we have
\[
 \operatorname{Re}(-iF_\sigma(z))
 =\operatorname{Im}F_\sigma(z)
 =y\int_{\mathbb R}\frac{d\sigma(t)}{(t-x)^2+y^2}>0.
\]
Hence, we can choose an angle $\vartheta(z)\in(-\pi/2,\pi/2)$ and write
\[
 -iF_\sigma(z)=|F_\sigma(z)|e^{i\vartheta(z)}.
\]
The function $H_s$ of \eqref{eq:H-h} is analytic, and
\[
 h_s(z)
 =
 |F_\sigma(z)|^s\cos(s\vartheta(z)),
\]
and, since $0<s<1$, we have
\[
 c_s=\cos(\pi s/2)
 \le\cos(s\vartheta(z))\le1.
\]
This proves the first two inequalities in
\eqref{eq:cont-positive-harmonic-power} and, in
particular, positivity of $\operatorname{Re}H_s$.

Consider the conformal map
\[
 \kappa(w):=i\frac{1+w}{1-w},
\]
then, for any $|w|<1$, we have
\[
 \operatorname{Im}\kappa(w)
 =
 \frac{1-|w|^2}{|1-w|^2}>0.
\]
Thus both compositions $-iF_\sigma\circ\kappa$ and
$H_s\circ\kappa$ are analytic in the unit disc
and have positive real part.

Choose $s<q<1$. Smirnov's theorem for analytic
functions with positive real part \cite[Chapter~2]{DurenHp} yields
\[
 -iF_\sigma\circ\kappa\in H^q,
\]
where $H^q$ denotes the Hardy space on the unit disc. Since $|H_s|^{q/s}=|F_\sigma|^q$, it follows that
\[
 H_s\circ\kappa\in H^{q/s},
 \qquad q/s>1.
\]
For every function in the Hardy space $H^p$, $p>1$, its real
part is the Poisson integral of its boundary values \cite{DurenHp}.
Applying this representation to $H_s\circ\kappa$, we obtain
\[
h_s(\kappa(w))
=
\frac1{2\pi}\int_0^{2\pi}
\frac{1-|w|^2}{|e^{it}-w|^2}
h_s(\kappa(e^{it}))\,dt,
\quad w\in\mathbb D.
\]

The conformal map $\kappa$ maps the unit circle, except for the point $1$, onto the real axis.
We change variables by setting $u=\kappa(e^{it})$, and, with respect to this change of variables, the Poisson measure of
the unit disk is mapped to the Poisson measure of the
upper half-plane. Thus, if we denote $z=x+iy=\kappa(w)$, where $y>0$,
then, using the boundary values $h_s(u+i0)$, we obtain
\[
h_s(x+iy)
=
\int_{\mathbb R}
\frac{y}{\pi((x-u)^2+y^2)}
h_s(u+i0)\,du,
\]
which yields the last equality in \eqref{eq:cont-positive-harmonic-power}.
Combining the above identity with $c_s|F_\sigma|^s\le h_s\le|F_\sigma|^s$
yields \eqref{eq:cont-Borel-Poisson-bound}.
\end{proof}

By definition \eqref{eq:cont-diagonal-Stieltjes}, the transform $F_{\sigma_\omega}$ of
Lemma~\ref{lem:cont-Borel-Poisson} is $G_\omega(\,\cdot\,,0,0)$.
Set $h=h_I$ of \eqref{eq:cont-I1-margin}. The r.h.s.\ inequality of
\eqref{eq:cont-Borel-Poisson-bound} and the crude resolvent bound
\[
 \|(H_\omega-z)^{-1}\|
 \le(\operatorname{Im}z)^{-1}
\]
then imply for any $0 < s < 1$
\begin{equation}\label{eq:cont-Borel-Poisson-reverse}
 \int_{\mathbb R}P_h(\lambda-t)
 |G_\omega(t+i0,0,0)|^s\,dt
 \le
 c_s^{-1}|G_\omega(\lambda+ih,0,0)|^s
 \le c_s^{-1}h^{-s}.
\end{equation}

For $0<y\le h$ and $|u|\ge h$, we have for $P_\cdot(\cdot)$ of \eqref{eq:fsigma-py}
\begin{equation}\label{eq:cont-Poisson-tail-comparison}
 P_y(u)\le P_h(u),
 \quad
 h(u^2+y^2)-y(u^2+h^2)
 =(h-y)(u^2-hy)\ge0.
\end{equation}
If $\lambda\in I$ and $t\notin I_1$
of \eqref{eq:cont-I1-margin},
then $|\lambda-t|\ge h$.
Combining  the l.h.s.\ inequality in \eqref{eq:cont-Borel-Poisson-bound},
Tonelli's theorem, \eqref{eq:cont-boundary-fractional-bound}, \eqref{eq:cont-Borel-Poisson-reverse},
and \eqref{eq:cont-Poisson-tail-comparison}, we obtain for $0<y\le h$
\[
 \begin{aligned}
 \E_{\Prob}|G_\omega(\lambda+iy,0,0)|^s
 &\le
 c_s^{-1}\int_{I_1}P_y(\lambda-t)
 \E_{\Prob}|G_\omega(t+i0,0,0)|^s\,dt\\
 &\quad+
 c_s^{-1}\E_{\Prob}
 \int_{\mathbb R\setminus I_1}P_h(\lambda-t)
 |G_\omega(t+i0,0,0)|^s\,dt\\
 &\le
 c_s^{-1}(C_{I_1,s}+c_s^{-1}h^{-s}),
 \end{aligned}
\]
where we used $\int_{I_1}P_y(\lambda-t)\,dt\le1$ in the bound of the first term.
For $y\ge h$, using the crude resolvent bound, we get
$|G_\omega(\lambda+iy,0,0)|^s\le h^{-s}$.
Consequently, combining both bounds, we obtain
\begin{equation}\label{eq:cont-upper-half-plane-fractional}
 \sup_{\lambda\in I,\ y>0}
 \E_{\Prob}|G_\omega(\lambda+iy,0,0)|^s
 \le M_{I,s}<\infty.
\end{equation}

\subsection{The integrated density of states and the
logarithmic potential}
\label{subsec:cont-IDS-and-LE}

For $|t-\lambda|\le r$, we have
\[
 \frac{r}{(t-\lambda)^2+r^2}\ge\frac1{2r}.
\]
We integrate the above inequality over $[\lambda-r,\lambda+r]$ w.r.t.\ the spectral measure $\sigma_\omega$ of \eqref{eq:spec-meas}
and use the definition \eqref{eq:cont-diagonal-Stieltjes} to obtain
\[
 \sigma_\omega([\lambda-r,\lambda+r])
 \le2r\,\operatorname{Im}G_\omega(\lambda+ir,0,0).
\]
Since the total mass of $\sigma_\omega$ is one, combining the above estimate with the elementary bound
$\min\{1,y\}\le y^s$, $0<s<1$, we get
\begin{equation}\label{eq:cont-samplewise-small-interval}
 \begin{aligned}
 \sigma_\omega([\lambda-r,\lambda+r])
 &\le\min\{1,2r\,\operatorname{Im}
                     G_\omega(\lambda+ir,0,0)\}\\
 &\le(2r)^s|G_\omega(\lambda+ir,0,0)|^s.
 \end{aligned}
\end{equation}
By taking expectation, while using the definition \eqref{eq:cont-diagonal-Stieltjes}, and then
applying \eqref{eq:cont-upper-half-plane-fractional}, we obtain our main estimate on the Integrated Density of States measure
\begin{equation}\label{eq:cont-IDS-small-interval}
 \widehat N([\lambda-r,\lambda+r])
 \le2^sM_{I,s}r^s,
 \qquad\lambda\in I,\quad r>0.
\end{equation}
Now we let $r\downarrow0$, and conclude that $\widehat N$ has no atoms in $U$.
For $\lambda<\lambda'$ in $I$, we apply the same bound with centre of the interval being
$(\lambda+\lambda')/2$ and radius $(\lambda'-\lambda)/2$, and get the asserted H\"older continuity
\begin{equation}\label{eq:cont-IDS-Holder}
 |N(\lambda)-N(\lambda')|
 \le C_I|\lambda-\lambda'|^s,
 \qquad\lambda,\lambda'\in I.
\end{equation}

We also need the logarithmic moment of $\widehat N$. We compute
\[
 H_\omega\delta_0
 =\delta_{-1}+V_0(\omega)\delta_0+\delta_1
\]
and apply the spectral theorem
\[
 \int_{\mathbb R}t^2\,d\sigma_\omega(t)
 =\|H_\omega\delta_0\|^2
 =V_0(\omega)^2+2.
\]
Using $(1+|t|)^2\le2(1+t^2)$, we apply Jensen's inequality w.r.t.\ the spectral measure $\sigma_\omega$
and then average over $\omega$
\begin{equation}\label{eq:cont-IDS-log-moment}
 \begin{aligned}
 \int_{\mathbb R}\log(1+|t|)\,\widehat N(dt)
 &=\mathbf E_{\mathbf P}
 \left\{\int_{\mathbb R}\log(1+|t|)
                         \,d\sigma_\omega(t)\right\}\\
 &\le\frac12\log2
 +\frac12\mathbf E_{\mathbf P}
       \{\log(V_0(\omega)^2+3)\}<\infty,
 \end{aligned}
\end{equation}
where finiteness follows from \eqref{eq:holder-log-moment-assumption} and
\[
 \log(V_0^2+3)\le\log3+2\log(1+|V_0|).
\]

For the relation between the moduli of continuity of the Integrated
Density of States and the Lyapunov exponent, see
\cite{GoldsteinSchlag,ALSZ}.
Since the estimate \eqref{eq:cont-IDS-small-interval} holds for all
$r>0$, we can give a short direct proof of the H\"older continuity
of the Lyapunov exponent.

Note that we have for any $h>0$
\[
 \log\left(1+\frac{h}{x}\right)
 =\int_x^\infty\frac{h}{r(r+h)}\,dr,
 \qquad x>0.
\]
For $a\in I$ and $h>0$, we use Tonelli's theorem and
\eqref{eq:cont-IDS-small-interval} to obtain
\[
 \begin{aligned}
 \int_{\mathbb R}
 \log\left(1+\frac{h}{|a-t|}\right)\widehat N(dt)
 &=\int_0^\infty
 \frac{h\,\widehat N([a-r,a+r])}{r(r+h)}\,dr\\
 &\le 2^sM_{I,s}h^s
 \int_0^\infty\frac{u^{s-1}}{1+u}\,du
 \le C_Ih^s,
 \end{aligned}
\]
where the last inequality holds since $0<s<1$.

The Herbert--Jones--Thouless formula
\cite[Section~12.2]{AW}, \cite[Section~11]{Pa-Fi:92}
states that we have the following relation between the Lyapunov
exponent and the IDS measure
\begin{equation}\label{eq:cont-Thouless-formula}
 L(\lambda)=
 \int_{\mathbb R}\log|\lambda-t|\,\widehat N(dt).
\end{equation}
Thus, for $\lambda,\lambda'\in I$, $\lambda\ne\lambda'$, we have
\[
 L(\lambda')-L(\lambda)
 \le
 \int_{\mathbb R}
 \log\left(1+\frac{|\lambda'-\lambda|}{|\lambda-t|}\right)
 \widehat N(dt)
 \le C_I|\lambda'-\lambda|^s.
\]
Interchanging $\lambda$ and $\lambda'$, we obtain
\begin{equation}\label{eq:cont-LE-Holder}
 |L(\lambda)-L(\lambda')|
 \le C_I|\lambda-\lambda'|^s,
 \qquad \lambda,\lambda'\in I.
\end{equation}
This completes the proof of Theorem~\ref{thm:projective-holder-criterion}.

\section{Half-line phases and H\"older regularity}
\label{sec:uniqueness-and-regularity}

We will now identify the stationary joint distribution of the phase and the state of
the chain with the joint distribution of the right half-line phase and the current
state of the chain. We will then use the conditional distributions of the two
half-line phases to estimate the probability that the two Oseledets directions are
close to one another.

For both classes of potentials in Corollary~\ref{thm:holder-ids-le}, ergodicity
follows from Section~\ref{sec:preliminaries}, the logarithmic moment condition
\eqref{eq:holder-log-moment-assumption} follows from boundedness of the potential or
from \eqref{eq:iid-moment-assumption}, and Theorem~\ref{th:scalar-positive} yields
$L(\lambda)>0$ for every $\lambda\in\mathbb R$. Thus, to apply
Theorem~\ref{thm:projective-holder-criterion}, it remains to verify
\eqref{eq:holder-projective-diagonal}.

Fix an interval $I\subset\mathbb R$.

Using the same $\beta\in(0,\pi)$ as in \eqref{eq:scalar-backward-phase}, we define
\begin{equation}\label{eq:cont-incoming-ratios}
 \frac{u_n^+}{u_{n+1}^+}
 = \frac{\cos(\phi_n^++\beta)}{\cos\phi_n^+},
 \quad
 \frac{u_n^-}{u_{n-1}^-}
 = \frac{\cos(\phi_n^-+\beta)}{\cos\phi_n^-},
\end{equation}
the right and left Pr\"ufer variables, respectively. As in
\eqref{eq:scalar-backward-phase}, ratios with a
zero denominator represent points of the projective line. The Pr\"ufer variables in
\eqref{eq:cont-incoming-ratios} satisfy
\begin{equation}\label{eq:cont-incoming-recursions}
 \phi_{n-1}^+
 =T_{c_\lambda(X_n)}\phi_n^+,
 \qquad
 \phi_{n+1}^-
 =T_{c_\lambda(X_n)}\phi_n^-.
\end{equation}

In the Markov and hidden Markov cases, we condition on the state $X_0=v$.
In the i.i.d.\ case, we use $X_j=V_j$ and condition on $V_0=v$.
For any Borel set $B\subset M$, we define the conditional distributions of $\phi_0^\pm$ by
\begin{equation}\label{eq:cont-incoming-conditional-laws}
 \eta_{\lambda,v}^\pm(B)
 :=
 \mathbf E_{\mathbf P}
 \{\delta_{\phi_0^\pm}(B)\mid X_0=v\}.
\end{equation}
The corresponding joint and marginal measures are
\begin{equation}\label{eq:cont-incoming-joint-laws}
 \mathcal P_\lambda^\pm(d\phi,dv)
 :=
 \eta_{\lambda,v}^\pm(d\phi)\,dF(v),
 \qquad
 \eta_\lambda^\pm(B)
 :=
 \int_S\eta_{\lambda,v}^\pm(B)\,dF(v).
\end{equation}

We also denote by $\mu_{\lambda,v}^\pm$ the conditional distributions of the angles
$\theta^\pm$
of \eqref{eq:cont-cut-projective-angles}, given $X_0=v$, namely, for any Borel set
$B\subset M$ we have
\[
\mu_{\lambda,v}^\pm(B) := \mathbf E_{\mathbf P}
 \{\delta_{\theta^\pm}(B)\mid X_0=v\}.
\]

\begin{proposition}\label{prop:cont-conditional-measures}
Consider the operator $H_\omega$ of \eqref{eq:uld-schrodinger} with a Markov or a
hidden Markov potential
satisfying \eqref{eq:uld-gap}--\eqref{eq:uld-observation},
or an i.i.d.\ potential with a non-degenerate common distribution satisfying
\eqref{eq:iid-moment-assumption}.
Then the following holds.

(i) For every $\lambda\in\mathbb R$, the joint distribution of the right half-line
phase $\phi_0^+$ and the state $X_0$ is the unique stationary distribution with
state marginal $F$ for the transition operator \eqref{eq:joint-test-transition}.

In the notation of \eqref{eq:stationary-joint},
\eqref{eq:cont-incoming-conditional-laws} and \eqref{eq:cont-incoming-joint-laws},
we have
\begin{equation}\label{eq:cont-phase-measure-identification}
\mathcal P=\mathcal P_\lambda^+,\quad
\mu_v=\eta_{\lambda,v}^+
\quad\text{for }F\text{-a.e. }v,\quad
\nu=\eta_\lambda^+.
\end{equation}
In particular, in the i.i.d.\ case, the stationary distribution $\mu$ of the phase
in \eqref{eq:iid-LE-phase-law} is unique and
\[
\mu=\eta_\lambda^+=\eta_\lambda^-.
\]
Moreover, for every fixed initial direction $\Phi_0\in M$, the distributions
$\nu_{N,\lambda}^{\Phi_0}$ of
\eqref{eq:intro-finite-projective-measures} converge weakly, as $N\to\infty$, to the
distribution of the stable Oseledets
direction $\theta_\lambda^+$ of \eqref{eq:holder-halfline-directions}.

\noindent (ii) For every fixed $\lambda\in\mathbb R$, the images of the conditional
phase distributions
$\mu_{X_n}$ by the successive Riccati maps converge weakly, with probability one, to
the Dirac mass at the right half-line phase $\phi_0^+$, i.e.,
\[
\bigl(T_{c_\lambda(X_1)}\circ\cdots\circ
T_{c_\lambda(X_n)}\bigr)_*\mu_{X_n}
\xrightarrow[n\to\infty]{w^*}
\delta_{\phi_0^+}.
\]

\noindent (iii) Suppose that there exist $\alpha>0$ and nonnegative functions
$K_\lambda$, $\lambda\in I$, such that
\begin{equation}\label{eq:cont-integrated-holder-constant}
 \sup_{\lambda\in I}\int_S K_\lambda(v)\,dF(v)<\infty
\end{equation}
and, for a.e. $\lambda\in I$ and $F$-a.e. $v$,
\begin{equation}\label{eq:cont-required-projective-bound}
\mu_{\lambda,v}^-(B_r(z))
\le K_\lambda(v)r^\alpha,
\qquad z\in M,\quad 0<r\le1.
\end{equation}
Then the joint distribution of the two Oseledets directions satisfies
\[
\mu_\lambda^{+,-}(\Delta_r)
\le r^\alpha\int_S K_\lambda(v)\,dF(v),
\qquad 0<r\le1,
\]
for a.e. $\lambda\in I$, and hence satisfies \eqref{eq:holder-projective-diagonal}.

\end{proposition}

\begin{proof}
(i) Let us first show that the conditional distributions of the right and left
Pr\"ufer variables satisfy the stationary recursions for the original and the
reversed chains, respectively,
\begin{equation}\label{eq:cont-incoming-conditional-recursion}
\begin{aligned}
 \eta_{\lambda,v}^+
 &=
 \int_S
 (T_{c_\lambda(w)})_*\eta_{\lambda,w}^+
                    \,K(v,dw),\quad
 \eta_{\lambda,v}^-
 =
 \int_S
 (T_{c_\lambda(w)})_*\eta_{\lambda,w}^-
                    \,K^\leftarrow(v,dw).
\end{aligned}
\end{equation}
Indeed, $\phi_1^+$ depends only on the states to the right of $X_1$ and
$\phi_{-1}^-$ only on those to the left of $X_{-1}$. Thus, given the state $X_1$,
the phase $\phi_1^+$ is independent of $X_0$, and the same holds for $\phi_{-1}^-$
given $X_{-1}$. Conditioning in \eqref{eq:cont-incoming-recursions} on the states
$X_1$ and $X_{-1}$, respectively, and using stationarity and
\eqref{eq:reversed-kernel}, we obtain
\eqref{eq:cont-incoming-conditional-recursion}.

Comparing the first identity in \eqref{eq:cont-incoming-conditional-recursion} with
\eqref{eq:stationary-recursion}, we see that the distribution $\mathcal P_\lambda^+$
is stationary for the transition operator \eqref{eq:joint-test-transition}. In the
Markov and hidden Markov cases, Proposition~\ref{prop:markov-stationary-uniqueness}
now yields \eqref{eq:cont-phase-measure-identification}.

In the i.i.d.\ case, we have the equality $K(v,dw)=dF(w)$, thus
\eqref{eq:stationary-recursion} implies that every joint stationary distribution
with state marginal $F$ is of the form $\mu\otimes F$, where $\mu$ is a stationary
phase distribution. The proof of uniqueness in
Proposition~\ref{prop:markov-stationary-uniqueness} applies to this case as well,
since \eqref{eq:iid-moment-assumption} ensures logarithmic integrability,
Theorem~\ref{th:scalar-positive}(ii) yields the strict positivity of the Lyapunov
exponent $L(\lambda)$, and, as follows from \eqref{eq:iid-stationary-Holder}, $\mu$
has no atoms. Thus, \eqref{eq:cont-phase-measure-identification} holds in this
case as well, and, since we have the equality of kernels $K^\leftarrow=K$,
both marginals $\eta_\lambda^\pm$ coincide with $\mu$.

Let us now fix an initial direction $\Phi_0\in M$. In the Markov and hidden Markov
cases the reversed chain satisfies the same norm gap condition, see
\eqref{eq:reversed-gap}. Hence the second identity in
\eqref{eq:cont-incoming-conditional-recursion} and \eqref{eq:limiting-Holder} imply
that $\eta_\lambda^-$ has no atoms. In the i.i.d.\ case the absence of atoms follows
from \eqref{eq:iid-stationary-Holder}.

The exceptional direction for the backward evolution is determined by the solution
$u^-$ decaying at $-\infty$. Since $\phi_1^-$ has distribution $\eta_\lambda^-$ and
the change of variables in \eqref{eq:cont-incoming-ratios} is a bijection of the
projective line, we obtain
\[
 \mathbf P\{[(u_1^-,u_0^-)^{\mathsf T}]=\Phi_0\}=0.
\]
Let $v_n=(u_{n+1},u_n)^{\mathsf T}$, with $[v_0]=\Phi_0$, and
$v_n^+=(u_{n+1}^+,u_n^+)^{\mathsf T}$. The Lyapunov exponent that corresponds to
both solutions for the backward evolution is $L(\lambda)$ a.s., hence the Wronskian
identity \eqref{eq:markov-wronskian-convergence} yields
\[
 d([v_{-N}],[v_{-N}^+])\longrightarrow0
 \quad\text{a.s. as }N\to\infty.
\]
Since the distribution of $[v_{-N}]$ is $\nu_{N,\lambda}^{\Phi_0}$ of
\eqref{eq:intro-finite-projective-measures} and, by stationarity of the potential,
$[v_{-N}^+]$ has the same distribution as $\theta_\lambda^+$ of
\eqref{eq:holder-halfline-directions}, we obtain the asserted weak convergence.

\noindent (ii) For completeness, we prove the convergence of the conditional phase
distributions stated in (ii).

Let $\mathcal F_n^+$ be the sigma-algebra generated by the states $X_0,\ldots,X_n$.
Iterating the first recursion in \eqref{eq:cont-incoming-recursions}, we obtain
\[
\phi_0^+
=T_{c_\lambda(X_1)}\circ\cdots\circ
T_{c_\lambda(X_n)}\phi_n^+.
\]
Since $\phi_n^+$ is determined by the potential to the right of $n$, the Markov property
and \eqref{eq:cont-phase-measure-identification} imply that its conditional
distribution given $\mathcal F_n^+$ is $\mu_{X_n}$.
Thus, for every $b\in C(M)$, we have
\[
\begin{aligned}
&\int_M b\bigl(T_{c_\lambda(X_1)}\circ\cdots\circ
T_{c_\lambda(X_n)}\psi\bigr)\,d\mu_{X_n}(\psi)\\
&\qquad=
\mathbf E\{b(\phi_0^+)\mid\mathcal F_n^+\}
\longrightarrow b(\phi_0^+)
\quad\text{a.s.},
\end{aligned}
\]
where we used the martingale convergence theorem \cite[Theorem~4.6.8]{DurrettPTE}
and the fact that $\phi_0^+$ is determined
by the states $X_j$, $j\ge1$. Applying the above argument to a countable dense
subset of $C(M)$,
we obtain the required weak convergence.

\noindent (iii) To estimate the probability that the two Oseledets directions are
close to one another,
we first express their conditional distributions in terms of the conditional distributions
of the right and left Pr\"ufer variables.

Using the same angular coordinate, we set
\begin{equation}\label{eq:cont-unit-phase-vector}
 e_\phi:=(\cos\phi,\sin\phi)^{\mathsf T}
\end{equation}
and
\begin{equation}\label{eq:cont-phase-coordinate-matrices}
 J_\beta:=
 \begin{pmatrix}
  1&0\\
  \cos\beta&-\sin\beta
 \end{pmatrix},
 \qquad
 R:=
 \begin{pmatrix}
  0&1\\
  1&0
 \end{pmatrix}.
\end{equation}
For an invertible matrix $B$, we denote by $[B]$ the projective action, or M\"obius
map, induced by $B$.
For the right solution $u^+$, \eqref{eq:cont-incoming-ratios} implies
\[
 [J_\beta e_{\phi_0^+}]
 =[(u_1^+,u_0^+)^{\mathsf T}].
\]
When $X_0=v$, we use \eqref{eq:uld-transfer} at site zero and \eqref{eq:phase-map} to write
\[
 [(u_0^+,u_{-1}^+)^{\mathsf T}]
 =[A_\lambda(v)^{-1}J_\beta e_{\phi_0^+}]  =[J_\beta]\bigl(T_{c_\lambda(v)}\phi_0^+\bigr).
\]
For the left solution $u^-$, the vector $J_\beta e_{\phi_0^-}$ is proportional to
$(u_{-1}^-,u_0^-)^{\mathsf T}$ by \eqref{eq:cont-incoming-ratios}. Multiplying by
$R$, we obtain
\[
 [(u_0^-,u_{-1}^-)^{\mathsf T}]
 =[RJ_\beta](\phi_0^-).
\]
Thus, the conditional distributions $\mu_{\lambda,v}^\pm$ and $\eta_{\lambda,v}^\pm$
are related by
\begin{equation}\label{eq:cont-cut-laws}
 \mu_{\lambda,v}^+
 =([J_\beta]\circ T_{c_\lambda(v)})_*
       \eta_{\lambda,v}^+,
 \qquad
 \mu_{\lambda,v}^-
 =([RJ_\beta])_*\eta_{\lambda,v}^-,
\end{equation}
in particular, for every Borel set $B\subset M$, we have
\[
 \begin{aligned}
 \mu_{\lambda,v}^+(B)
 &=\eta_{\lambda,v}^+
   \bigl(T_{c_\lambda(v)}^{-1}([J_\beta]^{-1}(B))\bigr),\quad
 \mu_{\lambda,v}^-(B)
 =\eta_{\lambda,v}^-\bigl([RJ_\beta]^{-1}(B)\bigr).
 \end{aligned}
\]
Once we fix the state $X_0=v$, the two directions depend on the states to the right
and to the left of zero,
which are independent by the Markov property. Their conditional joint distribution
is therefore
the product $\mu_{\lambda,v}^+\otimes\mu_{\lambda,v}^-$. In the i.i.d.\ case, this
follows directly
from independence of the potential values on the two half-lines.

Combining the conditional independence of the two directions with
\eqref{eq:holder-joint-projective-measure} and the assumption
\eqref{eq:cont-required-projective-bound}, we obtain
\begin{equation}\label{eq:cont-conditional-joint-bound}
 \begin{aligned}
\mu_\lambda^{+,-}(\Delta_r)
 &=
 \int_SdF(v)\int_M
 \mu_{\lambda,v}^-(B_r(\theta))
                   \,d\mu_{\lambda,v}^+(\theta)
 \le
 r^\alpha\int_S K_\lambda(v)\,dF(v).
 \end{aligned}
\end{equation}
Taking into account the assumption \eqref{eq:cont-integrated-holder-constant} on the
integrals of $K_\lambda$
w.r.t. $F$, we obtain \eqref{eq:holder-projective-diagonal}.
\end{proof}

\begin{remark}
Assertion (ii) of Proposition~\ref{prop:cont-conditional-measures} provides the
interpretation of the right half-line phase
as a Furstenberg boundary map for the projective action of the backward transfer matrices.
Indeed, the map
\[
\omega\longmapsto\phi_0^+(\omega)
\]
is determined by the restriction of the potential to the positive half-line and
satisfies the equivariance relation
\[
\phi_0^+(\omega)
=T_{c_\lambda(X_1(\omega))}
\phi_0^+(\sigma\omega),
\]
where $\sigma$ is the left shift of \eqref{eq:prelim-trajectory-shift}.

\end{remark}

It remains to show that both classes of potentials satisfy the condition
\eqref{eq:cont-required-projective-bound}.

\subsection{Proof of
Corollary~\ref{thm:holder-ids-le}:
the Markov and hidden Markov cases}
\label{subsec:cont-Markov}
We verify \eqref{eq:cont-required-projective-bound} on the interval $I$.

Since the reversed Markov operator has the same norm on $L_0^2(F)$ as the original
one, see \eqref{eq:reversed-gap}, we can apply \cite[Theorem~5]{ShamisProjective} to
both stationary recursions in \eqref{eq:cont-incoming-conditional-recursion} and
obtain, for some $0<\alpha<1$,
\begin{equation}\label{eq:cont-incoming-Holder}
 \eta_{\lambda,v}^\pm(B_r(z))
 \le C_\lambda^\pm(v)r^\alpha,
 \qquad
 \sup_{\lambda\in I}
 \int_S\bigl((C_\lambda^+)^2
            +(C_\lambda^-)^2\bigr)\,dF<\infty,
\end{equation}
where the conditional distributions $ \eta_{\lambda,v}^\pm$ are defined in \eqref{eq:cont-incoming-conditional-laws}
and $B_r(z)$ is the ball given in \eqref{eq:projective-balls}. Since the fixed maps $[J_\beta]$ and $[RJ_\beta]$
of \eqref{eq:cont-phase-coordinate-matrices} have smooth inverses and $V$ is bounded,
we can use \eqref{eq:riccati-derivative} to choose $\Gamma<\infty$ such that,
for $F$-a.e.\ $v$ and every $\lambda\in I$, both inverse coordinate maps in
\eqref{eq:cont-cut-laws}
are $\Gamma$-Lipschitz.

For either of the coordinate maps above, call it $\mathcal T$, we have
\[
 \mathcal T^{-1}(B_r(z))
 \subset
 B_{\Gamma r}(\mathcal T^{-1}z),
\]
thus,
\begin{equation}\label{eq:cont-cut-Holder}
\begin{split}
 &\mu_{\lambda,v}^\pm(B_r(z))
 \le K_\lambda^\pm(v)r^\alpha, \\&
 K_\lambda^\pm(v):=\Gamma^\alpha C_\lambda^\pm(v),
 \qquad
 \sup_{\lambda\in I}
 \int_S\bigl((K_\lambda^+)^2
            +(K_\lambda^-)^2\bigr)\,dF<\infty.
\end{split}
\end{equation}
Since $F$ is a probability measure, we get
\[
 \sup_{\lambda\in I}\int_S K_\lambda^-(v)\,dF(v)
 \le
 \sup_{\lambda\in I}
 \left(\int_S(K_\lambda^-(v))^2\,dF(v)\right)^{1/2}
 <\infty,
\]
thus \eqref{eq:cont-required-projective-bound} holds.
Assertion (iii) of Proposition~\ref{prop:cont-conditional-measures} yields
\eqref{eq:holder-projective-diagonal}, and
Theorem~\ref{thm:projective-holder-criterion} completes
the proof of Corollary~\ref{thm:holder-ids-le} in the Markov and hidden Markov cases.

\subsection{Proof of
Corollary~\ref{thm:holder-ids-le}:
the i.i.d.\ case}
\label{subsec:cont-independent}

The right and left Pr\"ufer variables $\phi_0^+$ and $\phi_0^-$ of
\eqref{eq:cont-incoming-ratios} depend only on $\{V_j\}_{j\ge1}$ and
$\{V_j\}_{j\le-1}$, respectively. They are therefore independent of $V_0$, and the
conditional measures in \eqref{eq:cont-incoming-conditional-laws} satisfy
\begin{equation}\label{eq:iid-incoming-phase-laws}
 \eta_{\lambda,v}^\pm=\eta_\lambda^\pm
 \qquad\text{for }F\text{-a.e. }v.
\end{equation}
Thus, \eqref{eq:cont-incoming-conditional-recursion} reduces to
\begin{equation}\label{eq:iid-incoming-stationarity}
 \eta_\lambda^\pm(B)
 =
 \int_{\mathbb R}dF(v)\int_M
 \mathbf1_B(T_{c_\lambda(v)}\phi)
                     \,d\eta_\lambda^\pm(\phi)
\end{equation}
for every Borel set $B\subset M$.

According to assertion (i) of Proposition~\ref{prop:cont-conditional-measures}, both
measures coincide with the stationary phase distribution $\mu$ of
Section~\ref{sec:anderson}. Hence, the H\"older estimate
\eqref{eq:iid-stationary-Holder} yields, for some $C_I<\infty$ and $0<\alpha<1$,
\begin{equation}\label{eq:iid-incoming-Holder}
 \eta_\lambda^\pm(B_r(z))
 \le C_Ir^\alpha,
 \qquad
 \lambda\in I,\quad z\in M,\quad r>0.
\end{equation}
For the left measure in \eqref{eq:cont-cut-laws}, the coordinate map
$[RJ_\beta]$ is fixed and does not depend on $v$. Let $\Gamma_\beta$ be the
Lipschitz constant of its
inverse. Then we have
\begin{equation}\label{eq:iid-left-cut-Holder}
 \begin{aligned}
 \mu_{\lambda,v}^-(B_r(z))
 &=
 \eta_\lambda^-\bigl([RJ_\beta]^{-1}(B_r(z))\bigr)
 \le
 \eta_\lambda^-\bigl(
 B_{(\Gamma_\beta) r}([RJ_\beta]^{-1}z)\bigr)
 \le C_{I}\Gamma_\beta^\alpha r^\alpha.
 \end{aligned}
\end{equation}
Consequently, \eqref{eq:cont-required-projective-bound} holds with
\[
 K_\lambda(v)=C_{I}\Gamma_\beta^\alpha,
 \qquad
 \int_{\mathbb R}K_\lambda(v)\,dF(v)
 =C_{I}\Gamma_\beta^\alpha.
\]
We now apply assertion (iii) of Proposition~\ref{prop:cont-conditional-measures} and
Theorem~\ref{thm:projective-holder-criterion} to complete
the proof of Corollary~\ref{thm:holder-ids-le} in the i.i.d.\ case.

\begin{remark}
Guivarc'h \cite{Guivarch1990} proved H\"older estimates for stationary projective
measures in the i.i.d.\ case.
\end{remark}

\section{Fixed directions and uniform large deviations}
\label{sec:uniform-large-deviations}

In the proof of Theorem~\ref{thm:uld}, we use the Wronskian identity \eqref{eq:uld-log-angle-cocycle}
and the conditional distributions studied in Section~\ref{sec:uniqueness-and-regularity}.
We construct a \emph{corrector} for the difference between the logarithmic growth of the norms of the transfer matrices and the
Lyapunov exponent $L(\lambda)$. We then use this corrector to represent the fluctuations of that logarithmic growth as sums of
martingale differences and apply concentration estimates to these sums.

\subsection{Logarithmic growth and projective directions}
\label{subsec:logarithmic-growth-estimates}
In this subsection we first show that the mean logarithmic growth of the norms of the transfer matrices along the stable Oseledets direction is equal to the negative
Lyapunov exponent $-L(\lambda)$. We then turn to the geometry of the projective action and construct the logarithmic potential of
an arbitrary H\"older-regular probability measure. The relation between these two constructions will allow us to define the
\emph{corrector} later in Section~\ref{subsec:uld-projective-corrector}.

Let us fix an  interval $I\subset\mathbb R$ and use the transfer matrices and products in
\eqref{eq:uld-transfer}--\eqref{eq:main-transfer-product}. For any $A\in\mathrm{SL}(2,\mathbb R)$ we have $\|A^{-1}\|=\|A\|$, where
we use Euclidean vector and matrix norms, thus \eqref{eq:prelim-general-step-bound} applies to $A_{\lambda,j}^{-1}$.

For every unit vector $e$, we have
\[
 1=\|e\|\le\|A_{\lambda,j}^{-1}\|\,\|A_{\lambda,j}e\|,
\]
thus
\begin{equation}\label{eq:uld-log-step-bound}
 |\log\|A_{\lambda,j}e\||\le W_I(V_j),
 \qquad\lambda\in I,
\end{equation}
with $W_I$ of \eqref{eq:uld-integrable-envelope}.

For a prescribed unit vector $e$, we define
\begin{equation}\label{eq:uld-incoming-unit-vectors}
 e_j:=\frac{M_j(\lambda)e}{\|M_j(\lambda)e\|},
 \qquad \phi_j:=[e_j]\in M,\qquad j\ge0,
\end{equation}
where $M_j(\lambda)=\Phi^\lambda_{0,j}$ is the $j$-step
transfer matrix of \eqref{eq:main-transfer-product},
$[e_j]$ is the line spanned by $e_j$, and $M$ is the
projective line of \eqref{eq:projective-metric}.
Since every transfer matrix is invertible, $e_j$ is
well-defined and nonzero.

As follows from \eqref{eq:uld-incoming-unit-vectors}, we have
\[
 M_{j+1}(\lambda)e
 =\|M_j(\lambda)e\|\,A_{\lambda,j}e_j.
\]
Taking logarithms and summing, we obtain
\begin{equation}\label{eq:uld-exact-growth-sum}
 \begin{aligned}
 \log\|M_{j+1}(\lambda)e\|-\log\|M_j(\lambda)e\|
 &=\log\|A_{\lambda,j}e_j\|,\\
 \log\|M_n(\lambda)e\|
 &=\sum_{j=0}^{n-1}\log\|A_{\lambda,j}e_j\|.
 \end{aligned}
\end{equation}
Consequently, as follows from \eqref{eq:uld-log-step-bound}, we have
\begin{equation}\label{eq:uld-integrable-product-bound}
 |\log\|M_n(\lambda)e\||
 \le\sum_{j=0}^{n-1}W_I(V_j).
\end{equation}

By Theorem~\ref{th:scalar-positive}, the Lyapunov exponent is positive.
The bounds \eqref{eq:prelim-general-step-bound} and \eqref{eq:prelim-log-envelope-moment}, combined with the equality
$\|A_{\lambda,j}^{-1}\|=\|A_{\lambda,j}\|$, imply the logarithmic integrability required by Oseledets' theorem
\cite{Oseledets}, thus there exists a stable direction $s^+_{\lambda,j}$ at each site $j$. As in \eqref{eq:holder-halfline-directions} and
\eqref{eq:cont-normalised-solution-vectors}, we use the solution $u^+$ decaying at $+\infty$ and its measurable
unit representative
\begin{equation}\label{eq:uld-unit-vectors}
 s^+_{\lambda,j}
 =[(u_j^+,u_{j-1}^+)^{\mathsf T}],
 \qquad
 e^+_{\lambda,j}
 =\frac{(u_j^+,u_{j-1}^+)^{\mathsf T}}
        {\|(u_j^+,u_{j-1}^+)^{\mathsf T}\|}.
\end{equation}
A nontrivial solution cannot have two consecutive zero coordinates, hence $e^+_{\lambda,j}$ is well-defined and nonzero and
its sign does not affect the expressions that follow. The transfer relation \eqref{eq:prelim-solution-transfer} yields
\begin{equation}\label{eq:uld-stable-covariance}
 s^+_{\lambda,j+1}=[A_{\lambda,j}e^+_{\lambda,j}].
\end{equation}
We define
\begin{equation}\label{eq:uld-stable-increment}
 r_{\lambda,j}:=\log\|A_{\lambda,j}e^+_{\lambda,j}\|,
\end{equation}
then, successive normalisation, as in \eqref{eq:uld-exact-growth-sum},
yields
\begin{equation}\label{eq:uld-stable-sum}
 \log\|M_n(\lambda)e^+_{\lambda,0}\|
 =\sum_{j=0}^{n-1}r_{\lambda,j}.
\end{equation}

Shifting the potential by $j$ sites shifts the stable direction
by the same number of sites, in particular,
\begin{equation}\label{eq:uld-stable-stationarity}
 s^+_{\lambda,j}(\omega)=s^+_{\lambda,0}(\sigma^j\omega),
 \qquad
 r_{\lambda,j}(\omega)=r_{\lambda,0}(\sigma^j\omega),
\end{equation}
where $\sigma$ is the left shift of
\eqref{eq:prelim-trajectory-shift}.
For i.i.d. potentials we use
the same trajectory realisation with $X_j=V_j$, hence
the increments $r_{\lambda,j}$ are stationary.
By using \eqref{eq:uld-log-step-bound}, we get
\begin{equation}\label{eq:uld-stable-increment-bound}
 |r_{\lambda,j}|\le W_I(V_j).
\end{equation}
On the stable line, Oseledets' theorem implies
\begin{equation}\label{eq:uld-stable-asymptotic}
 \frac1n\log\|M_n(\lambda)e^+_{\lambda,0}\|
 \longrightarrow-L(\lambda)
 \qquad\mathbf P\text{-a.s.}.
\end{equation}
Combining \eqref{eq:uld-stable-sum},
\eqref{eq:uld-stable-increment-bound}, and the elementary inequality
\[
 \left(n^{-1}\sum_{j=0}^{n-1}a_j\right)^2
 \le n^{-1}\sum_{j=0}^{n-1}a_j^2,
\]
we obtain, by using \eqref{eq:prelim-log-envelope-moment},
\begin{equation}\label{eq:uld-stable-uniform-integrability}
 \begin{aligned}
 \mathbf E_{\mathbf P}
 \left| n^{-1}\log\|M_n(\lambda)e^+_{\lambda,0}\|\right|^2
 &\le n^{-1}\sum_{j=0}^{n-1}
       \mathbf E_{\mathbf P}W_I(V_j)^2%
 =\mathbf E_{\mathbf P}W_I(V_0)^2<\infty.
 \end{aligned}
\end{equation}
It follows now from \eqref{eq:uld-stable-uniform-integrability} that the sequence in \eqref{eq:uld-stable-asymptotic}
is bounded in $L^2(\mathbf P)$ and hence uniformly integrable. Thus, we can pass to expectation and, using stationarity
in \eqref{eq:uld-stable-sum}, obtain
\begin{equation}\label{eq:uld-stable-mean}
 \mathbf E_{\mathbf P}r_{\lambda,0}=-L(\lambda),
 \qquad
 \mathbf E_{\mathbf P}\log\|M_n(\lambda)e^+_{\lambda,0}\|
 =-nL(\lambda).
\end{equation}

For $A\in\mathrm{SL}(2,\mathbb R)$, we denote its action on $M$
and the corresponding logarithmic growth by
\begin{equation}\label{eq:uld-projective-action-growth}
 \mathcal T_A([e]):=[Ae],
 \qquad \sigma_A(\phi):=\log\|Ae_\phi\|,
\end{equation}
where $e\ne0$ and
$e_\phi=(\cos\phi,\sin\phi)^{\mathsf T}$, as in
\eqref{eq:cont-unit-phase-vector}.
The first definition does not depend on the nonzero
representative $e$ of the line, and the second does not
depend on the sign of $e_\phi$.

Using the projective identities \eqref{eq:cont-angle-determinant} and the fact that $\det A=1$, we get
\begin{equation}\label{eq:uld-projective-sine-identity}
 \begin{aligned}
 \sin d(\mathcal T_A\phi,\mathcal T_A\psi)
 &=\frac{|\det(Ae_\phi,Ae_\psi)|}
         {\|Ae_\phi\|\,\|Ae_\psi\|}%
 =\frac{\sin d(\phi,\psi)}
         {\|Ae_\phi\|\,\|Ae_\psi\|}.
 \end{aligned}
\end{equation}
Let us define the \emph{logarithmic angle} between two projective directions by
\begin{equation}\label{eq:uld-log-angle-kernel}
 \ell(\phi,\psi):=
 \begin{cases}
 -\log\sin d(\phi,\psi),&\phi\ne\psi,\\
 +\infty,&\phi=\psi.
 \end{cases}
\end{equation}
It appears that the logarithmic growth increments that determine the Lyapunov exponent also describe the change in the
logarithmic angle between two directions. Indeed, taking logarithms in \eqref{eq:uld-projective-sine-identity}, we obtain
\begin{equation}\label{eq:uld-log-angle-cocycle}
 \ell(\mathcal T_A\phi,\mathcal T_A\psi)-\ell(\phi,\psi)
 =\sigma_A(\phi)+\sigma_A(\psi),
 \qquad\phi\ne\psi,
\end{equation}
with $\sigma_A$ of \eqref{eq:uld-projective-action-growth}.

Suppose that a probability measure $\nu$ on the projective line $M$ of \eqref{eq:projective-metric} satisfies the H\"older estimate
\begin{equation}\label{eq:uld-generic-Holder-assumption}
 \nu(B_r(z))\le Kr^\alpha,
 \qquad z\in M,\quad r>0,\quad K\ge1,\quad\alpha>0,
\end{equation}
where $B_r(z)$ is the ball of \eqref{eq:projective-balls}.

We first use the H\"older estimate to control the logarithmic singularity of the logarithmic angle $\ell$.
By using the elementary fact \eqref{eq:sine-distance}, we  have for every $t > 0$
\begin{equation}\label{eq:uld-log-angle-tail}
 \nu\{\psi:\ell(\phi,\psi)>t\}
 \le\nu(B_{(\pi/2)e^{-t}}(\phi))
 \le\min\{1,(\pi/2)^\alpha Ke^{-\alpha t}\}.
\end{equation}
We define the logarithmic potential of $\nu$ as the $\nu$-average of the logarithmic angle \eqref{eq:uld-log-angle-kernel}
w.r.t.\ the second phase variable, while the first one is fixed
\begin{equation}\label{eq:uld-generic-log-potential}
 J_\nu(\phi):=\int_M\ell(\phi,\psi)\,d\nu(\psi).
\end{equation}

\begin{lemma}\label{lem:uld-logarithmic-potential}
Let $\nu$ be a probability measure satisfying the H\"older estimate \eqref{eq:uld-generic-Holder-assumption}.
Then its logarithmic potential $J_\nu$ is bounded and continuous on $M$, and we have
\begin{equation}\label{eq:uld-log-angle-bound}
 0\le J_\nu(\phi)
 \le\frac{1+\alpha\log(\pi/2)+\log K}{\alpha},
 \quad\phi\in M.
\end{equation}
Moreover, for every $A\in\mathrm{SL}(2,\mathbb R)$
and every $\phi\in M$, we have
\begin{equation}\label{eq:uld-pushforward-log-potential}
 J_{(\mathcal T_A)_*\nu}(\mathcal T_A\phi)-J_\nu(\phi)
 =\sigma_A(\phi)+\int_M\sigma_A(\psi)\,d\nu(\psi),
\end{equation}
with $\sigma_A$ of \eqref{eq:uld-projective-action-growth}.
\end{lemma}
\begin{proof}
Tonelli's theorem and \eqref{eq:uld-log-angle-tail} imply
\[
 J_\nu(\phi)
 \le\int_0^\infty\min\{1,Ae^{-\alpha t}\}\,dt,
 \quad A:=(\pi/2)^\alpha K,
\]
and, since $A\ge1$, we have
\[
 \begin{aligned}
 \int_0^\infty\min\{1,Ae^{-\alpha t}\}\,dt
 &=\int_0^{(\log A)/\alpha}1\,dt
   +A\int_{(\log A)/\alpha}^\infty e^{-\alpha t}\,dt%
 =\frac{\log A}{\alpha}+\frac1\alpha.
 \end{aligned}
\]
Consequently, for every measure $\nu$ satisfying the H\"older estimate \eqref{eq:uld-generic-Holder-assumption}, its logarithmic potential is uniformly bounded by
\begin{equation*}%
 0\le J_\nu(\phi)
 \le\frac{1+\alpha\log(\pi/2)+\log K}{\alpha},
 \qquad\phi\in M.
\end{equation*}

We next show that the logarithmic potential is continuous, although the logarithmic angle is unbounded on the diagonal.
For $T\ge0$, we truncate the logarithmic angle  \eqref{eq:uld-log-angle-kernel} at height $T$
by setting
\begin{equation}\label{eq:uld-log-kernel-truncation}
 \ell_T(\phi,\psi):=\min\{T,\ell(\phi,\psi)\},
 \qquad\ell_T(\phi,\phi)=T.
\end{equation}
Then, by using \eqref{eq:uld-log-angle-tail} and \eqref{eq:uld-log-kernel-truncation}, we obtain
\begin{equation}\label{eq:uld-log-truncation-tail}
 \begin{aligned}
 0\le J_\nu(\phi)-\int_M\ell_T(\phi,\psi)\,d\nu(\psi)
 &=\int_M(\ell(\phi,\psi)-T)_+\,d\nu(\psi)\\
 &=\int_T^\infty\nu\{\ell(\phi,\psi)>t\}\,dt\\
 &\le\frac{(\pi/2)^\alpha K}{\alpha}e^{-\alpha T}.
 \end{aligned}
\end{equation}
For every finite $T$, the truncated logarithmic angle $\ell_T$ is bounded and continuous on
$M^2$, hence its integral is continuous in $\phi$.
Then the estimate \eqref{eq:uld-log-truncation-tail} implies uniform convergence in $\phi$, hence $J_\nu$ is continuous on $M$.

We now determine how the logarithmic potential changes when the measure and the phase are transformed by the same matrix.
It follows from the H\"older estimate \eqref{eq:uld-generic-Holder-assumption} that the measure $\nu$ has no atoms.
Integrating \eqref{eq:uld-log-angle-cocycle} and using the definition \eqref{eq:uld-generic-log-potential} of the logarithmic potential, we obtain
\begin{equation}\label{eq:uld-integrated-angle-identity}
 \int_M\ell(\mathcal T_A\phi,\mathcal T_A\psi)\,d\nu(\psi)
 =J_\nu(\phi)+\sigma_A(\phi)
  +\int_M\sigma_A(\psi)\,d\nu(\psi).
\end{equation}
Every term of \eqref{eq:uld-integrated-angle-identity} is finite
since $\sigma_A$ is a bounded continuous function on $M$ and
\eqref{eq:uld-log-angle-bound} yields the boundedness of $J_\nu$.
In terms of the push-forward measure, we can write (cf. \eqref{eq:uld-log-angle-cocycle})
\begin{equation*}%
 J_{(\mathcal T_A)_*\nu}(\mathcal T_A\phi)-J_\nu(\phi)
 =\sigma_A(\phi)+\int_M\sigma_A(\psi)\,d\nu(\psi).
\end{equation*}
\end{proof}

\subsection{Exponential estimates for martingale differences}
\label{subsec:uld-martingale-concentration}

We first prove an exponential estimate for sums of martingale
differences under the assumption \eqref{eq:uld-conditional-exponential-assumption}.

\begin{lemma}\label{lem:martingale-exponential-tail}
Let $(\Omega,\mathcal F,\mathbf P)$ be a probability space, $\{\mathcal F_j\}_{j\ge0}$ an increasing sequence of
sub-sigma-algebras of $\mathcal F$, and $\{D_{j+1}\}_{j\ge0}$ a sequence of real-valued random
variables such that $D_{j+1}$ is $\mathcal F_{j+1}$-measurable for every $j\ge 0$.
Suppose that, for every $j\ge0$, we have
\begin{equation}\label{eq:uld-conditional-exponential-assumption}
 \mathbf E_{\mathbf P}(D_{j+1}\mid\mathcal F_j)=0,
 \quad
 \mathbf E_{\mathbf P}(e^{t_0|D_{j+1}|}\mid\mathcal F_j)
 \le K_{\mathrm m}
\end{equation}
a.s., for some constants $t_0>0$, $K_{\mathrm m}<\infty$.
Then, for every $a>0$, there exists $c_a>0$, depending only
on $a,t_0,K_{\mathrm m}$, such that
\begin{equation}\label{eq:uld-martingale-tail}
 \mathbf P\left\{
 \left|\sum_{j=0}^{n-1}D_{j+1}\right|>an
 \right\}\le2e^{-c_an},\qquad n\ge1.
\end{equation}
\end{lemma}

\begin{proof}
Applying the elementary inequality
\begin{equation}\label{eq:uld-exponential-remainder}
 |e^x-1-x|\le\frac{x^2}{2}e^{|x|},
 \qquad x\in\mathbb R,
\end{equation}
with $x=tD_{j+1}$ and using the first condition in
\eqref{eq:uld-conditional-exponential-assumption}, we obtain
\begin{equation}\label{eq:uld-martingale-expansion}
 \begin{aligned}
 \mathbf E_{\mathbf P}(e^{tD_{j+1}}\mid\mathcal F_j)
 &\le1+t\mathbf E_{\mathbf P}(D_{j+1}\mid\mathcal F_j)%
 +\frac{t^2}{2}\mathbf E_{\mathbf P}
 (D_{j+1}^2e^{|t||D_{j+1}|}\mid\mathcal F_j)\\
 &=1+\frac{t^2}{2}\mathbf E_{\mathbf P}
 (D_{j+1}^2e^{|t||D_{j+1}|}\mid\mathcal F_j).
 \end{aligned}
\end{equation}
For $|t|\le t_0/2$ and $x\ge0$, we have
\begin{equation}\label{eq:uld-polynomial-exponential-bound}
 x^2e^{|t|x}
 =\bigl(x^2e^{-(t_0-|t|)x}\bigr)e^{t_0x}
 \le\bigl(x^2e^{-t_0x/2}\bigr)e^{t_0x}
 \le\frac{16}{\mathrm e^2t_0^2}e^{t_0x},
\end{equation}
where $\mathrm e=\exp(1)$, and the last inequality follows
by maximising $x^2e^{-t_0x/2}$ at $x=4/t_0$.
Using \eqref{eq:uld-polynomial-exponential-bound} with
$x=|D_{j+1}|$ and the second condition in
\eqref{eq:uld-conditional-exponential-assumption}, we obtain
\[
 \mathbf E_{\mathbf P}
 (D_{j+1}^2e^{|t||D_{j+1}|}\mid\mathcal F_j)
 \le\frac{16K_{\mathrm m}}{\mathrm e^2t_0^2},
\]
thus \eqref{eq:uld-martingale-expansion} yields
\begin{equation}\label{eq:uld-conditional-martingale-mgf}
 \begin{gathered}
 \mathbf E_{\mathbf P}(e^{tD_{j+1}}\mid\mathcal F_j)
 \le1+C_{\mathrm m}t^2\le e^{C_{\mathrm m}t^2},
 \qquad |t|\le t_0/2, \quad %
 C_{\mathrm m}:=\frac{8K_{\mathrm m}}{\mathrm e^2t_0^2}.
 \end{gathered}
\end{equation}
Let us denote
\[
 S_0:=0,\qquad S_n:=\sum_{j=0}^{n-1}D_{j+1}.
\]
Since $S_{n-1}$ is $\mathcal F_{n-1}$-measurable, the tower
property and \eqref{eq:uld-conditional-martingale-mgf} imply
\begin{equation}\label{eq:uld-martingale-mgf}
 \begin{aligned}
 \mathbf E_{\mathbf P}e^{tS_n}
 &=\mathbf E_{\mathbf P}\left[
 e^{tS_{n-1}}\mathbf E_{\mathbf P}
 (e^{tD_n}\mid\mathcal F_{n-1})\right]\\
 &\le e^{C_{\mathrm m}t^2}\mathbf E_{\mathbf P}e^{tS_{n-1}}
 \le\cdots\le e^{nC_{\mathrm m}t^2},
 \qquad |t|\le t_0/2.
 \end{aligned}
\end{equation}
For $a>0$, choose
\begin{equation}\label{eq:uld-martingale-parameter}
 t_a:=\min\left\{\frac{t_0}{2},\frac{a}{2C_{\mathrm m}}\right\}.
\end{equation}
The exponential Markov inequality and
\eqref{eq:uld-martingale-mgf} imply
\begin{equation}\label{eq:uld-martingale-one-sided}
 \begin{aligned}
 \mathbf P\{S_n>an\}
 &\le e^{-t_aan}\mathbf E_{\mathbf P}e^{t_aS_n}%
 \le e^{-n(at_a-C_{\mathrm m}t_a^2)}
 \le e^{-at_an/2},
 \end{aligned}
\end{equation}
where the last inequality follows from
\eqref{eq:uld-martingale-parameter}.
Applying \eqref{eq:uld-martingale-mgf} with $-t_a$ yields the
same bound for $\mathbf P\{S_n<-an\}$.
Adding the two estimates proves \eqref{eq:uld-martingale-tail},
with $c_a=at_a/2$.
\end{proof}

In particular, if
\begin{equation}\label{eq:uld-bounded-martingale-assumption}
 \mathbf E_{\mathbf P}(D_{j+1}\mid\mathcal F_j)=0,
 \qquad |D_{j+1}|\le B
\end{equation}
for a constant $B>0$, then
\eqref{eq:uld-conditional-exponential-assumption} holds with
\[
 t_0=B^{-1},\qquad K_{\mathrm m}=\mathrm e=\exp(1).
\]
For $B=0$, all the differences vanish.

\subsection{Bounded Markov and hidden Markov potentials}
\label{subsec:uld-markov-proof}

In this subsection we assume that $V_j(\omega)=V(X_j(\omega))$
and that the conditions \eqref{eq:uld-gap}--\eqref{eq:uld-observation} hold.

Now we will use the conditional distributions of the stable Oseledets direction to relate the logarithmic growth of
the norms of the transfer matrices to the transition operator of the joint process. The main point is that
these conditional distributions satisfy a recursion which follows from the Markov property. Combining this
recursion with the logarithmic angle identity \eqref{eq:uld-pushforward-log-potential}, we will
obtain an exact relation between the logarithmic potential, the logarithmic growth of the one-step transfer matrix, and its conditional
mean. This relation will be used in Section~\ref{subsec:uld-projective-corrector} to construct the corrector.

We now follow the state of the chain along with the direction of the solution.
For $A_\lambda(v)$ of \eqref{eq:markov-one-step-matrix}, we abbreviate the notation
\eqref{eq:uld-projective-action-growth} to
\begin{equation}\label{eq:uld-markov-projective-action}
 \mathcal T_{\lambda,v}:=\mathcal T_{A_\lambda(v)},
 \qquad
 \sigma_\lambda(v,\phi):=\sigma_{A_\lambda(v)}(\phi).
\end{equation}
Using \eqref{eq:uld-log-step-bound} and \eqref{eq:uniform-step-norms}, we have
\begin{equation}\label{eq:uld-markov-growth-bound}
 |\sigma_\lambda(v,\phi)|\le B_I,
\end{equation}
with $B_I$ of \eqref{eq:one-step-bound}. For the directions $\phi_j$ in
\eqref{eq:uld-incoming-unit-vectors}, we set
\begin{equation}\label{eq:uld-one-step-filtration}
 \mathcal F_j:=\sigma(X_k:k\le j),
 \qquad Z_j:=(X_j,\phi_j),
\end{equation}
where $ \mathcal F_j$ is the sigma-algebra generated by $\{X_k\}_{k\le j}$, and write
\begin{equation}\label{eq:uld-incoming-angle-recursion}
 \phi_{j+1}=\mathcal T_{\lambda,X_j}\phi_j,
\end{equation}
using the projective map
\eqref{eq:uld-markov-projective-action}.
Since $\phi_j$ is constructed from the prescribed initial direction and the states $X_0,\ldots,X_{j-1}$,
we conclude that the pair $Z_j$ is measurable w.r.t.\ $\mathcal F_j$.

For a bounded function $h:S\times M\to\mathbb R$, we define
the transition operator of the joint evolution of the Markov chain and the projective direction by
\begin{equation}\label{eq:uld-joint-transition}
 (Q_\lambda h)(v,\phi)
 :=\int_S h(w,\mathcal T_{\lambda,v}\phi)\,K(v,dw).
\end{equation}
Conditioning on $\mathcal F_j$, we use the Markov property
to obtain
\begin{equation}\label{eq:uld-joint-conditional-expectation}
 \begin{aligned}
 \mathbf E_{\mathbf P}\bigl(h(Z_{j+1})\mid\mathcal F_j\bigr)
 &=\int_S h(w,\mathcal T_{\lambda,X_j}\phi_j)\,K(X_j,dw) =(Q_\lambda h)(Z_j).
 \end{aligned}
\end{equation}

We next condition the stable Oseledets direction $s^+_{\lambda,0}$
on the state $X_0=v$ and define, for a Borel set $B\subset M$, the corresponding projective conditional measure
\begin{equation}\label{eq:uld-conditional-stable-law}
 \mu_{\lambda,v}(B)
 :=\mathbf P\{s^+_{\lambda,0}\in B\mid X_0=v\}.
\end{equation}

It follows from \eqref{eq:cont-cut-laws} that
$\mu_{\lambda,v}=\mu_{\lambda,v}^+$ is the image
of the phase measure $\eta_{\lambda,v}^+=\mu_v$
from \eqref{eq:cont-phase-measure-identification}
under $[J_\beta]\circ T_{c_\lambda(v)}$.
The conditional H\"older estimate \eqref{eq:cont-cut-Holder} then implies that there exist $\alpha_I>0$
and measurable $K_\lambda(v)\ge1$ such that
\begin{equation}\label{eq:uld-conditional-stable-Holder}
 \begin{gathered}
 \mu_{\lambda,v}(B_r(\phi))
 \le K_\lambda(v)r^{\alpha_I}, \qquad %
 \sup_{\lambda\in I}\int_SK_\lambda(v)^2\,dF(v)
 \le C_{K,I}<\infty.
 \end{gathered}
\end{equation}
For each fixed $\lambda$, the first inequality in
\eqref{eq:uld-conditional-stable-Holder}
holds for $F$-a.e.\ $v$ and every $\phi\in M$, $r>0$.

We apply the definition \eqref{eq:uld-generic-log-potential}
to the conditional measure $\mu_{\lambda,v}$ and write the corresponding logarithmic potential
\begin{equation}\label{eq:uld-conditional-log-potential}
 J_\lambda(v,\phi):=J_{\mu_{\lambda,v}}(\phi)
 =\int_M\ell(\phi,\psi)\,d\mu_{\lambda,v}(\psi).
\end{equation}

Now we average the logarithmic growth of the norm of the one-step transfer matrix w.r.t.\ the conditional
distribution \eqref{eq:uld-conditional-stable-law} of the stable Oseledets direction, with the state $v$ of the Markov
chain fixed, and define
\begin{equation}\label{eq:uld-conditional-stable-mean}
 b_\lambda(v)
 :=\int_M\sigma_\lambda(v,\psi)\,d\mu_{\lambda,v}(\psi),
\end{equation}
with $\sigma_\lambda$ of \eqref{eq:uld-markov-projective-action}.

\begin{proposition}\label{prop:uld-conditional-log-potential}
Let the potential be given by $V_j=V(X_j)$, where $\{X_j\}_{j\in\mathbb Z}$
is a stationary Markov chain with transition kernel $K$
and stationary measure $F$, and assume that the conditions
\eqref{eq:uld-gap}--\eqref{eq:uld-observation} hold. Let $I\subset\mathbb R$
be the fixed interval, and let $Q_\lambda$,
$\mu_{\lambda,v}$, $J_\lambda$ and $b_\lambda$
be defined by \eqref{eq:uld-joint-transition},
\eqref{eq:uld-conditional-stable-law},
\eqref{eq:uld-conditional-log-potential} and
\eqref{eq:uld-conditional-stable-mean}, respectively.

Then, for every fixed $\lambda\in I$, the logarithmic potential
$J_\lambda(v,\cdot)$ is continuous for $F$-a.e.\ $v$,
and there exists a measurable function
$H_\lambda:S\to[0,\infty)$ such that, for $F$-a.e.\ $v$,
\begin{equation}\label{eq:uld-log-potential-envelope}
 0\le J_\lambda(v,\phi)\le H_\lambda(v),
 \qquad\phi\in M,
\end{equation}
and
\begin{equation}\label{eq:uld-log-envelope-L2}
 \sup_{\lambda\in I}\|H_\lambda\|_{L^2(F)}<\infty.
\end{equation}
Moreover, $b_\lambda$ is bounded and we have
\begin{equation}\label{eq:uld-base-stable-mean}
 F(b_\lambda)=-L(\lambda).
\end{equation}
Finally, for every fixed $\lambda\in I$,
for $F$-a.e.\ $v$ and every $\phi\in M$, we have
\begin{equation}\label{eq:uld-projective-poisson-identity}
 (Q_\lambda J_\lambda)(v,\phi)-J_\lambda(v,\phi)
 =\sigma_\lambda(v,\phi)+b_\lambda(v).
\end{equation}
\end{proposition}

\begin{proof}
By using \eqref{eq:uld-log-angle-bound}, we conclude that
\begin{equation*}%
 \begin{gathered}
 0\le J_\lambda(v,\phi)\le H_\lambda(v), \qquad %
 H_\lambda(v):=
 \frac{1+\alpha_I\log(\pi/2)+\log K_\lambda(v)}{\alpha_I}.
 \end{gathered}
\end{equation*}
Since $\log K_\lambda\le K_\lambda$,
\eqref{eq:uld-conditional-stable-Holder} implies
\begin{equation*}%
 \sup_{\lambda\in I}\|H_\lambda\|_{L^2(F)}
 \le\frac{1+\alpha_I\log(\pi/2)+C_{K,I}^{1/2}}
          {\alpha_I}<\infty.
\end{equation*}
By using \eqref{eq:uld-log-truncation-tail}, we deduce that
for every state $v$ satisfying the conditional H\"older estimate \eqref{eq:uld-conditional-stable-Holder},
the logarithmic potential $J_\lambda(v,\cdot)$ is continuous.
Then, for each $\phi$, its measurability in the state $v$ follows by integrating the truncated logarithmic angle
$\ell_T(\phi,\psi)$ w.r.t.\ the measurable probability kernel $\mu_{\lambda,v}$ and then taking the increasing limit as
$T\to\infty$. These properties yield a jointly measurable version of $J_\lambda$.

Combining the definitions  \eqref{eq:uld-stable-covariance} and
\eqref{eq:uld-markov-projective-action}, we obtain
\begin{equation}\label{eq:uld-stable-backward-recursion}
 s^+_{\lambda,1}
 =\mathcal T_{\lambda,X_0}s^+_{\lambda,0},
 \qquad
 s^+_{\lambda,0}
 =\mathcal T_{\lambda,X_0}^{-1}s^+_{\lambda,1},
\end{equation}
where $\mathcal T_{\lambda,v}^{-1}$ denotes the inverse projective map on $M$.

The direction $s^+_{\lambda,1}$ is determined by the potential
at sites $1,2,\ldots$.
Given $X_1=w$, its conditional law does not depend on $X_0$,
by the Markov property, and equals $\mu_{\lambda,w}$,
by stationarity.
Thus, we have for every bounded function $q:M\to\mathbb R$,
\begin{equation}\label{eq:uld-stable-law-test-functions}
 \begin{aligned}
 \int_Mq(\psi)\,d\mu_{\lambda,v}(\psi)
 &=\mathbf E_{\mathbf P}(q(s^+_{\lambda,0})\mid X_0=v)\\
 &=\int_S\mathbf E_{\mathbf P}
 \bigl(q(\mathcal T_{\lambda,v}^{-1}s^+_{\lambda,1})
       \mid X_0=v,X_1=w\bigr)\,K(v,dw)\\
 &=\int_S\int_Mq(\mathcal T_{\lambda,v}^{-1}\psi')
       \,d\mu_{\lambda,w}(\psi')\,K(v,dw).
 \end{aligned}
\end{equation}
Equivalently, we have
\begin{equation}\label{eq:uld-conditional-stable-recursion}
 (\mathcal T_{\lambda,v})_*\mu_{\lambda,v}
 =\int_S\mu_{\lambda,w}\,K(v,dw),
\end{equation}
where, for any Borel set $B\subset M$,
\[
 \mu_{\lambda,v}(\mathcal T_{\lambda,v}^{-1}(B))
 =\int_S\mu_{\lambda,w}(B)\,K(v,dw).
\]

As follows from \eqref{eq:uld-markov-growth-bound}, $|b_\lambda(v)|\le B_I$.
Moreover, \eqref{eq:uld-stable-increment} and
\eqref{eq:uld-conditional-stable-law} imply
\[
 b_\lambda(v)=\mathbf E_{\mathbf P}(r_{\lambda,0}\mid X_0=v).
\]
The tower property and \eqref{eq:uld-stable-mean} therefore imply
\begin{equation*}%
 \begin{aligned}
 F(b_\lambda)
 &=\int_S\mathbf E_{\mathbf P}(r_{\lambda,0}\mid X_0=v)\,dF(v)%
 =\mathbf E_{\mathbf P}r_{\lambda,0}=-L(\lambda).
 \end{aligned}
\end{equation*}

Finally, by combining the definitions \eqref{eq:uld-joint-transition},
\eqref{eq:uld-conditional-log-potential}, Tonelli's theorem,
and \eqref{eq:uld-conditional-stable-recursion}, we obtain the important connection between
the joint transition operator, logarithmic potential, and the logarithmic angle
\begin{equation}\label{eq:uld-integrated-joint-transition}
 \begin{aligned}
 (Q_\lambda J_\lambda)(v,\phi)
 &=\int_SJ_\lambda(w,\mathcal T_{\lambda,v}\phi)\,K(v,dw)\\
 &=\int_S\int_M\ell(\mathcal T_{\lambda,v}\phi,\psi')
       \,d\mu_{\lambda,w}(\psi')\,K(v,dw)\\
 &=\int_M\ell(\mathcal T_{\lambda,v}\phi,
                   \mathcal T_{\lambda,v}\psi)
       \,d\mu_{\lambda,v}(\psi),
 \end{aligned}
\end{equation}
where \eqref{eq:uld-joint-transition} extends to the nonnegative
measurable function $J_\lambda$ by the monotone convergence theorem.
The measure $\mu_{\lambda,v}$ has no atoms by
\eqref{eq:uld-conditional-stable-Holder}, thus
we may apply \eqref{eq:uld-integrated-angle-identity}
with $A=A_\lambda(v)$ of \eqref{eq:markov-one-step-matrix}
and $\nu=\mu_{\lambda,v}$, obtaining
\begin{equation}\label{eq:uld-integrated-projective-growth}
 \begin{aligned}
 (Q_\lambda J_\lambda)(v,\phi)
 &=\int_M\bigl(\ell(\phi,\psi)+\sigma_\lambda(v,\phi)
                   +\sigma_\lambda(v,\psi)\bigr)
       \,d\mu_{\lambda,v}(\psi)\\
 &=J_\lambda(v,\phi)+\sigma_\lambda(v,\phi)+b_\lambda(v).
 \end{aligned}
\end{equation}
Combining  \eqref{eq:uld-markov-growth-bound}
and \eqref{eq:uld-log-potential-envelope}, we conclude that all terms are finite,
consequently,
\begin{equation*}%
 (Q_\lambda J_\lambda)(v,\phi)-J_\lambda(v,\phi)
 =\sigma_\lambda(v,\phi)+b_\lambda(v).
\end{equation*}
For each fixed $\lambda$, the measure identity
\eqref{eq:uld-conditional-stable-recursion}
and the bound in \eqref{eq:uld-conditional-stable-Holder}
hold for $F$-a.e.\ $v$, and for these states
\eqref{eq:uld-projective-poisson-identity}
holds for every $\phi\in M$.
\end{proof}

\subsection{The projective corrector}\label{subsec:uld-projective-corrector}

Fix an interval $I\subset\mathbb R$.
In the main formula \eqref{eq:uld-projective-poisson-identity}, the term
$b_\lambda(v)$ still depends on the state $v$, whereas, as follows from
\eqref{eq:uld-base-stable-mean}, its stationary mean is the negative Lyapunov exponent $-L(\lambda)$.
Since $F(b_\lambda+L(\lambda))=0$, we seek a function $u_\lambda\in L^2(F)$ satisfying
\begin{equation}\label{eq:uld-base-poisson-equation}
 Pu_\lambda-u_\lambda=b_\lambda+L(\lambda),
\end{equation}
where $P$ is the Markov operator of \eqref{eq:markov-operator}. As follows from \eqref{eq:uld-conditional-stable-mean}
and \eqref{eq:uld-markov-growth-bound},
$|b_\lambda|\le B_I$.
Combining the bounds \eqref{eq:uniform-step-norms} and the definition
\eqref{eq:uld-le} we obtain
$L(\lambda)\le B_I$, hence the gap assumption \eqref{eq:uld-gap} yields
\[
 \|P^k(b_\lambda+L(\lambda))\|_2
 \le \rho^k\|b_\lambda+L(\lambda)\|_2
 \le2B_I\rho^k.
\]
Thus the series
\begin{equation}\label{eq:uld-base-corrector}
 u_\lambda:=
 -\sum_{k=0}^{\infty}P^k(b_\lambda+L(\lambda))
\end{equation}
converges in $L^2(F)$, and
\begin{equation}\label{eq:uld-base-corrector-L2}
 \sup_{\lambda\in I}\|u_\lambda\|_2
 \le\frac{2B_I}{1-\rho}.
\end{equation}

For every $m\ge1$, a telescoping argument yields
\[
 (P-I)\left(
 -\sum_{k=0}^{m-1}P^k(b_\lambda+L(\lambda))
 \right)
 =
 b_\lambda+L(\lambda)-P^m(b_\lambda+L(\lambda)).
\]
The above partial sums converge to $u_\lambda$ of \eqref{eq:uld-base-corrector} in $L^2(F)$, and
\[
 \|P^m(b_\lambda+L(\lambda))\|_2
 \le2B_I\rho^m\longrightarrow0, \quad m\to\infty.
\]
Since $P-I$ is bounded on $L^2(F)$, we can let $m\to\infty$,
which proves \eqref{eq:uld-base-poisson-equation}.

We finally define  \emph{the projective corrector} by %
\begin{equation}\label{eq:uld-projective-corrector}
 C_\lambda(v,\phi):=J_\lambda(v,\phi)-u_\lambda(v),
\end{equation}
where $J_\lambda$ is the logarithmic potential given by \eqref{eq:uld-conditional-log-potential}.
Then, for the transition operator $Q_\lambda$
of \eqref{eq:uld-joint-transition}, we have
\begin{equation}\label{eq:uld-Q-on-base}
 (Q_\lambda u_\lambda)(v,\phi)
 =
 \int_Su_\lambda(w)\,K(v,dw)
 =
 (Pu_\lambda)(v).
\end{equation}
Combining now \eqref{eq:uld-projective-poisson-identity},
\eqref{eq:uld-base-poisson-equation},
\eqref{eq:uld-projective-corrector}
and \eqref{eq:uld-Q-on-base}, we obtain
\begin{equation}\label{eq:uld-corrector-equation}
 \begin{aligned}
 Q_\lambda C_\lambda-C_\lambda
 &=(Q_\lambda J_\lambda-J_\lambda)
   -(Pu_\lambda-u_\lambda)\\
 &=\sigma_\lambda+b_\lambda
   -(b_\lambda+L(\lambda))
 =\sigma_\lambda-L(\lambda),
 \end{aligned}
\end{equation}
where
\[
 \sigma_\lambda(v,\phi)=\log\|A_\lambda(v)e_\phi\|
\]
is the logarithmic growth under the one-step transfer matrix,
as in \eqref{eq:uld-markov-projective-action}.

By \eqref{eq:uld-log-potential-envelope}, the logarithmic potential is bounded
\[
 0\le J_\lambda(v,\phi)\le H_\lambda(v),
\]
hence we have
\[
 |C_\lambda(v,\phi)|^2
 =
 |J_\lambda(v,\phi)-u_\lambda(v)|^2
 \le2H_\lambda(v)^2+2|u_\lambda(v)|^2.
\]
Using \eqref{eq:uld-base-corrector-L2}
and \eqref{eq:uld-log-envelope-L2}, we conclude that
\begin{equation}\label{eq:uld-projective-corrector-L2}
 A_I:=
 \sup_{\lambda\in I}
 \int_S\sup_{\phi\in M}|C_\lambda(v,\phi)|^2\,dF(v)
 \le
 2\sup_{\lambda\in I}F(H_\lambda^2)
 +\frac{8B_I^2}{(1-\rho)^2}
 <\infty.
\end{equation}
The supremum is measurable because $C_\lambda(v,\cdot)$
is continuous for $F$-a.e. $v$.

For bounded i.i.d. potentials,
$Ph=F(h)$ and $\rho=0$.
Therefore, \eqref{eq:uld-base-corrector}
and \eqref{eq:uld-projective-corrector} reduce to
\begin{equation}\label{eq:uld-bounded-iid-corrector}
 u_\lambda(v)=-b_\lambda(v)-L(\lambda),
 \qquad
 C_\lambda(v,\phi)
 =J_\lambda(v,\phi)+b_\lambda(v)+L(\lambda).
\end{equation}
The argument for bounded Markov and hidden Markov potentials
therefore also applies to bounded i.i.d. potentials.

\subsection{Truncation and concentration}

The identity \eqref{eq:uld-corrector-equation} is exact,
but the corrector $C_\lambda$ of \eqref{eq:uld-projective-corrector} need not be bounded.
We truncate this function and show that the resulting error
in \eqref{eq:uld-corrector-equation} is bounded
and has arbitrarily small mean.

For $T>0$, we define the truncated corrector
\begin{equation}\label{eq:uld-truncated-corrector}
 C_{\lambda,T}(v,\phi):=
 \begin{cases}
 -T,&C_\lambda(v,\phi)<-T,\\
 C_\lambda(v,\phi),&|C_\lambda(v,\phi)|\le T,\\
 T,&C_\lambda(v,\phi)>T,
 \end{cases}
\end{equation}
then we have
\begin{equation}\label{eq:uld-corrector-truncation-error}
 |C_{\lambda,T}(v,\phi)|\le T,
 \qquad
 |C_\lambda(v,\phi)-C_{\lambda,T}(v,\phi)|
 =(|C_\lambda(v,\phi)|-T)_+.
\end{equation}

We measure the error in the truncated identity by
\begin{equation}\label{eq:uld-truncation-error-function}
 h_{\lambda,T}(v):=
 \sup_{\phi\in M}
 \left|
 \sigma_\lambda(v,\phi)-L(\lambda)
 -(Q_\lambda C_{\lambda,T})(v,\phi)
 +C_{\lambda,T}(v,\phi)
 \right|,
\end{equation}
and, since $|\sigma_\lambda|\le B_I$, $L(\lambda)\le B_I$, and $|C_{\lambda,T}|\le T$, we get
\begin{equation}\label{eq:uld-truncation-error-bound}
 0\le h_{\lambda,T}(v)\le2B_I+2T.
\end{equation}

Subtracting the truncated expression
in \eqref{eq:uld-truncation-error-function}
from \eqref{eq:uld-corrector-equation}, we obtain
\begin{equation}\label{eq:uld-truncation-error-integral}
 \begin{aligned}
 h_{\lambda,T}(v)
 &=
 \sup_{\phi\in M}
 \left|
 Q_\lambda(C_\lambda-C_{\lambda,T})(v,\phi)
 -(C_\lambda-C_{\lambda,T})(v,\phi)
 \right|\\
 &\le
 \int_S\sup_{\psi\in M}
 |C_\lambda(w,\psi)-C_{\lambda,T}(w,\psi)|\,K(v,dw)\\
 &\quad+
 \sup_{\phi\in M}
 |C_\lambda(v,\phi)-C_{\lambda,T}(v,\phi)|,
 \end{aligned}
\end{equation}
where the inequality follows from the definition \eqref{eq:uld-joint-transition} of $Q_\lambda$ and the bound
\[
 \begin{aligned}
 &|C_\lambda(w,\mathcal T_{\lambda,v}\phi)
   -C_{\lambda,T}(w,\mathcal T_{\lambda,v}\phi)| %
 \le
 \sup_{\psi\in M}
 |C_\lambda(w,\psi)-C_{\lambda,T}(w,\psi)|,
 \end{aligned}
\]
with $\mathcal T_{\lambda,v}$
of \eqref{eq:uld-markov-projective-action}
and $C_{\lambda,T}$ of \eqref{eq:uld-truncated-corrector}.

We integrate w.r.t. the distribution $F$ and, using the stationarity of $F$, obtain
\[
 \int_S\int_S q(w)\,K(v,dw)\,dF(v)
 =\int_Sq(w)\,dF(w)
\]
for any nonnegative function $q$,
and then,  applying \eqref{eq:uld-corrector-truncation-error}
and \eqref{eq:uld-truncation-error-integral}, we get
\begin{equation}\label{eq:uld-truncation-error-mean-integral}
 F(h_{\lambda,T})
 \le
 2\int_S\sup_{\phi\in M}
 (|C_\lambda(v,\phi)|-T)_+\,dF(v).
\end{equation}
For any $z\ge0$ and $T>0$, we have
\[
 (z-T)_+\le\frac{z^2}{4T},
\]
where for  $z\ge T$, this follows from $(z-2T)^2\ge0$,
while for $z<T$ the l.h.s.\ is zero.
Therefore, \eqref{eq:uld-projective-corrector-L2}
and \eqref{eq:uld-truncation-error-mean-integral} yield
\begin{equation}\label{eq:uld-truncation-error-mean}
 \sup_{\lambda\in I}F(h_{\lambda,T})\le\frac{A_I}{2T}.
\end{equation}

We now use the pair $Z_j=(X_j,\phi_j)$ and the filtration
$\mathcal F_j$ of \eqref{eq:uld-one-step-filtration}.
Define random variables
\begin{equation}\label{eq:uld-corrector-martingale}
 D_{j+1}:=
 C_{\lambda,T}(Z_{j+1})
 -(Q_\lambda C_{\lambda,T})(Z_j).
\end{equation}
Then, by combining \eqref{eq:uld-joint-conditional-expectation}
and \eqref{eq:uld-corrector-truncation-error}, we get
\begin{equation}\label{eq:uld-corrector-martingale-bounds}
 \mathbf E_{\mathbf P}(D_{j+1}\mid\mathcal F_j)=0,
 \qquad |D_{j+1}|\le2T,
\end{equation}
and, in particular, we have
\[
 \mathbf E_{\mathbf P}
 \left(
 \exp\!\left(\frac{|D_{j+1}|}{2T}\right)
 \middle|\mathcal F_j
 \right)
 \le\exp(1).
\]
Thus Lemma~\ref{lem:martingale-exponential-tail}
applies with $t_0=(2T)^{-1}$ and $K_{\mathrm m}=\exp(1)$.

As follows from the definition \eqref{eq:uld-corrector-martingale},
\[
 (Q_\lambda C_{\lambda,T})(Z_j)-C_{\lambda,T}(Z_j)
 =
 C_{\lambda,T}(Z_{j+1})-C_{\lambda,T}(Z_j)-D_{j+1}.
\]
Substituting the above expression into the l.h.s.\ of \eqref{eq:uld-truncation-error-function}, we obtain
\begin{equation}\label{eq:uld-corrector-one-step-error}
 \left|
 \sigma_\lambda(Z_j)-L(\lambda)
 -C_{\lambda,T}(Z_{j+1})+C_{\lambda,T}(Z_j)+D_{j+1}
 \right|
 \le h_{\lambda,T}(X_j),
\end{equation}
where, by \eqref{eq:uld-markov-projective-action}
and \eqref{eq:uld-incoming-unit-vectors},
\[
 \sigma_\lambda(Z_j)
 =
 \log\|A_{\lambda,j}e_j\|
 =
 \log\|M_{j+1}(\lambda)e\|
 -\log\|M_j(\lambda)e\|.
\]
When we sum \eqref{eq:uld-corrector-one-step-error}
over $j=0,\ldots,n-1$, both differences telescope, hence
\[
 \left|
 \log\|M_n(\lambda)e\|-nL(\lambda)
 -C_{\lambda,T}(Z_n)+C_{\lambda,T}(Z_0)
 +\sum_{j=0}^{n-1}D_{j+1}
 \right|
 \le
 \sum_{j=0}^{n-1}h_{\lambda,T}(X_j).
\]
By using the estimate \eqref{eq:uld-corrector-truncation-error} on the truncated corrector, we have
\begin{equation}\label{eq:uld-growth-three-terms}
 \left|\log\|M_n(\lambda)e\|-nL(\lambda)\right|
 \le
 2T+
 \left|\sum_{j=0}^{n-1}D_{j+1}\right|
 +\sum_{j=0}^{n-1}h_{\lambda,T}(X_j).
\end{equation}

Now we fix $\varepsilon>0$ and choose $T\ge1$, independently of $\lambda\in I$ and $e$,
such that
\begin{equation}\label{eq:uld-truncation-choice}
 \frac{A_I}{2T}\le\frac{\varepsilon}{6}.
\end{equation}
For
\begin{equation}\label{eq:uld-corrector-minimum-length}
 n\ge n_0:=
 \left\lceil\frac{6T}{\varepsilon}\right\rceil
\end{equation}
we have $2T\le\varepsilon n/3$, thus it follows from
\eqref{eq:uld-growth-three-terms} that
\begin{equation}\label{eq:uld-growth-event-inclusion}
 \begin{aligned}
 &\left\{
 \left|\log\|M_n(\lambda)e\|-nL(\lambda)\right|
 >\varepsilon n
 \right\} \\
 &\quad
 \subset
 \left\{
 \left|\sum_{j=0}^{n-1}D_{j+1}\right|
 >\frac{\varepsilon n}{3}
 \right\}
 \cup
 \left\{
 \sum_{j=0}^{n-1}h_{\lambda,T}(X_j)
 >\frac{\varepsilon n}{3}
 \right\}.
 \end{aligned}
\end{equation}

By using \eqref{eq:uld-corrector-martingale-bounds}
we can apply Lemma~\ref{lem:martingale-exponential-tail} to the sequence $\{D_j\}$, and we get
\begin{equation}\label{eq:uld-corrector-martingale-tail}
 \mathbf P\left\{
 \left|\sum_{j=0}^{n-1}D_{j+1}\right|
 >\frac{\varepsilon n}{3}
 \right\}
 \le2\exp(-c_1n),
\end{equation}
where $c_1>0$ depends only on $\varepsilon$ and $T$.

It follows from \eqref{eq:uld-truncation-error-mean} and \eqref{eq:uld-truncation-choice} that
\[
 F(h_{\lambda,T})\le\frac{\varepsilon}{6}.
\]
Thus, we have
\begin{equation}\label{eq:uld-truncation-error-tail}
 \begin{aligned}
 \mathbf P\left\{  \sum_{j=0}^{n-1}h_{\lambda,T}(X_j)  >\frac{\varepsilon n}{3}  \right\}
 &\le
 \mathbf P\left\{  \sum_{j=0}^{n-1}  \bigl(h_{\lambda,T}(X_j)-F(h_{\lambda,T})\bigr)  >\frac{\varepsilon n}{6}  \right\}\\
 &\le
 \exp\left\{  -\frac{2(1-\rho)(\varepsilon/6)^2}  {(1+\rho)(2B_I+2T)^2}\,n  \right\},
 \end{aligned}
\end{equation}
where the last inequality follows from \cite[Theorem~1, (4)]{FanJiangSun}
(see also \cite[Theorem~4.1]{Song} for a short proof of its matrix generalisation), since, according to
\eqref{eq:uld-truncation-error-bound}, the function $h_{\lambda,T}$ takes values in the interval $[0,2B_I+2T]$.

Combining \eqref{eq:uld-growth-event-inclusion},
\eqref{eq:uld-corrector-martingale-tail}
and \eqref{eq:uld-truncation-error-tail}, we obtain for any $n \geq n_0$ with $n_0$ of \eqref{eq:uld-corrector-minimum-length}
\begin{equation}\label{eq:uld-compact-vector-absolute}
 \sup_{\substack{\lambda\in I\\\|e\|=1}}
 \mathbf P\left\{
 \left|\log\|M_n(\lambda)e\|-nL(\lambda)\right|
 >\varepsilon n
 \right\}
 \le C_{I,\varepsilon}\exp(-c_{I,\varepsilon}n),
\end{equation}
and, by increasing $C_{I,\varepsilon}$ if necessary, we obtain the above estimate also for $n<n_0$.

Theorem~\ref{th:scalar-positive} implies that the Lyapunov exponent is uniformly bounded from below
\begin{equation}\label{eq:uld-compact-positive-minimum}
 L_{I,*}:=\inf_{\lambda\in I}L(\lambda)>0,
\end{equation}
and since
\[
 \left\{
 \left|\log\|M_n(\lambda)e\|-nL(\lambda)\right|
 >\varepsilon nL(\lambda)
 \right\}
 \subset
 \left\{
 \left|\log\|M_n(\lambda)e\|-nL(\lambda)\right|
 >\varepsilon L_{I,*}n
 \right\},
\]
applying \eqref{eq:uld-compact-vector-absolute}
with $\varepsilon L_{I,*}$ yields \eqref{eq:uld-vector-main} for bounded Markov, hidden Markov, and bounded i.i.d. potentials.

\subsection{Matrix norms} %

For the standard orthonormal basis $e_1,e_2$ of $\mathbb R^2$, we have
\begin{equation}\label{eq:uld-norm-two-vectors}
 \|Me_1\|\le\|M\|
 \le
 \bigl(\|Me_1\|^2+\|Me_2\|^2\bigr)^{1/2}
 \le\sqrt2\max_{i=1,2}\|Me_i\|,
\end{equation}
therefore,
\[
 \{\log\|M_n(\lambda)\|<nL(\lambda)-\varepsilon n\}
 \subset
 \{\log\|M_n(\lambda)e_1\|<nL(\lambda)-\varepsilon n\}.
\]
For the upper deviation,
\eqref{eq:uld-norm-two-vectors} implies
\[
 \log\|M_n(\lambda)\|>nL(\lambda)+\varepsilon n
 \, \Longrightarrow\,
 \max_{i=1,2}\log\|M_n(\lambda)e_i\|
 >
 nL(\lambda)+\varepsilon n-\log\sqrt2.
\]
If $\log\sqrt2\le\varepsilon n/2$, the last expression
is at least $nL(\lambda)+\varepsilon n/2$.
Applying \eqref{eq:uld-compact-vector-absolute}
to $e_1,e_2$, we obtain
\begin{equation}\label{eq:uld-compact-norm-absolute}
 \sup_{\lambda\in I}
 \mathbf P\left\{
 \left|\log\|M_n(\lambda)\|-nL(\lambda)\right|
 >\varepsilon n
 \right\}
 \le C_{I,\varepsilon}\exp(-c_{I,\varepsilon}n),
 \qquad n\ge1,
\end{equation}
after increasing $C_{I,\varepsilon}$ for
$n$ such that $\varepsilon n/2<\log\sqrt2$.
Applying \eqref{eq:uld-compact-norm-absolute}
with $\varepsilon L_{I,*}$,
where $L_{I,*}$ is defined
in \eqref{eq:uld-compact-positive-minimum},
yields \eqref{eq:uld-main}.

\subsection{Proof of Theorem~\ref{thm:uld}: The
i.i.d.\ case}
\label{subsec:uld-iid-proof}

Let $F$ be the common distribution of $V_j$, and assume \eqref{eq:iid-moment-assumption}.
Fix a unit vector $e\in\mathbb R^2$.
For the transfer matrix $M_j(\lambda)=\Phi^\lambda_{0,j}$
of \eqref{eq:main-transfer-product}, we use the filtration
\begin{equation}\label{eq:iid-ldt-filtration}
 \mathcal F_j:=\sigma(V_0,\ldots,V_{j-1}),
 \qquad
 \mathcal F_0=\{\varnothing,\Omega\}.
\end{equation}
Then, since $M_j(\lambda)$ depends on $V_0,\ldots,V_{j-1}$,
the direction $\phi_j=[M_j(\lambda)e]$
of \eqref{eq:uld-incoming-unit-vectors}
is measurable w.r.t.\ $\mathcal F_j$ and $V_j$ is independent of $\mathcal F_j$.

\smallskip

\noindent\emph{Compacts.}
Fix an interval $I\subset\mathbb R$ and
let $\zeta_\lambda$ be the distribution of the stable direction
$s^+_{\lambda,0}$ of \eqref{eq:uld-unit-vectors}.
Averaging the conditional law in \eqref{eq:cont-cut-laws}
and using \eqref{eq:iid-incoming-phase-laws}
and \eqref{eq:iid-incoming-stationarity}, we obtain
\[
 \zeta_\lambda
 =
 ([J_\beta])_*
 \int_{\mathbb R}(T_{c_\lambda(v)})_*\eta_\lambda^+\,dF(v)
 =
 ([J_\beta])_*\eta_\lambda^+.
\]
Since the change of coordinates $[J_\beta]$ is fixed
and has a Lipschitz inverse, \eqref{eq:iid-incoming-Holder}
and \eqref{eq:uld-log-angle-bound} yield
\begin{equation}\label{eq:iid-ldt-compact-corrector}
 J_\lambda(\phi):=
 \int_M\ell(\phi,\psi)\,d\zeta_\lambda(\psi),
 \quad
 0\le J_\lambda(\phi)\le C_I,
 \quad \lambda\in I,\quad \phi\in M.
\end{equation}

In this case the logarithmic potential $J_\lambda$ itself serves as the corrector
in \eqref{eq:uld-corrector-equation}.
Indeed, given $\mathcal F_j$, the distribution of the pair
$(V_j,s^+_{\lambda,j+1})$ is the product measure $F\otimes\zeta_\lambda$,
thus, the conditional mean of the stable increment is
its unconditional mean $-L(\lambda)$ of \eqref{eq:uld-stable-mean},
and no further correction depending on the state is required.
Averaging the determinant identity \eqref{eq:uld-log-angle-cocycle}
w.r.t. this pair, we obtain, for the incoming unit vector
$e_j$ of \eqref{eq:uld-incoming-unit-vectors},
\begin{equation}\label{eq:iid-ldt-compact-difference}
 \begin{gathered}
 D_{j+1}:=
 \log\|A_{\lambda,j}e_j\|-L(\lambda)
 -J_\lambda(\phi_{j+1})+J_\lambda(\phi_j), \quad %
 \mathbf E_{\mathbf P}(D_{j+1}\mid\mathcal F_j)=0.
 \end{gathered}
\end{equation}

Since $V_j$ need not be bounded, we use
\eqref{eq:iid-moment-assumption}
to bound the conditional exponential moments in
\eqref{eq:uld-conditional-exponential-assumption}.
Combining \eqref{eq:uld-log-step-bound},
\eqref{eq:iid-ldt-compact-corrector}, and the bound
$L(\lambda)\le\mathbf E_{\mathbf P}W_I(V_0)$, we get
\[
 |D_{j+1}|
 \le W_I(V_j)+\mathbf E_{\mathbf P}W_I(V_0)+C_I.
\]
For the exponent $\delta>0$ in \eqref{eq:iid-moment-assumption},
the definition \eqref{eq:uld-integrable-envelope} implies
\[
 \mathbf E_{\mathbf P}e^{\delta W_I(V_0)}
 =
 \mathbf E_{\mathbf P}
 \bigl(2+\sup_{\lambda\in I}|\lambda|+|V_0|\bigr)^\delta
 <\infty.
\]
Since $V_j$ is independent of $\mathcal F_j$
of \eqref{eq:iid-ldt-filtration}, it follows that
\begin{equation}\label{eq:iid-ldt-compact-conditional-moment}
 \mathbf E_{\mathbf P}
 \bigl(e^{\delta|D_{j+1}|}\mid\mathcal F_j\bigr)
 \le
 e^{\delta(\mathbf E_{\mathbf P}W_I(V_0)+C_I)}
 \mathbf E_{\mathbf P}e^{\delta W_I(V_0)}.
\end{equation}
Summing \eqref{eq:iid-ldt-compact-difference} over $j$, we obtain
\begin{equation}\label{eq:iid-ldt-compact-telescoping}
 \log\|M_n(\lambda)e\|-nL(\lambda)
 =
 J_\lambda(\phi_n)-J_\lambda(\phi_0)
 +\sum_{j=0}^{n-1}D_{j+1}.
\end{equation}
The first difference is bounded in modulus by $C_I$
of \eqref{eq:iid-ldt-compact-corrector}.
By \eqref{eq:iid-ldt-compact-difference}
and \eqref{eq:iid-ldt-compact-conditional-moment},
Lemma~\ref{lem:martingale-exponential-tail} applies to the sum.
Combining with the uniform lower bound
\eqref{eq:iid-global-positive-infimum}, this yields
\eqref{eq:uld-vector-main} on $I$.

\smallskip
\noindent\emph{Large spectral parameters.}
For the unit vector $e$ and the $j$-step transfer matrix
$M_j(\lambda)$ of \eqref{eq:main-transfer-product}, write
\begin{equation}\label{eq:iid-ldt-riccati-coordinate}
 M_j(\lambda)e=(x_j,y_j)^{\mathsf T},
 \qquad
 z_j:=x_j/y_j\in\mathbb R\cup\{\infty\}.
\end{equation}
By \eqref{eq:uld-transfer},
\begin{equation}\label{eq:iid-ldt-riccati-recursion}
 (x_{j+1},y_{j+1})
 =((\lambda-V_j)x_j-y_j,x_j),
 \qquad
 z_{j+1}=\lambda-V_j-\frac1{z_j},
\end{equation}
with the projective interpretation at $0$ and $\infty$.

When $|x_j|\ge|y_j|$ in \eqref{eq:iid-ldt-riccati-coordinate}
and $|V_j|\le R$, the first coordinate
in \eqref{eq:iid-ldt-riccati-recursion} yields a lower bound
of order $|\lambda|$ for the growth in one step.
We use the recursion \eqref{eq:iid-ldt-riccati-recursion}
to count the steps at which $|x_j|<|y_j|$,
and the moment assumption \eqref{eq:iid-moment-assumption}
to control the loss due to large values of the potential.

We use the intervals $J_1,J_2$ and the constant $d$ of \eqref{eq:d} and denote
\begin{equation}\label{eq:iid-ldt-escape-parameters}
 q:=\tfrac12\min\{F(J_1),F(J_2)\},
 \qquad
 \tau_R:=F\{|v|>R\}.
\end{equation}
Then $q>0$ is independent of $R$, and $\tau_R\to0$
as $R\to\infty$.
To control both the number of large values of the potential
and their contribution to the logarithmic growth of the norms of the transfer matrices, we use the weight
\begin{equation}\label{eq:iid-ldt-logarithmic-weight}
 w(v):=\log(3+|v|).
\end{equation}
By using the assumption \eqref{eq:iid-moment-assumption}, we can choose $\delta>0$ such that
\begin{equation}\label{eq:iid-ldt-logarithmic-moment}
 H:=\mathbf E_{\mathbf P}e^{\delta w(V_0)}<\infty,
 \qquad
 D:=\frac{1+\log H}{\delta}.
\end{equation}
Combining independence, the exponential Markov inequality, and \eqref{eq:iid-ldt-logarithmic-moment} we get
\begin{equation}\label{eq:iid-ldt-logarithmic-sum-tail}
 \begin{aligned}
 \mathbf P\left\{
 \sum_{j=0}^{n-1}w(V_j)>Dn
 \right\}
 &\le e^{-\delta Dn}\mathbf E_{\mathbf P}
       \prod_{j=0}^{n-1}e^{\delta w(V_j)}\\
 &=e^{-\delta Dn}\prod_{j=0}^{n-1}
       \mathbf E_{\mathbf P}e^{\delta w(V_j)}
 =e^{-\delta Dn}H^n=e^{-n}.
 \end{aligned}
\end{equation}

Fix $\eta>0$. Since $\tau_R\to0$ as $R\to\infty$
and neither $q$ nor $D$ depends on $R$, we can choose
$R\ge1$ such that
\begin{equation}\label{eq:iid-ldt-tail-choice}
 F([-R,R])\ge\tfrac12,\qquad
 \tau_R\le\frac{q\eta}{4},\qquad
 \log(3+R)\ge\frac{D}{\eta}.
\end{equation}

Let us estimate the number of steps at which the Riccati
variable $z_j$ of \eqref{eq:iid-ldt-riccati-coordinate}
satisfies $|z_j|<1$. To do that, we introduce the indicator
functions
\begin{equation}\label{eq:iid-ldt-bad-direction-indicator}
 B_j:=\mathbf1_{\{|z_j|<1\}}.
\end{equation}

Given $\mathcal F_j$ of \eqref{eq:iid-ldt-filtration},
the direction $z_j$ is fixed, while the joint distribution
of $V_j,V_{j+1}$ is $F\otimes F$. Thus, we can apply the
two-step estimates \eqref{eq:iid-two-step-escape} and
\eqref{eq:iid-two-step-entry} to the recursion
\eqref{eq:iid-ldt-riccati-recursion} and obtain, for
$|\lambda|\ge R+\max\{2,1+2/d\}$,
\begin{equation}\label{eq:iid-ldt-two-step-conditional-bound}
 \begin{aligned}
 \mathbf E_{\mathbf P}(B_{j+2}\mid\mathcal F_j)
 &=\mathbf P\{|z_{j+2}|<1\mid\mathcal F_j\}\\
 &\le (1-q)B_j+2\tau_R(1-B_j)
 \le (1-q)B_j+2\tau_R,
 \end{aligned}
\end{equation}
with $q,\tau_R$ of \eqref{eq:iid-ldt-escape-parameters}.

To reduce the above two-step estimate to a one-step estimate,
we once again use a corrector, which in this case is simply
the conditional expectation of $B_{j+1}$ given $\mathcal F_j$.
We set
\begin{equation}\label{eq:iid-ldt-indicator-corrector}
 Y_j:=B_j+\mathbf E_{\mathbf P}(B_{j+1}\mid\mathcal F_j),
 \qquad 0\le Y_j\le2.
\end{equation}

Since $\mathcal F_j\subset\mathcal F_{j+1}$ for every $j\ge0$,
we obtain, using the tower property of conditional expectations
and \eqref{eq:iid-ldt-two-step-conditional-bound},
\begin{equation}\label{eq:iid-ldt-corrected-conditional-bound}
 \begin{aligned}
 \mathbf E_{\mathbf P}(Y_{j+1}\mid\mathcal F_j)
 &=
 \mathbf E_{\mathbf P}(B_{j+1}\mid\mathcal F_j)
 +\mathbf E_{\mathbf P}(B_{j+2}\mid\mathcal F_j)\\
 &\le
 \mathbf E_{\mathbf P}(B_{j+1}\mid\mathcal F_j)
 +(1-q)B_j+2\tau_R\\
 &=Y_j-qB_j+2\tau_R.
 \end{aligned}
\end{equation}

Introducing the martingale differences
\[
 D_{j+1}:=
 Y_{j+1}-\mathbf E_{\mathbf P}(Y_{j+1}\mid\mathcal F_j),
\]
we rewrite the above inequality as
\[
 qB_j\le Y_j-Y_{j+1}+D_{j+1}+2\tau_R.
\]

Summing over $j=0,\ldots,n-1$ and using the bounds on $Y_j$
of \eqref{eq:iid-ldt-indicator-corrector}, we get
\begin{equation}\label{eq:iid-ldt-corrected-count}
 q\sum_{j=0}^{n-1}B_j
 \le Y_0-Y_n+\sum_{j=0}^{n-1}D_{j+1}+2n\tau_R
 \le2+\sum_{j=0}^{n-1}D_{j+1}+2n\tau_R.
\end{equation}

For $n\ge8/(q\eta)$, the choice of $R$ in
\eqref{eq:iid-ldt-tail-choice} implies that
\[
 2+2n\tau_R
 \le\frac{q\eta n}{4}+\frac{q\eta n}{2}
 =\frac{3q\eta n}{4}.
\]

Moreover, since both $Y_{j+1}$ and its conditional expectation
given $\mathcal F_j$ take values in $[0,2]$, we have
$|D_{j+1}|\le2$. Thus, the assumptions
\eqref{eq:uld-conditional-exponential-assumption} of
Lemma~\ref{lem:martingale-exponential-tail} are satisfied
with $t_0=1$ and $K_{\mathrm m}=e^2$.

It follows from \eqref{eq:iid-ldt-corrected-count} and
Lemma~\ref{lem:martingale-exponential-tail}, applied with
$a=q\eta/4$, that
\[
 \begin{aligned}
 \mathbf P\left\{
 \sum_{j=0}^{n-1}B_j>\eta n
 \right\}
 &\le
 \mathbf P\left\{
 \sum_{j=0}^{n-1}D_{j+1}>
 \frac{q\eta n}{4}
 \right\} %
 \le 2e^{-c_\eta n}.
 \end{aligned}
\]

Increasing the multiplicative constant to include
$n<8/(q\eta)$, we conclude that
\begin{equation}\label{eq:iid-ldt-bad-direction-count}
 \mathbf P\left\{
 \sum_{j=0}^{n-1}B_j>\eta n
 \right\}
 \le C_\eta e^{-c_\eta n},
 \qquad n\ge1.
\end{equation}

It remains to count the steps at which $|V_j|>R$.
By the definition \eqref{eq:iid-ldt-logarithmic-weight} of $w$, we have
\[
 \log(3+R)\sum_{j=0}^{n-1}\mathbf1_{\{|V_j|>R\}}
 \le\sum_{j=0}^{n-1}w(V_j).
\]
Thus, whenever $\sum_{j=0}^{n-1}w(V_j)\le Dn$,
the choice of $R$ in \eqref{eq:iid-ldt-tail-choice}
yields
\[
 \sum_{j=0}^{n-1}\mathbf1_{\{|V_j|>R\}}
 \le\frac{Dn}{\log(3+R)}\le\eta n.
\]

We call a step $j$ bad if $|z_j|<1$ or $|V_j|>R$,
and denote by $N_n$ the number of bad steps among
$0,\ldots,n-1$. Then, \eqref{eq:iid-ldt-bad-direction-indicator} implies
\[
 N_n\le\sum_{j=0}^{n-1}B_j+
        \sum_{j=0}^{n-1}\mathbf1_{\{|V_j|>R\}}.
\]
Consequently, \eqref{eq:iid-ldt-bad-direction-count}
and \eqref{eq:iid-ldt-logarithmic-sum-tail} yield
\begin{equation}\label{eq:iid-ldt-bad-step-count}
 \mathbf P\{N_n>2\eta n\}
 \le
 \mathbf P\left\{\sum_{j=0}^{n-1}B_j>\eta n\right\}
 +
 \mathbf P\left\{\sum_{j=0}^{n-1}w(V_j)>Dn\right\}
 \le C_\eta e^{-c_\eta n}.
\end{equation}

We now estimate the logarithmic growth of the norms of the transfer matrices on the good and bad steps.

Let us write
\begin{equation}\label{eq:iid-ldt-one-step-growth}
 X_j:=
 \log\frac{\|M_{j+1}(\lambda)e\|}{\|M_j(\lambda)e\|}.
\end{equation}
For $|\lambda|\ge1$, \eqref{eq:prelim-general-step-bound}
and \eqref{eq:iid-ldt-logarithmic-weight} imply
\begin{equation}\label{eq:iid-ldt-one-step-norm-bound}
 \begin{gathered}
 \log\|A_{\lambda,j}^{-1}\|=\log\|A_{\lambda,j}\|
 \le\log|\lambda|+w(V_j),\\
 -\log|\lambda|-w(V_j)\le X_j\le\log|\lambda|+w(V_j).
 \end{gathered}
\end{equation}

On a good step, namely when $|z_j|\ge1$ and $|V_j|\le R$,
\eqref{eq:iid-ldt-riccati-coordinate} yields $|y_j|\le|x_j|$.
Thus, for $|\lambda|\ge2(R+1)$, it follows from
\eqref{eq:iid-ldt-riccati-recursion}
and \eqref{eq:iid-ldt-one-step-growth} that
\begin{equation}\label{eq:iid-ldt-good-step-growth}
 \begin{aligned}
 e^{X_j}
 &=
 \frac{\sqrt{((\lambda-V_j)x_j-y_j)^2+x_j^2}}
      {\sqrt{x_j^2+y_j^2}}\\
 &\ge
 \frac{(|\lambda|-R)|x_j|-|y_j|}{\sqrt2\,|x_j|}
 \ge\frac{|\lambda|-R-1}{\sqrt2}
 \ge\frac{|\lambda|}{2\sqrt2}.
 \end{aligned}
\end{equation}
A good step therefore contributes at least $\log|\lambda|-c_0$,
where $c_0=\log(2\sqrt2)$.
On a bad step we retain the lower bound
in \eqref{eq:iid-ldt-one-step-norm-bound}.
Summing separately over the $n-N_n$ good steps
and the $N_n$ bad steps yields
\begin{equation}\label{eq:iid-ldt-growth-by-step-count}
 \begin{aligned}
 \log\|M_n(\lambda)e\|
 &\ge
 (n-N_n)(\log|\lambda|-c_0)
 -N_n\log|\lambda|
 -\sum_{\substack{0\le j<n\\j\ {\rm bad}}}w(V_j)\\
 &\ge
 (n-2N_n)\log|\lambda|-nc_0-\sum_{j=0}^{n-1}w(V_j).
 \end{aligned}
\end{equation}

For $D$ of \eqref{eq:iid-ldt-logarithmic-moment}, we define the good event on which the number of bad steps
is small and the sum of the logarithmic weights of the potential is controlled
\begin{equation}\label{eq:iid-ldt-good-event}
 \mathcal G_n:=
 \left\{
 N_n\le2\eta n,\quad
 \sum_{j=0}^{n-1}w(V_j)\le Dn
 \right\},
\end{equation}
and, by combining \eqref{eq:iid-ldt-bad-step-count}
and \eqref{eq:iid-ldt-logarithmic-sum-tail}, we obtain the bound on the bad event
\begin{equation}\label{eq:iid-ldt-good-event-probability}
 \mathbf P(\mathcal G_n^c)\le C_\eta e^{-c_\eta n}.
\end{equation}
On $\mathcal G_n$, \eqref{eq:iid-ldt-growth-by-step-count}
and the one-step norm estimate of \eqref{eq:iid-ldt-one-step-norm-bound}
imply
\begin{equation}\label{eq:iid-ldt-deterministic-interval}
 (1-4\eta)\log|\lambda|-c_0-D
 \le\frac1n\log\|M_n(\lambda)e\|
 \le\frac1n\log\|M_n(\lambda)\|
 \le\log|\lambda|+D.
\end{equation}
Indeed, \eqref{eq:iid-ldt-good-event} yields that
$n-2N_n\ge(1-4\eta)n$ in \eqref{eq:iid-ldt-growth-by-step-count},
while we have
\[
 \log\|M_n(\lambda)\|
 \le\sum_{j=0}^{n-1}\log\|A_{\lambda,j}\|
 \le n\log|\lambda|+\sum_{j=0}^{n-1}w(V_j)
 \le n(\log|\lambda|+D).
\]

Fix $\lambda$ satisfying
$|\lambda|\ge\max\{2(R+1),R+1+2/d\}$
and %
a unit vector $e$.
By using \eqref{eq:iid-ldt-good-event-probability}, we get
$\sum_n\mathbf P(\mathcal G_n^c)<\infty$, thus
\eqref{eq:iid-ldt-deterministic-interval} holds a.s.
for all sufficiently large $n$.
Passing to the a.s. limit of
$n^{-1}\log\|M_n(\lambda)\|$ in \eqref{eq:uld-le}, we obtain
\begin{equation}\label{eq:iid-ldt-lyapunov-interval}
 (1-4\eta)\log|\lambda|-c_0-D
 \le L(\lambda)\le\log|\lambda|+D.
\end{equation}

It suffices to consider $0<\varepsilon\le1$.
Take $\eta=\varepsilon/16$, choose $R$
by \eqref{eq:iid-ldt-tail-choice}, and set
\begin{equation}\label{eq:iid-ldt-spectral-threshold}
 \Lambda:=
 \max\left\{
 2(R+1),\ R+1+\frac2d,\
 \exp\!\left(\frac{4(c_0+2D)}{\varepsilon}\right)
 \right\}.
\end{equation}
For every $|\lambda|\ge\Lambda$, the choice
$\eta=\varepsilon/16$ and \eqref{eq:iid-ldt-spectral-threshold}
imply
\[
 4\eta\log|\lambda|+c_0+2D
 \le\tfrac{\varepsilon}{2}\log|\lambda|,
 \qquad
 L(\lambda)\ge
 (1-\tfrac{\varepsilon}{2})\log|\lambda|
 \ge\tfrac12\log|\lambda|,
\]
where the lower bound for $L(\lambda)$ follows from
\eqref{eq:iid-ldt-lyapunov-interval}.
On $\mathcal G_n$, we combine \eqref{eq:iid-ldt-deterministic-interval}
and \eqref{eq:iid-ldt-lyapunov-interval}, and get
\[
 \max\left\{
 \left|\frac{\log\|M_n(\lambda)e\|}{nL(\lambda)}-1\right|,
 \left|\frac{\log\|M_n(\lambda)\|}{nL(\lambda)}-1\right|
 \right\}
 \le
 \frac{4\eta\log|\lambda|+c_0+2D}{L(\lambda)}
 \le\varepsilon.
\]
We now use \eqref{eq:iid-ldt-good-event-probability}
to estimate the two deviation probabilities.
For vectors, we obtain
\begin{equation}\label{eq:iid-ldt-global-vector}
 \sup_{\substack{|\lambda|\ge\Lambda\\ \|e\|=1}}
 \mathbf P\left\{
 \left|\log\|M_n(\lambda)e\|-nL(\lambda)\right|
 >\varepsilon nL(\lambda)
 \right\}
 \le C_\varepsilon e^{-c_\varepsilon n},
\end{equation}
and the same estimate holds for the norm of the transfer matrix.

On $[-\Lambda,\Lambda]$, we  proved the vector estimate using \eqref{eq:iid-ldt-compact-telescoping}.
We pass to the matrix norm by \eqref{eq:uld-norm-two-vectors} and complete the proof of \eqref{eq:uld-vector-main}
and \eqref{eq:uld-main} on $\mathbb R$.

\section{Exponential localisation and the Area Law}
\label{sec:localisation-and-area}

In this section we prove Theorem~\ref{thm:complete-localisation} and Corollary~\ref{cor:area-law-markov}. We will use the criterion
for exponential localisation of \cite[Lemma~1]{PSArea} and the large deviation estimates obtained in Section~\ref{sec:uniform-large-deviations}.

Let us first explain the idea of the proof. For each \(k\in\mathbb Z\), we
consider four restrictions of the Schr\"odinger operator to boxes containing \(k\)
and the set of spectral parameters for which none of these restrictions provides
the required estimates for the Green function between \(k\) and both endpoints
of the corresponding box. We first show that the probability that a given
spectral parameter belongs to this set is exponentially small in the length of the box.
We then estimate the number of connected components of the above set and show,
using the exponential decay of the maximal correlations of the Markov chain in
the Markov and hidden Markov cases, and independence in the i.i.d. case,
that the probability that two such sets corresponding to sufficiently distant points
have a non-empty intersection is also exponentially small.

Consider the Schr\"odinger operator \eqref{eq:uld-schrodinger} with either Markov or hidden
Markov potential \eqref{eq:marpot} satisfying \eqref{eq:uld-gap}--\eqref{eq:uld-observation}, or an i.i.d. sequence
of potentials with a non-degenerate common distribution satisfying \eqref{eq:iid-moment-assumption}.

It follows from \eqref{eq:global-positive-LE-infimum} and \eqref{eq:iid-global-positive-infimum} that the Lyapunov exponent \eqref{eq:uld-le} satisfies
\[
L_*:=\inf_{\lambda\in\mathbb R}L(\lambda)>0.
\]
We choose the parameter
\begin{equation}\label{eq:loc-positive-minimum}
0<c_0\le
\min\left\{\frac{L_*}{4},\frac14\log\frac32\right\}
\quad\text{and set}\quad
\tau_n=e^{-c_0n}.
\end{equation}
For integers \(a\le b\), consider the restriction  $H_\omega^{[a,b]}$ of the operator $H_\omega$ of \eqref{eq:uld-schrodinger}
to \(\ell^2([a,b]\cap\mathbb Z)\) with the Dirichlet boundary conditions \eqref{eq:main-dirichlet-boundary}.
We denote its spectrum by \(\sigma(H_\omega^{[a,b]})\) and, for
\(\lambda\notin\sigma(H_\omega^{[a,b]})\), define its Green function by
\begin{equation}\label{eq:loc-restricted-green}
G_\omega^{[a,b]}(\lambda,s,t)
=
\langle\delta_s,
(H_\omega^{[a,b]}-\lambda)^{-1}\delta_t\rangle,
\quad a\le s,t\le b, \quad a,s,t,b\in\Z.
\end{equation}
Following \cite[(39)]{PSArea}, for a finite box \(\Lambda=[a,b]\cap\mathbb Z\) containing \(k\),
and some \(\tau>0\), we say that a spectral parameter \(\lambda\) is \emph{good} for \(k\) and
\(\Lambda\) if the resolvent of the restricted operator \(H_\omega^\Lambda\) exists at \(\lambda\) and
\[
\max\left\{
|G_\omega^\Lambda(\lambda,k,a)|,
|G_\omega^\Lambda(\lambda,k,b)|
\right\}<\tau.
\]
We denote the set of all remaining spectral parameters by \(\operatorname{Bad}_k(\Lambda,\tau)\).

For \(n\ge2\), \(k\in\mathbb Z\) and \(i,j\in\{0,1\}\), we define the sets
\begin{equation}\label{eq:loc-box-variants}
\begin{aligned}
\Lambda_{k,n}^{ij}
&:=[k-n+i,k+n-j]\cap\mathbb Z,\\
\mathcal B_{k,n}
&:=
\bigcap_{i,j\in\{0,1\}}
\operatorname{Bad}_k(\Lambda_{k,n}^{ij},\tau_n),
\end{aligned}
\end{equation}
with \(\tau_n\) of \eqref{eq:loc-positive-minimum}.

Thus, if \(\lambda\notin\mathcal B_{k,n}\), then for at least one of the four boxes in \eqref{eq:loc-box-variants}
the absolute values of the Green function \eqref{eq:loc-restricted-green} between \(k\) and the endpoints of
the box are exponentially small in \(n\).

Let us first show that there exist \(C,c>0\) and \(n_0\ge2\) such that for every $n\geq n_0$ we have
\begin{equation}\label{eq:loc-raw-one-box-probability}
\sup_{\lambda\in\mathbb R}
\mathbf P\{\lambda\in\mathcal B_{k,n}\}
\le Ce^{-cn},
\qquad k\in\mathbb Z.
\end{equation}
In the Markov and hidden Markov cases, we consider the interval
\[
M=\|V\|_\infty,\qquad I_0=[-M-3,M+3].
\]

Then, for any \(|\lambda|\ge M+3\), we have \(|\lambda-V_j|\ge3\). Expanding the resolvent
in the Neumann series and using the bound \(\|\Delta\|\le2\) for the discrete Laplacian,
we obtain for every Dirichlet restriction of the Green function of \eqref{eq:loc-restricted-green}
\begin{equation}\label{eq:loc-outside-spectrum-bound}
|G_\omega^\Lambda(\lambda,s,t)|
\le\frac13\sum_{j=|s-t|}^\infty
\left(\frac23\right)^j
=\left(\frac23\right)^{|s-t|},
\end{equation}
where the terms of order \(j<|s-t|\) vanish since \(\Delta\) connects only nearest neighbours.

The distance from \(k\) to either endpoint of each of the four boxes in \eqref{eq:loc-box-variants} is
at least \(n-1\). Thus, in view of the choice of \(c_0\) in \eqref{eq:loc-positive-minimum}, we have
\[
\left(\frac23\right)^{n-1}<\tau_n
\]
for all sufficiently large \(n\), and hence
\begin{equation}\label{eq:loc-markov-bad-support}
\mathcal B_{k,n}\subset I_0.
\end{equation}
Consequently, it suffices to prove \eqref{eq:loc-raw-one-box-probability} for \(\lambda\in I_0\) in the Markov and
hidden Markov cases. In the i.i.d. case we consider arbitrary \(\lambda\in\mathbb R\).

Let us now explain the choice of the four boxes in \eqref{eq:loc-box-variants}.

For the restriction $H_\omega^{[a,b]}$ of the operator $H_\omega$ of \eqref{eq:uld-schrodinger} with the Dirichlet boundary
conditions \eqref{eq:main-dirichlet-boundary}, we set
\begin{equation}\label{eq:loc-dirichlet-determinant}
p_{[a,b]}(\lambda)
:=\det(\lambda-H_\omega^{[a,b]}),
\qquad
p_{[a,a-1]}=1,\qquad p_{[a,a-2]}=0.
\end{equation}
Using the recursion \eqref{eq:uld-transfer} for the solutions of \eqref{eq:fde}, we express the  \(b-a+1\)-step transfer
matrix \eqref{eq:main-transfer-product} in terms of the determinants \eqref{eq:loc-dirichlet-determinant} as
\begin{equation}\label{eq:loc-transfer-four-determinants}
\Phi^\lambda_{a,b+1}
=
\begin{pmatrix}
p_{[a,b]}&-p_{[a+1,b]}\\
p_{[a,b-1]}&-p_{[a+1,b-1]}
\end{pmatrix}.
\end{equation}
Furthermore, applying Cramer's rule to the same restriction, we obtain
\begin{equation}\label{eq:loc-cramer}
|G_\omega^{[a,b]}(\lambda,s,t)|
=
\frac{
|p_{[a,s-1]}(\lambda)p_{[t+1,b]}(\lambda)|
}{
|p_{[a,b]}(\lambda)|
},
\qquad a\le s\le t\le b.
\end{equation}

Fix $0<\varepsilon\le1/100$. To estimate the denominators
and the numerators in \eqref{eq:loc-cramer} for the four
boxes of \eqref{eq:loc-box-variants}, we will only need
the large deviation estimates for three transfer matrices,
one corresponding to the box $[k-n,k+n]$ and the other two
to the boxes $[k-n,k-1]$ and $[k+1,k+n]$.

It follows from \eqref{eq:uld-main} of Theorem~\ref{thm:uld}
and stationarity of the potential that, for every fixed
$\lambda$, the inequalities
\begin{equation}\label{eq:loc-all-subinterval-event}
 \begin{gathered}
 \log\|\Phi^\lambda_{k-n,k+n+1}\|
 \ge(2n+1-\varepsilon n)L(\lambda),\\
 \max\left\{
 \log\|\Phi^\lambda_{k-n,k}\|,
 \log\|\Phi^\lambda_{k+1,k+n+1}\|
 \right\}
 \le(n+\varepsilon n)L(\lambda)
 \end{gathered}
\end{equation}
hold simultaneously with probability at least $1-Ce^{-cn}$.

Indeed, we apply \eqref{eq:uld-main} with $\varepsilon/3$
in place of $\varepsilon$ to the above three transfer
matrices of lengths $2n+1,n,n$, respectively, and use
the inequality
\[
 \frac{\varepsilon}{3}(2n+1)\le\varepsilon n.
\]
We can take the same $0<c,C<\infty$ for all $\lambda\in I_0$
in the Markov and hidden Markov cases and for all
$\lambda\in\mathbb R$ in the i.i.d.\ case.

Assume that \eqref{eq:loc-all-subinterval-event} holds.
Combining the first inequality in
\eqref{eq:loc-all-subinterval-event} with the representation
\eqref{eq:loc-transfer-four-determinants} of the
$(2n+1)$-step transfer matrix, we obtain
\begin{equation}\label{eq:loc-selected-determinant}
 e^{(2n+1-\varepsilon n)L(\lambda)}
 \le\|\Phi^\lambda_{k-n,k+n+1}\|
 \le2\max_{i,j\in\{0,1\}}
 |p_{\Lambda_{k,n}^{ij}}(\lambda)|,
\end{equation}
where $p_{\Lambda_{k,n}^{ij}}$ are the determinants
\eqref{eq:loc-dirichlet-determinant} corresponding to the
four boxes of \eqref{eq:loc-box-variants}.

It follows that for at least one of these boxes, say
$\Lambda_{k,n}^{ij}=[a,b]\cap\mathbb Z$, we have
\begin{equation}\label{eq:loc-selected-determinant-lower}
 |p_{[a,b]}(\lambda)|
 \ge\frac12e^{(2n+1-\varepsilon n)L(\lambda)}.
\end{equation}

On the other hand, since $a=k-n+i$ and $b=k+n-j$,
$i,j\in\{0,1\}$, it follows from
\eqref{eq:loc-transfer-four-determinants} that the
determinants $p_{[a,k-1]}(\lambda)$ and
$p_{[k+1,b]}(\lambda)$ in the numerators of
\eqref{eq:loc-cramer} are, up to a sign, entries of the
transfer matrices $\Phi^\lambda_{k-n,k}$ and
$\Phi^\lambda_{k+1,k+n+1}$, respectively.
Thus, the second inequality in
\eqref{eq:loc-all-subinterval-event} yields
\begin{equation}\label{eq:loc-numerator-bound}
 \max\left\{
 |p_{[a,k-1]}(\lambda)|,
 |p_{[k+1,b]}(\lambda)|
 \right\}
 \le e^{(n+\varepsilon n)L(\lambda)}.
\end{equation}

Substituting \eqref{eq:loc-selected-determinant-lower} and \eqref{eq:loc-numerator-bound} into \eqref{eq:loc-cramer}, we conclude that
\[
\begin{aligned}
&\max\left\{
|G_\omega^{[a,b]}(\lambda,k,a)|,
|G_\omega^{[a,b]}(\lambda,k,b)|
\right\} %
\le
2e^{-(n+1-2\varepsilon n)L(\lambda)}
<\tau_n
\end{aligned}
\]
for all sufficiently large \(n\), in view of \eqref{eq:loc-positive-minimum}. Hence \eqref{eq:loc-all-subinterval-event} implies that
\(\lambda\notin\mathcal B_{k,n}\), which, combined with \eqref{eq:loc-markov-bad-support}, yields \eqref{eq:loc-raw-one-box-probability}.

We now pass from the estimate \eqref{eq:loc-raw-one-box-probability} for a fixed spectral parameter to
an estimate of the probability that two sets of the form \eqref{eq:loc-box-variants} have at least
one common spectral parameter.

As in \cite[Section~5]{PSArea}, we use the fact that the entries of the resolvent of
a finite matrix are rational functions of the spectral parameter. Indeed, it follows from \eqref{eq:loc-cramer} that
each of the two Green functions in the definition of \(\operatorname{Bad}_k(\Lambda,\tau_n)\) is,
up to a sign, of the form
\[
\frac{a(\lambda)}{p_\Lambda(\lambda)},
\quad
\deg a<\deg p_\Lambda=|\Lambda|.
\]
Thus, \(\operatorname{Bad}_k(\Lambda,\tau_n)\) is the union of the two sets defined by the inequalities
\begin{equation}\label{eq:loc-polynomial-bad-set}
|a(\lambda)|\ge\tau_n|p_\Lambda(\lambda)|
\end{equation}
for the two corresponding numerators \(a(\lambda)\).

Each of these sets is closed and bounded, since the degree of the numerator
is smaller than that of the denominator, and each of its boundary points
is a zero of one of the two polynomials
\[
a(\lambda)-\tau_np_\Lambda(\lambda),
\quad
a(\lambda)+\tau_np_\Lambda(\lambda),
\]
of degree at most \(2n+1\).

Since we have four boxes in \eqref{eq:loc-box-variants} and two Green functions for each of them,
we conclude that \(\mathcal B_{k,n}\) is a finite union of closed intervals and
isolated points, and that the number of its boundary points satisfies
\begin{equation}\label{eq:loc-endpoint-count}
\#\partial\mathcal B_{k,n}
\le16(2n+1)\le C_1n.
\end{equation}
We will also need the following consequence of the exponential decay
of the maximal correlations of the stationary Markov chain \eqref{eq:marpot}.

Let \(x<y\), \(d=y-x-2n>0\), and let \(A\) and \(D\) be two events determined, respectively, by the values of
\[
X_{x-n},\ldots,X_{x+n}
\quad\text{and}\quad
X_{y-n},\ldots,X_{y+n}.
\]
We consider the following conditional probabilities
\[
h_A(v)=\mathbf P(A\mid X_{x+n}=v),
\quad
h_D(v)=\mathbf P(D\mid X_{y-n}=v).
\]
It follows from \eqref{eq:prelim-cylinder-mixing} that
\[
|\mathbf P(A\cap D)-\mathbf P(A)\mathbf P(D)|
\le\rho^d\|h_A-\mathbf P(A)\|_2\|h_D-\mathbf P(D)\|_2.
\]
Since the conditional expectation is a contraction in \(L^2\), we have
\[
\begin{aligned}
\|h_A-\mathbf P(A)\|_2^2
&\le\mathbf E\{(\mathbf1_A-\mathbf P(A))^2\} %
=\mathbf P(A)(1-\mathbf P(A))
\le\mathbf P(A),
\end{aligned}
\]
and similarly for \(h_D\). Consequently, we have the bound
\begin{equation}\label{eq:loc-block-correlation}
|\mathbf P(A\cap D)-\mathbf P(A)\mathbf P(D)|
\le\rho^d\sqrt{\mathbf P(A)\mathbf P(D)}.
\end{equation}
For i.i.d. potentials \eqref{eq:loc-block-correlation} holds with \(\rho=0\).

We are now in a position to prove that there exist \(C,c>0\) such that
\begin{equation}\label{eq:loc-double-resonance-probability}
\mathbf P\{
\mathcal B_{x,n}\cap\mathcal B_{y,n}
\ne\varnothing
\}
\le Ce^{-cn},
\qquad |x-y|\ge10n,\quad n\ge n_0,
\end{equation}
where $n_0$ is of \eqref{eq:loc-raw-one-box-probability}. To this end, we will construct a deterministic partition of the real axis.
If the two random sets \(\mathcal B_{x,n}\) and \(\mathcal B_{y,n}\) have a common point,
then they both intersect at least one and the same element of the partition. For each element
of the partition we can estimate the probability of the latter event by using the bound \eqref{eq:loc-block-correlation}.
Thus, we need to choose the partition in such a way that the probability that \(\mathcal B_{k,n}\)
intersects any given element of the partition is sufficiently small, while keeping track of the
number of its elements.

Denote the r.h.s. of \eqref{eq:loc-raw-one-box-probability} and \eqref{eq:loc-endpoint-count} by
\begin{equation}\label{eq:loc-partition-parameters}
p_n=Ce^{-cn},\quad m_n=C_1n,
\end{equation}
respectively, and define a finite measure on \(\mathbb R\) by
\begin{equation}\label{eq:loc-endpoint-measure}
\mu_n(\mathcal A)
=
\mathbf E\left\{
\#(\partial\mathcal B_{k,n}\cap \mathcal A)
\right\},
\end{equation}
where $\mathcal A\subset\mathbb R$ is a Borel set.
The measurability of the number of boundary points in \eqref{eq:loc-endpoint-measure} follows
from \eqref{eq:loc-polynomial-bad-set}. Indeed, the distinct real roots of the above polynomials can be
enumerated in increasing order in a measurable way, and the signs of the
polynomials at these roots and on the complementary intervals determine the
boundary of \(\mathcal B_{k,n}\).

In other words, $\mu_n(\mathcal A)$ is the mean number of boundary points of
$\mathcal B_{k,n}$ in the set $\mathcal A$.

It follows from stationarity of the potential that $\mu_n$ is
independent of  $k$, and, by using \eqref{eq:loc-endpoint-count}, we conclude that
\[
\mu_n(\mathbb R)\le m_n.
\]
For each positive integer $j$ such that $jp_n<\mu_n(\mathbb R)$, let
\begin{equation}\label{eq:loc-quantiles}
t_j=\inf\left\{
t\in\mathbb R:
\mu_n((-\infty,t])\ge jp_n
\right\}.
\end{equation}
We denote the distinct points among the $t_j$'s, in increasing order, by
\[
s_1<\cdots<s_r.
\]
We partition the real axis into the \(r\) one-point sets
\(\{s_1\},\ldots,\{s_r\}\) and the \(r+1\) open intervals
\[
(-\infty,s_1),\quad
(s_1,s_2),\quad\ldots,\quad
(s_r,\infty).
\]
If there are no points in \eqref{eq:loc-quantiles}, the partition consists of \(\mathbb R\) alone.
Since the number of distinct points in \eqref{eq:loc-quantiles} does not exceed
\(\mu_n(\mathbb R)/p_n\), with $p_n$ of \eqref{eq:loc-partition-parameters}, the number \(N_n\) of elements of the partition satisfies
\begin{equation}\label{eq:loc-partition-size}
N_n=2r+1
\le1+\frac{2\mu_n(\mathbb R)}{p_n}
\le1+\frac{2m_n}{p_n}.
\end{equation}
Moreover, for every open interval \(J\) of the partition we have
\begin{equation}\label{eq:loc-interval-mass}
\mu_n(J)\le p_n.
\end{equation}
Indeed, if \(\mu_n(J)>p_n\), then the distribution function of \(\mu_n\) would increase
by more than \(p_n\) inside \(J\), and hence at least one of the points \eqref{eq:loc-quantiles} would
belong to \(J\), contrary to the construction of the partition.

Let us show that every element \(J\) of the above partition satisfies
\begin{equation}\label{eq:loc-cell-probability}
\mathbf P\{\mathcal B_{k,n}\cap J\ne\varnothing\}
\le2p_n.
\end{equation}
For the one-point sets this follows immediately from \eqref{eq:loc-raw-one-box-probability}.

For an open interval \(J\), let us fix an arbitrary \(\lambda_J\in J\). If \(\mathcal B_{k,n}\)
intersects \(J\), then either \(\lambda_J\in\mathcal B_{k,n}\) or there is at least one
boundary point of \(\mathcal B_{k,n}\) in \(J\). Hence, using \eqref{eq:loc-raw-one-box-probability},
\eqref{eq:loc-endpoint-measure} and \eqref{eq:loc-interval-mass}, we obtain
\[
\begin{aligned}
\mathbf P\{\mathcal B_{k,n}\cap J\ne\varnothing\}
&\le
\mathbf P\{\lambda_J\in\mathcal B_{k,n}\}
+
\mathbf P\{\partial\mathcal B_{k,n}\cap J
\ne\varnothing\}\\
&\le p_n+\mathbf E\left\{
\#(\partial\mathcal B_{k,n}\cap J)
\right\}
=p_n+\mu_n(J)
\le2p_n,
\end{aligned}
\]
which proves \eqref{eq:loc-cell-probability}.

Let us denote the bad event by
\[
A_{k,J}:=\{\mathcal B_{k,n}\cap J\ne\varnothing\}.
\]
It follows from \eqref{eq:loc-restricted-green}--\eqref{eq:loc-box-variants} that the above event is determined by the
values of \(V_{k-n},\ldots,V_{k+n}\) and hence, in the Markov and hidden Markov cases,
by the states \(X_{k-n},\ldots,X_{k+n}\).

Applying \eqref{eq:loc-block-correlation} to \(A_{x,J}\) and \(A_{y,J}\) and using \eqref{eq:loc-cell-probability}, we obtain, for \(d=|x-y|-2n>0\),
\begin{equation}\label{eq:loc-two-block-cell}
\begin{aligned}
\mathbf P(A_{x,J}\cap A_{y,J})
&\le
\mathbf P(A_{x,J})\mathbf P(A_{y,J}) %
+
\rho^d
\sqrt{\mathbf P(A_{x,J})\mathbf P(A_{y,J})}\\
&\le4p_n^2+2\rho^dp_n,
\end{aligned}
\end{equation}
where $p_n$ is of \eqref{eq:loc-partition-parameters}.

Finally, if \(\mathcal B_{x,n}\cap\mathcal B_{y,n}\ne\varnothing\), then \(A_{x,J}\cap A_{y,J}\)
occurs for at least one element \(J\) of the partition. Summing \eqref{eq:loc-two-block-cell} over all its
elements and using \eqref{eq:loc-partition-size}, we conclude that
\begin{equation}\label{eq:loc-double-resonance-bound}
\begin{aligned}
\mathbf P\{
\mathcal B_{x,n}\cap\mathcal B_{y,n}
\ne\varnothing
\} %
&\le
\sum_J\mathbf P(A_{x,J}\cap A_{y,J})%
\le
\left(1+\frac{2m_n}{p_n}\right)
(4p_n^2+2\rho^dp_n)\\
&
\le Cn(p_n+\rho^d)
\le C'e^{-c'n},
\end{aligned}
\end{equation}
where in the last inequality we have used \eqref{eq:loc-partition-parameters} and the fact that \(d\ge8n\) for \(|x-y|\ge10n\).
This proves \eqref{eq:loc-double-resonance-probability}.

It remains to apply \cite[Lemma~1]{PSArea}.

For \(N\ge n_0\), where $n_0$ is of \eqref{eq:loc-raw-one-box-probability}, let us define the ``good'' event by
\begin{equation}\label{eq:loc-global-good-event}
\mathcal G_N=
\bigcap_{n=N}^\infty
\ \bigcap_{\substack{k,\ell\in\mathbb Z\\
|k|,|\ell|\le n^2\\
|k-\ell|\ge10n}}
\{\mathcal B_{k,n}\cap\mathcal B_{\ell,n}
=\varnothing\}.
\end{equation}
Since for each \(n\) there are at most \((2n^2+1)^2\) pairs of points \(k,\ell\) in \eqref{eq:loc-global-good-event},
we obtain from \eqref{eq:loc-double-resonance-probability}
\begin{equation}\label{eq:loc-global-good-probability}
\mathbf P(\mathcal G_N^c)
\le C\sum_{n=N}^\infty(2n^2+1)^2e^{-cn}
\le C'e^{-c'N}.
\end{equation}

We will use the eigenfunction correlator of \eqref{eq:main-efc-definition} with \(I=\mathbb R\), abbreviated to
\begin{equation}\label{eq:loc-infinite-efc}
Q_\omega(x,y)
=
\sup_{\substack{f\in C(\mathbb R)\\
\|f\|_\infty\le1}}
|\langle\delta_x,f(H_\omega)\delta_y\rangle|
\le1.
\end{equation}
Let us note that, although \cite[Lemma~1]{PSArea} is stated for bounded operators,
it actually applies to arbitrary real potentials.

Indeed, consider the restriction $H_\omega^{[a,b]}$ of the ergodic Schr\"odinger
operator \eqref{eq:uld-schrodinger} with the
Dirichlet boundary conditions \eqref{eq:main-dirichlet-boundary}. Since $H_\omega^{[a,b]}$  is bounded,
we can choose \(A<B\) such that its spectrum satisfies
\[
\sigma(H_\omega^{[a,b]})\subset(A,B).
\]
It then follows from \cite[Proposition~7.9]{AW} that
\begin{equation}\label{eq:loc-resolvent-efc-limit}
Q_\omega^{[a,b]}(x,y)
=
\lim_{s\uparrow1}
\frac{1-s}{2}
\int_A^B
|G_\omega^{[a,b]}(\lambda,x,y)|^s\,d\lambda.
\end{equation}
Thus, the proof of the estimate for the eigenfunction correlator of the
finite restrictions in \cite[Section~4]{PSArea} applies without change.

We saw in Section~\ref{sec:preliminaries} that \(H_\omega\) is self-adjoint on the domain \eqref{eq:loc-unbounded-domain}
and finitely supported sequences form a core for \(H_\omega\). Hence its Dirichlet
restrictions converge to \(H_\omega\) in the strong resolvent sense as \(a\to-\infty\)
and \(b\to+\infty\), and we can apply \cite[Proposition~7.6]{AW} to pass the estimate
for the eigenfunction correlator to the operator on \(\ell^2(\mathbb Z)\).

Consequently, applying \cite[Lemma~1]{PSArea} on the ``good'' event \(\mathcal G_N\) of \eqref{eq:loc-global-good-event},
we obtain
\begin{equation}\label{eq:loc-good-event-efc}
Q_\omega(0,\ell)
\le16e^{-c_0|\ell|/20},
\quad |\ell|\ge100N,
\end{equation}
for all sufficiently large \(N\).

For $\ell<0$, we apply the same argument to the reflected potential $\{V_{-j}\}_{j\in\mathbb Z}$, since reflection
interchanges the boxes $\Lambda_{k,n}^{ij}$ and $\Lambda_{-k,n}^{ji}$ and preserves the condition
in \eqref{eq:loc-global-good-event}.

For sufficiently large \(|\ell|\), we choose
\[
N=\left\lfloor\frac{|\ell|}{100}\right\rfloor.
\]
Then, combining \eqref{eq:loc-global-good-probability}, \eqref{eq:loc-infinite-efc} and \eqref{eq:loc-good-event-efc}, we obtain
\[
\begin{aligned}
\mathbf E\{Q_\omega(0,\ell)\}
&\le16e^{-c_0|\ell|/20}
+\mathbf P(\mathcal G_N^c) %
\le C_{\mathrm{loc}}e^{-c_{\mathrm{loc}}|\ell|}.
\end{aligned}
\]

Using stationarity of the potential and increasing \(C_{\mathrm{loc}}\),
if necessary, to include the remaining values of \(\ell\), we conclude that
\begin{equation}\label{eq:loc-expected-efc-decay}
\mathbf E\{Q_\omega(x,y)\}
\le C_{\mathrm{loc}}e^{-c_{\mathrm{loc}}|x-y|},
\quad x,y\in\mathbb Z.
\end{equation}
In particular, choosing
\[
f_t(\lambda)=e^{-it\lambda},
\quad f_t(H_\omega)=e^{-itH_\omega},
\quad t\in\mathbb R,
\]
in \eqref{eq:loc-infinite-efc}, we obtain from \eqref{eq:loc-expected-efc-decay}
\begin{equation}\label{eq:loc-edl}
\mathbf E\left\{
\sup_{t\in\mathbb R}
|\langle\delta_x,e^{-itH_\omega}\delta_y\rangle|
\right\}
\le C_{\mathrm{loc}}e^{-c_{\mathrm{loc}}|x-y|}.
\end{equation}
Thus, exponential dynamical localisation in expectation holds
on the whole spectral axis, including the case of unbounded spectrum.
This completes the proof of Theorem~\ref{thm:complete-localisation}.

Finally, since
\[
Q_I^\omega(x,y)\le Q_{\mathbb R}^\omega(x,y)
\]
for every Borel set \(I\subset\mathbb R\), \eqref{eq:loc-expected-efc-decay} and \cite[Criterion~2]{PSArea} imply
the Area Law for the entanglement entropy \eqref{eq:entropy-definition} of free fermions
with the one-body Hamiltonian \eqref{eq:uld-schrodinger}, i.e.,
\[
\lim_{N\to\infty}
\mathbf E\{S_{[-N,N],\varepsilon_F}\}
=S_\infty(\varepsilon_F)<\infty
\]
for every Fermi energy \(\varepsilon_F\in\mathbb R\). This finishes the proof of
Corollary~\ref{cor:area-law-markov}.

\appendix
\section{The $L^2$ spectral gap and uniform geometric ergodicity}
\label{sec:ldt-comparison-appendix}

We give an example showing that the assumptions
\eqref{eq:uld-gap}--\eqref{eq:uld-observation} do not imply
the ergodicity conditions imposed on the underlying Markov
chain in the large deviation theorems of
\cite{BougerolLimits,DuarteKlein,Fuh} for products of
Markov-dependent random matrices.

The uniform geometric ergodicity of the Markov chain,
assumed in \cite[condition~(A1)]{BougerolLimits} and
\cite[Definition~1.6]{DuarteKlein}, requires the existence
of $C<\infty$ and $0<\theta<1$ such that for every bounded
measurable function $f$,
\begin{equation}\label{eq:comparison-uniform-ergodicity}
 \sup_{x\in S}|P^nf(x)-F(f)|
 \le C\theta^n\|f\|_\infty,\qquad n\ge1,
\end{equation}
where $P$ is the Markov operator of
\eqref{eq:markov-operator} and $F(f)=\int_Sf\,dF$.

Fuh \cite[(2.1)]{Fuh} allows the weight
$w:S\to[1,\infty)$, with $F(w)<\infty$, to depend on the
initial state and assumes, in particular, that for every
measurable function $f$ satisfying $|f|\le w$,
\begin{equation}\label{eq:comparison-weighted-ergodicity}
 \lim_{n\to\infty}\sup_{x\in S}
 \frac{|P^nf(x)-F(f)|}{w(x)}=0.
\end{equation}

Consider the space $S=\{-1,1\}^{\mathbb N}$ equipped with
the product $F$ of symmetric Bernoulli measures.
Fix $0<\rho<1$ and let $\xi_{n,j}$, $n,j\ge1$, be
independent random variables with the common distribution
\[
 \mathbf P\{\xi_{n,j}=\pm1\}=\frac{1\pm\rho}{2}.
\]

We define a Markov chain $X_n=(X_{n,j})_{j\ge1}$ by setting
\begin{equation}\label{eq:comparison-product-chain}
 X_{n+1,j}=X_{n,j}\xi_{n+1,j},
 \qquad n\ge0,\quad j\ge1,
\end{equation}
where $X_0$ has distribution $F$ and is independent of
$\{\xi_{n,j}\}$. Clearly, $F$ is the stationary distribution
of the chain.

For every finite subset $A\subset\mathbb N$, set
\[
 f_A(x)=\prod_{j\in A}x_j,\qquad f_\varnothing=1.
\]

The functions $f_A$ form an orthonormal basis in $L^2(F)$.
Indeed, for every $k$, the $2^k$ functions corresponding to
$A\subset\{1,\ldots,k\}$ form an orthonormal basis in the
space of functions of the first $k$ coordinates, and the
union of these spaces is dense in $L^2(F)$.

It follows from \eqref{eq:comparison-product-chain} and
the independence of $\xi_{1,j}$ that
\[
 (Pf_A)(x)
 =\mathbf E\prod_{j\in A}(x_j\xi_{1,j})
 =\rho^{|A|}f_A(x),
\]
and hence
\begin{equation}\label{eq:comparison-product-gap}
 \left\|P\big|_{L_0^2(F)}\right\|=\rho<1.
\end{equation}

As the potential in \eqref{eq:marpot}, we can take any
bounded measurable function $V:S\to\mathbb R$ which is
not $F$-a.e.\ constant.

On the other hand, fix an arbitrary initial state $x\in S$
and consider the set
\[
 B_x=\left\{y\in S:
 \lim_{N\to\infty}\frac1N\sum_{j=1}^Nx_jy_j>0
 \right\}.
\]

Since the random variables $x_jy_j$, $j\ge1$, are i.i.d.\
with zero mean w.r.t.\ $F$, the strong law of large numbers
yields $F(B_x)=0$.

However, for the chain starting at $x$, we have,
according to \eqref{eq:comparison-product-chain},
\[
 x_jX_{n,j}=\prod_{k=1}^n\xi_{k,j}.
\]

Thus, for every fixed $n\ge1$, the random variables
$x_jX_{n,j}$, $j\ge1$, are i.i.d.\ with mean $\rho^n>0$.
Applying once again the strong law of large numbers,
we obtain
\begin{equation}\label{eq:comparison-singular-measures}
 K^n(x,B_x)=1,\qquad F(B_x)=0,\qquad n\ge1.
\end{equation}

Hence, for every initial state $x$ and every $n\ge1$,
the transition probability $K^n(x,\cdot)$ and the stationary
distribution $F$ are mutually singular.

In particular, setting $f=\mathbf1_{B_x}$, we have for
every weight $1\le w<\infty$,
\[
 \sup_{z\in S}
 \frac{|P^nf(z)-F(f)|}{w(z)}
 \ge\frac1{w(x)}>0,\qquad n\ge1,
\]
which contradicts \eqref{eq:comparison-weighted-ergodicity}
and, taking $w\equiv1$, also
\eqref{eq:comparison-uniform-ergodicity}.

\end{document}